\documentclass[12pt]{article}
\usepackage{authblk}

\usepackage[T1]{fontenc}
\usepackage{lmodern}

\usepackage[letterpaper,top=2cm,bottom=2cm,left=2.5cm,right=2.5cm,marginparwidth=1.75cm]{geometry}

\usepackage{amssymb}
\usepackage{amsmath,amsfonts,amssymb,breqn}
\usepackage{textcomp}
\usepackage{graphicx}
\usepackage{caption}
\usepackage{float}
\usepackage{booktabs}
\usepackage{multirow}

\usepackage[colorlinks=true, allcolors=blue]{hyperref}

\usepackage{tikz}
\usetikzlibrary{matrix,calc}

\usepackage{subfig}

\usepackage{algorithm}
\usepackage{algpseudocode}
\usepackage{braket}
\usepackage{xcolor}
\usepackage{setspace}

\title{A Unified Physics-Informed Kolmogorov-Arnold Neural Operator for Multi-Regime Boltzmann-BGK Simulation Using Chebyshev and B-Spline Bases}

\author[1]{Mohammad E. Heravifard}
\author[1]{Kazem Hejranfar\thanks{Corresponding author: khejran@sharif.edu (K. Hejranfar)}}
\affil[1]{\it{Department of Aerospace Engineering, Sharif University of Technology, Tehran, Iran}}

\date{}

\begin{document}
\setlength{\emergencystretch}{1.5em}
\maketitle	
\begin{abstract}
Accurate simulation of gas flows spanning continuum, slip-flow, transitional, and rarefied regimes remains challenging because of the multiscale nature of the Boltzmann equation and the computational cost of kinetic solvers. We develop a Physics-Informed Kolmogorov-Arnold Neural Operator (PIKANO) for the spatially one dimensional Boltzmann equation, with the Knudsen number explicitly incorporated as a conditioning parameter. Two Kolmogorov-Arnold Network (KAN) edge-basis variants, based on Chebyshev polynomials and B-splines, are implemented within the same network architecture and trained using an automatically differentiated Bhatnagar-Gross-Krook (BGK) residual, sparse supervision from a discrete-velocity BGK solver, and prescribed initial and boundary conditions. The resulting operator generalizes to held-out Knudsen numbers and can be queried at previously unseen values without retraining. Performance is assessed for the Sod shock tube, steady normal shock, and shock-density-wave interaction, demonstrating accurate reproduction of the macroscopic and kinetic trends of reference BGK solutions across the Knudsen-number range considered. The Sod and normal-shock predictions are further validated against independent published discrete-velocity solutions, and the shock structure against argon shock-tube experiments. Held-out Knudsen-number tests, ablation studies, comparisons with other baselines, and a matched-hardware comparison with the discrete-velocity BGK solver used to generate the teacher data further evaluate generalization, robustness, and computational efficiency. The B-spline KAN achieves lower errors across all reported fields, whereas the Chebyshev KAN provides substantially faster training and inference, revealing an accuracy-efficiency trade-off between the two bases. These results demonstrate the potential of KAN-based neural operators for multi-regime kinetic simulation and clarify the computational trade-offs associated with the choice of edge basis.

\end{abstract}


\clearpage	

\section{Introduction}
Predicting gas flows across a wide range of Knudsen numbers remains difficult because the governing physics itself changes character, from near-equilibrium continuum behavior to strongly non-equilibrium rarefied flow. As rarefaction increases, continuum Navier-Stokes models become inadequate, and kinetic descriptions based on the Boltzmann equation are required to resolve molecular transport and non-equilibrium effects \cite{Cercignani1988,Bird1994}. The Boltzmann equation describes the evolution of the molecular velocity distribution function through phase space \cite{ChapmanCowling1970}, but its numerical solution is computationally expensive owing to the high dimensionality of phase space and the complexity of the collision operator \cite{Mieussens2000}. The Bhatnagar-Gross-Krook (BGK) model \cite{BGK1954} and related relaxation models such as the Shakhov and ellipsoidal-statistical models \cite{Shakhov1968,Holway1966} provide a more tractable kinetic formulation, although their numerical solution remains multiscale and demanding in transitional and rarefied regimes \cite{Struchtrup2005,Torrilhon2016}. Scientific machine learning (SciML) has recently provided new approaches for solving computationally demanding physical systems by embedding governing equations directly into the learning process \cite{Karniadakis2021SciML}. Physics-Informed Neural Networks (PINNs) combine differential equation residuals with initial and boundary conditions and have been applied across a broad range of physical problems \cite{Raissi2019,mat1,mat2}, although conventional PINNs tend to struggle with stiff, nonlinear, multiscale systems and are typically trained for a single fixed physical configuration \cite{sep,phon}. Machine learning has also been applied directly to kinetic problems, including uniformly accurate hydrodynamic closures over broad Knudsen number ranges \cite{Han2019}, pointing toward learning frameworks capable of representing kinetic solutions across varying rarefaction conditions \cite{comb}.\\

Kolmogorov-Arnold Networks (KANs), inspired by the Kolmogorov-Arnold representation theorem (KART) \cite{Kolmogorov1957,Arnold1957}, provide an alternative neural representation built from learnable univariate functions on network edges \cite{Liu2024KAN}. Applying this idea to physics-informed learning has produced Physics-Informed Kolmogorov-Arnold Networks (PIKANs) for scientific computing and nonlinear PDEs \cite{PIKAN1,PIKAN2,PIKAN3}, with Chebyshev, B-spline, and scaled-KAN variants extending this line of work into fluid dynamics \cite{PIKAN8,PIKAN9,PIKAN10}. PINN and PIKAN models nevertheless remain largely solution-specific and typically require retraining whenever governing parameters or physical conditions change, a limitation that is particularly restrictive for kinetic systems, whose solutions can vary by several orders of magnitude in Knudsen number \cite{kar,combination,str,bgk8}. Furthermore, neural operators offer a different paradigm, learning function spaces rather than individual prescribed solutions \cite{Kovachki2023,oper,oper2}. Deep Operator Networks (DeepONets) \cite{Lu2021DeepONet}, Fourier Neural Operators (FNOs) \cite{Li2021FNO}, and Physics-Informed Neural Operators (PINOs) \cite{Li2021PINO} have demonstrated promising results for PDEs, fluid flows, wave propagation, and multiphysics problems. \\

In this work, we makes two central contributions. First, we develop a Physics-Informed Kolmogorov-Arnold Neural Operator (PIKANO) for the one-dimensional Boltzmann-BGK equation that conditions the learned solution explicitly on Knudsen number, such that a single unified trained model represents the whole family of multi-regime kinetic solutions rather than requiring a separate network for each value. Queried at $(x,t,\mathrm{Kn})$, the network returns the reduced kinetic populations $(g,h)$, from which macroscopic fields and kinetic moments follow by velocity-space quadrature; Knudsen numbers are sampled continuously in logarithmic space during training, constraining the model both at the reference conditions and between them. Second, we implement two Kolmogorov-Arnold edge-basis parameterizations within this same architecture, Chebyshev polynomial and B-spline KAN layers, both trained against automatic differentiation (JAX-based) residuals of the reduced BGK equations together with sparse supervision from a conventional discrete velocity method (DVM) BGK solver, and compare them directly rather than assuming one is preferable. We assess the PIKANO-BGK framework on the Sod shock tube, a steady normal shock, and shock-density-wave interaction across a range of Knudsen numbers, evaluating macroscopic flow quantities, shock structure, wave propagation, and non-equilibrium kinetic behavior, and comparing against PINO-style and DeepONet-style baselines alongside systematic ablation and multi-seed studies to test generalization and isolate what the architecture and loss terms actually contribute. We read the resulting evidence as support for a parameter-conditioned kinetic solution representation, rather than as a claim that the KAN backbone outperforms every alternative neural architecture.\\

The remainder of this paper is organized as follows. Section~\ref{kinetic_formulation} details the kinetic theory formulation, including the non-dimensionalized Boltzmann-BGK model and the reduced discrete-velocity framework. Section~\ref{Method} presents the computational methodology, describing the PIKANO architecture and the physics-informed loss formulation. Section~\ref{Results} demonstrates the numerical results, accuracy evaluations, and comparative studies across flow regimes. Finally, Section~\ref{Conclusion} summarizes the main conclusions.

\section{Kinetic Theory Formulation}
\label{kinetic_formulation}
Gas flows across varying degrees of rarefaction are fundamentally governed by kinetic theory, which bridges the microscopic physics of molecular collisions and the macroscopic phenomena of continuum fluid dynamics. Unlike macroscopic formulations that rely on thermodynamic equilibrium assumptions, kinetic theory describes the state of a gas through a phase-space distribution function evolving under transport and collisional relaxation. By treating macroscopic observables, such as mass density, momentum, and total energy, as velocity-space moments of this distribution, kinetic models capture non-equilibrium effects, thermal relaxation, and boundary Knudsen layers that standard continuum equations fail to resolve. The Boltzmann equation, simplified through collisional relaxation models such as BGK approximation, thus provides a mathematically rigorous framework for modeling fluid behavior seamlessly from the hydrodynamic-limit to the free-molecular flow regimes. 

\subsection{Non-Dimensionalized Boltzmann-BGK Equation}
\label{sec:nondim}

To improve numerical stability and facilitate comparison across rarefaction levels, the kinetic equations are expressed in non-dimensional form using characteristic reference quantities for length $L_0$, velocity $U_0$, density $\rho_0$, and temperature $T_0$. The velocity scale is chosen as $U_0=\sqrt{RT_0}$, and hence $R=1$ in the non-dimensional equations. We consider a one dimensional spatial problem with a three-dimensional molecular-velocity description. The evolution of the full distribution function $f(x,\boldsymbol{v},t)$ is governed by the Boltzmann-BGK equation given in Eq.~\eqref{eq:bgk}. (See Refs.~\cite{non1,non2,non3})
\begin{equation}
	\frac{\partial f(x,v,t)}{\partial t}
	+ v \frac{\partial f(x,v,t)}{\partial x}
	=
	\frac{f^{\mathrm{eq}}(x,v,t) - f(x,v,t)}{\tau(x,t)}
	\label{eq:bgk}
\end{equation}
The corresponding local Maxwellian equilibrium distribution is defined by Eq.~\eqref{eq:maxwellian}, where $\tau$ denotes the relaxation time.
\begin{equation}
f^{\mathrm{eq}}(\rho,\boldsymbol{u},T)
=\frac{\rho}{(2\pi RT)^{3/2}}
\exp\!\left[-\frac{|\boldsymbol{v}-\boldsymbol{u}|^2}{2RT}\right].
\label{eq:maxwellian}
\end{equation}
The macroscopic density, streamwise velocity, and total energy are obtained from the velocity moments of $f$ according to Eq.~\eqref{eq:moments_full}.
\begin{equation}
\rho=\int f\,d\boldsymbol{v},\qquad
\rho u_x=\int v_x f\,d\boldsymbol{v},\qquad
E=\frac{1}{2}\int |\boldsymbol{v}|^2f\,d\boldsymbol{v},
\label{eq:moments_full}
\end{equation}
The temperature is then obtained from the total energy according to Eq.~\eqref{eq:temperature_full}, together with the equation of state $p=\rho RT$.
\begin{equation}
T=\frac{1}{3R}\left(\frac{2E}{\rho}-u_x^2\right).
\label{eq:temperature_full}
\end{equation}
The factor $3$ reflects the three translational velocity degrees of freedom retained by the reduced formulation below. In the hydrodynamic limit $\tau\rightarrow0$, the distribution approaches the local Maxwellian and the macroscopic solution approaches the corresponding continuum limit. At finite relaxation time, transport and non-equilibrium effects are retained through the departure of $f$ from $f^{\mathrm{eq}}$.\\

The BGK collision operator conserves mass, momentum, and energy by construction while remaining a computationally tractable surrogate for the full Boltzmann collision integral. Scaling $\tau$ with the local Knudsen number allows Eq.~\eqref{eq:bgk} to be recast as the single closed-form kinetic equation given in Eq.~\eqref{eq:bgk_closed}, which remains valid across different flow regimes.
\begin{equation}
	\frac{\partial f(x,v,t)}{\partial t}
	+
	v\frac{\partial f(x,v,t)}{\partial x}
	=
	\frac{1}{\tau}
	\left[
	\frac{\rho}
	{\sqrt{2\pi T}}
	\exp\!\left(
	-\frac{(v-u)^2}{2T}
	\right)
	-
	f(x,v,t)
	\right]
	\label{eq:bgk_closed}
\end{equation}
Moreover, in a single-relation representation, Eq.~\eqref{eq:bgk_selfconsistent} highlights the nonlinear and self-consistent nature of the BGK model. The distribution function $f$ determines the macroscopic fields $(\rho,u,T)$ through its velocity moments, as defined in Eq.~\eqref{eq:moments_full}, which subsequently determine the local Maxwellian equilibrium toward which $f$ relaxes. 

\begin{gather}
	\nonumber \frac{\partial f}{\partial t}
	+
	v\frac{\partial f}{\partial x}
	=
	\frac{1}{\tau}
	\left[
	\left(
	2\pi
	\frac{
		\int_{-\infty}^{\infty}
		\left(
		v - \frac{\int_{-\infty}^{\infty} v f\, dv}{\int_{-\infty}^{\infty} f\, dv}
		\right)^2
		f\, dv
	}{
		\int_{-\infty}^{\infty} f\, dv
	}
	\right)^{-\frac{1}{2}}
	\int_{-\infty}^{\infty} f\, dv \right. \\[10pt]
	\hspace{30pt} \left. \exp\left(
	-
	\left(
	v - \frac{\int_{-\infty}^{\infty} v f\, dv}{\int_{-\infty}^{\infty} f\, dv}
	\right)^2
	\left(
	2
	\frac{
		\int_{-\infty}^{\infty}
		\left(
		v - \frac{\int_{-\infty}^{\infty} v f\, dv}{\int_{-\infty}^{\infty} f\, dv}
		\right)^2
		f\, dv
	}{
		\int_{-\infty}^{\infty} f\, dv
	}
	\right)^{-1} \quad
	\right)
	-
	f \quad
	\right] \label{eq:bgk_selfconsistent}
\end{gather}

\noindent For the present simulations, the relaxation time is parameterized through the local viscosity and the prescribed Knudsen number. The viscosity and relaxation time are defined by Eq.~\eqref{eq:tau_kn} using the variable hard-sphere (VHS)-type temperature dependence adopted in the numerical implementation.
\begin{equation}
\mu
=\mathrm{Kn}\,L\,p_{\mathrm{ref}}
\sqrt{\frac{2}{\pi RT_{\mathrm{ref}}}}
\left(\frac{T}{T_{\mathrm{ref}}}\right)^{\omega},
\qquad
\tau=\frac{\mu}{\rho RT}.
\label{eq:tau_kn}
\end{equation}
This relation makes the Knudsen number an explicit control parameter of the kinetic relaxation while allowing the local thermodynamic state to enter the relaxation time. Because the BGK collision operator is nonlinear through its dependence on the moments of $f$, Eq.~\eqref{eq:bgk} is self-consistent: the distribution determines $(\rho,u_x,T)$, these fields determine the Maxwellian, and the Maxwellian determines the relaxation target. The collision model conserves mass, momentum, and total energy at the continuous kinetic level. The conservation properties of the neural approximation are not assumed to be exact; instead, they are assessed through the macroscopic moments reconstructed from the predicted reduced populations.\\

\begin{figure}[H]
	\centering
	\includegraphics[width=1\textwidth]{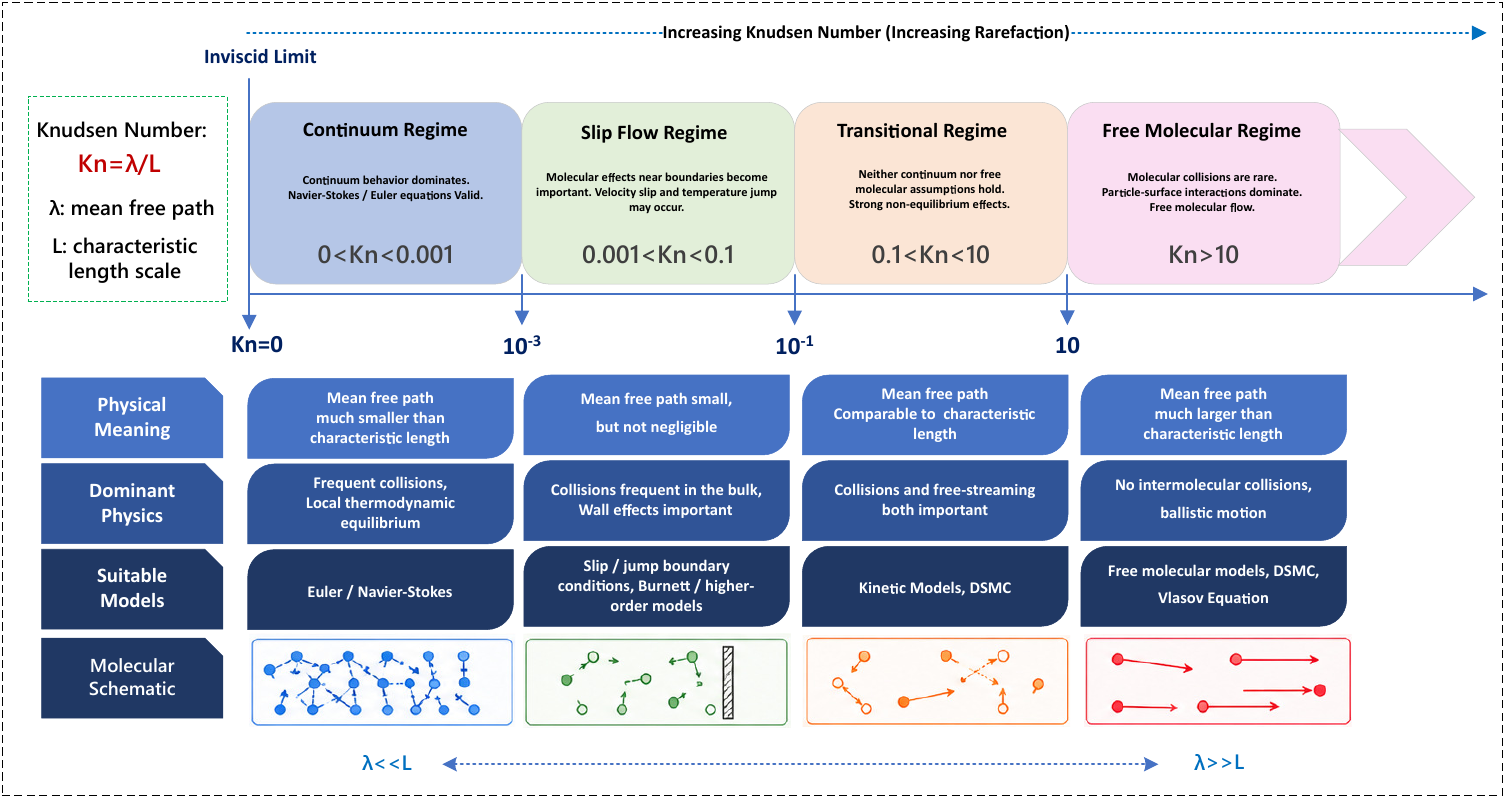}
	\caption{Gas flow regimes based on Knudsen number.}
	\label{fig:regimes}
\end{figure}

Figure~\ref{fig:regimes} illustrates the resulting spectrum of flow regimes as a function of Knudsen number, spanning the continuum, slip-flow, transitional, and free-molecular limits addressed by the unified operator developed in Section~\ref{sec:pikano}.

\subsection{Reduced Discrete-Velocity Framework}
\label{sec:dvm}

Although the physical problem is one-dimensional in space, the gas retains three translational degrees of freedom. Following the standard reduced-distribution construction, the transverse molecular velocities are integrated analytically, yielding the two one-dimensional reduced velocity distributions defined in Eq.~\eqref{eq:reduced_pop}. (See Refs.~\cite{mai,Chu1965})
\begin{equation}
 g(x,v_x,t)=\iint f(x,\boldsymbol{v},t)\,dv_y\,dv_z,
\qquad
 h(x,v_x,t)=\iint (v_y^2+v_z^2)f(x,\boldsymbol{v},t)\,dv_y\,dv_z.
\label{eq:reduced_pop}
\end{equation}
The corresponding reduced equilibrium populations are defined by Eq.~\eqref{eq:reduced_equilibrium}.
\begin{equation}
 g^{\mathrm{eq}}
=\frac{\rho}{\sqrt{2\pi RT}}
\exp\!\left[-\frac{(v_x-u)^2}{2RT}\right],
\qquad
 h^{\mathrm{eq}}=2RT\,g^{\mathrm{eq}}.
\label{eq:reduced_equilibrium}
\end{equation}
Integrating Eq.~\eqref{eq:bgk} over the transverse velocities yields the first reduced BGK transport equation given in Eq.~\eqref{eq:bgk_g}.
\begin{equation}
\frac{\partial g}{\partial t}+v_x\frac{\partial g}{\partial x}
=\frac{g^{\mathrm{eq}}-g}{\tau},
\label{eq:bgk_g}
\end{equation}

\noindent The second reduced BGK transport equation is given by Eq.~\eqref{eq:bgk_h}.

\begin{equation}
\frac{\partial h}{\partial t}+v_x\frac{\partial h}{\partial x}
=\frac{h^{\mathrm{eq}}-h}{\tau}.
\label{eq:bgk_h}
\end{equation}
Thus, the neural network does not directly predict an undefined three-dimensional distribution at each training point; it predicts the pair $(g,h)$ on the fixed discrete $v_x$ grid, while the reduced equations retain the full translational energy contribution. The macroscopic density and streamwise momentum are reconstructed from one-dimensional velocity moments according to Eq.~\eqref{eq:reduced_moments1}.
\begin{equation}
\rho=\int g\,dv_x,
\qquad
\rho u=\int v_xg\,dv_x,
\label{eq:reduced_moments1}
\end{equation}

\noindent The remaining macroscopic quantities are reconstructed from the energy moment according to Eq.~\eqref{eq:reduced_moments2}.

\begin{equation}
E=\frac{1}{2}\int\left(v_x^2g+h\right)dv_x,
\qquad
T=\frac{1}{3R}\left(\frac{2E}{\rho}-u^2\right),
\qquad
p=\rho RT.
\label{eq:reduced_moments2}
\end{equation}
The streamwise normal stress is evaluated from the reduced distribution according to Eq.~\eqref{eq:stress_reduced}.
\begin{equation}
\sigma_{xx}=\int (v_x-u)^2g\,dv_x-p,
\label{eq:stress_reduced}
\end{equation}

\noindent The corresponding heat flux is given by Eq.~\eqref{eq:heatflux_reduced}.

\begin{equation}
q_x=\frac{1}{2}\int (v_x-u)\left[(v_x-u)^2g+h\right]dv_x.
\label{eq:heatflux_reduced}
\end{equation}
For the discrete-velocity implementation, all integrals above are replaced by the same fixed velocity quadrature used by the reference solver and by the neural model. This ensures that the teacher data, physics residual, and predicted macroscopic fields are evaluated on a consistent kinetic representation.

\paragraph{Quantitative kinetic diagnostics.}
To complement the macroscopic error measures, the kinetic results are assessed through the streamwise normal stress $\sigma_{xx}$, heat flux $q_x$, and the non-equilibrium indicator $\mathcal{N}$ which will be used in the space-time contour plots. In addition to visual inspection, we quantify the magnitude and spatial-temporal extent of each diagnostic. Considering $\phi\in\{\sigma_{xx},q_x,\mathcal{N}\}$, we define kinetic diagnostics as mentioned in Eq.~\eqref{eq:kinetic_diagnostic_metrics}.
\begin{equation}
\Phi_{\max}(\mathrm{Kn}) =
\max_{(x,t)\in\Omega_{xt}} |\phi(x,t;\mathrm{Kn})|,
\qquad
\Phi_{\mathrm{int}}(\mathrm{Kn}) =
\frac{1}{|\Omega_{xt}|}
\int_{\Omega_{xt}} |\phi(x,t;\mathrm{Kn})|\,dx\,dt .
\label{eq:kinetic_diagnostic_metrics}
\end{equation}
These two quantities distinguish peak non-equilibrium intensity from its accumulated
space-time footprint. The same definitions are applied to the PIKANO-BGK fields
using the same space-time sampling and velocity quadrature. The exact normalization used for $\mathcal{N}$ is kept identical to that used by the reference implementation; this avoids introducing a second, post-processing definition of the non-equilibrium indicator.
The resulting $\mathrm{Kn}$-dependent diagnostic curves provide a quantitative counterpart to the contour plots and are used below to interpret the transition from near-equilibrium to increasingly rarefied kinetic behavior.

\section{Methodology}
\label{Method}

The proposed methodology treats the rarefaction parameter as an explicit conditioning variable of a single neural representation. The key distinction from a conventional solution-specific PINN/PIKAN is therefore the simultaneous representation of a family of kinetic solutions over a continuous Knudsen-number interval. The normalized Knudsen number supplied to the network is defined by Eq.~\eqref{eq:kn_normalization}.
\begin{equation}
\kappa=\frac{\log_{10}(\mathrm{Kn})-\log_{10}(\mathrm{Kn}_{\min})}
{\log_{10}(\mathrm{Kn}_{\max})-\log_{10}(\mathrm{Kn}_{\min})},
\label{eq:kn_normalization}
\end{equation}
such that logarithmic variation in Knudsen number is presented to the network on a bounded scale.

\subsection{Chebyshev/B-Spline Kolmogorov-Arnold Representation}
\label{sec:kan}

A KAN represents a multivariate function through learnable univariate transformations placed on network edges. For an input vector $\mathbf{z}$, the generic KAN layer is represented by the mapping given in Eq.~\eqref{eq:kan_layer}.
\begin{equation}
\mathbf{z}^{\ell+1}_j
=\sum_i \phi^{\ell}_{ji}(z^{\ell}_i),
\label{eq:kan_layer}
\end{equation}

\noindent Also, the inner functions of the $k$-th KAN layer are collected into the matrix of learnable univariate maps defined in Eq.~\eqref{eq:phi_matrix}.
\begin{equation}
	\Phi^{k} =
	\begin{bmatrix}
		\phi_{11} & \phi_{12} & \cdots & \phi_{1n} \\
		\phi_{21} & \phi_{22} & \cdots & \phi_{2n} \\
		\vdots & \vdots & \ddots & \vdots \\
		\phi_{m1} & \phi_{m2} & \cdots & \phi_{mn}
	\end{bmatrix}
	\label{eq:phi_matrix}
\end{equation}

\noindent For the B-spline-based representation, the activation is represented as Eq.~\eqref{eq:bspline_edge}.
\begin{equation}
	\phi(x) = w_b b(x) + w_s \sum_{i} c_i B_i(x)
\label{eq:bspline_edge}
\end{equation}
where $b(x)$ is a predefined basis function such as the Sigmoid Linear Unit (SiLU), defined in Eq.~\eqref{eq:sig}.
\begin{equation}
	\mathrm{SiLU}(x) = \frac{x}{1 + e^{-x}}
	\label{eq:sig}
\end{equation}
and $\{B_i(x)\}$ are B-spline basis functions with learnable coefficients $\{w_b, w_s, c_i\}$. This structure provides enhanced interpretability and expressivity compared to conventional multilayer perceptrons. Furthermore, for the Chebyshev polynomial KAN, each $\phi^{\ell}_{ji}$ in Eq.~\eqref{eq:kan_layer} is a learnable scalar function, and in the present work the edge functions are represented by the finite Chebyshev expansion given in Eq.~\eqref{eq:cheby_edge}.
\begin{equation}
\phi(x)=\sum_{k=0}^{K}w_k T_k(\tanh x)
\label{eq:cheby_edge}
\end{equation}
The Chebyshev polynomials appearing in Eq.~\eqref{eq:cheby_edge} are defined recursively according to Eq.~\eqref{eq:cheby_recursion}.
\begin{equation}
T_0(z)=1,\qquad T_1(z)=z,\qquad
T_{k+1}(z)=2zT_k(z)-T_{k-1}(z)
\label{eq:cheby_recursion}
\end{equation}
The mapping $\tanh(x)\in[-1,1]$ places the polynomial argument in the natural Chebyshev interval and provides a smooth bounded input to each edge function. The resulting representation is differentiable with respect to its inputs, which is essential because the BGK residual requires $\partial_t g$, $\partial_x g$, $\partial_t h$, and $\partial_x h$; the B-spline representation of Eq.~\eqref{eq:bspline_edge} shares this property. Rather than assuming one basis is universally superior to the other, the relative merit of the Chebyshev-KAN and B-spline-KAN backbones is treated as an empirical question and is tested directly against each other in Section~\ref{assessment}.

\subsection{Knudsen-Number-Conditioned PIKANO}
\label{sec:pikano}

For a fixed physical configuration and a given Knudsen number, the kinetic problem defines a solution in the space-time and velocity coordinates. Across a set of Knudsen numbers, the parameterized solution family is represented by Eq.~\eqref{eq:solution_operator}.
\begin{equation}
\mathcal{S}:\mathrm{Kn}\longmapsto
\left\{g(\cdot,\cdot;\mathrm{Kn}),h(\cdot,\cdot;\mathrm{Kn})\right\}.
\label{eq:solution_operator}
\end{equation}
The proposed PIKANO represents this solution family through the coordinate-query mapping defined in Eq.~\eqref{eq:operator_kn}.
\begin{equation}
(\hat g,\hat h)(x,v_x,t;\mathrm{Kn})
=\mathcal{G}_{\theta}(x,t,\mathrm{Kn};v_x),
\label{eq:operator_kn}
\end{equation}
where $v_x$ is represented by the fixed output grid of the discrete-velocity formulation. Thus, $\mathrm{Kn}$ is not used to select among independently trained networks; it is an input to the same parameterized map. The notation $\mathcal{G}_{\theta}$ is used here to emphasize this learned solution-family mapping. More precisely, because the present input parameter is scalar rather than an arbitrary input function, the construction is a parameter-conditioned solution operator.\\

\begin{figure}[H]
\centering
\subfloat{\includegraphics[width=1\textwidth]{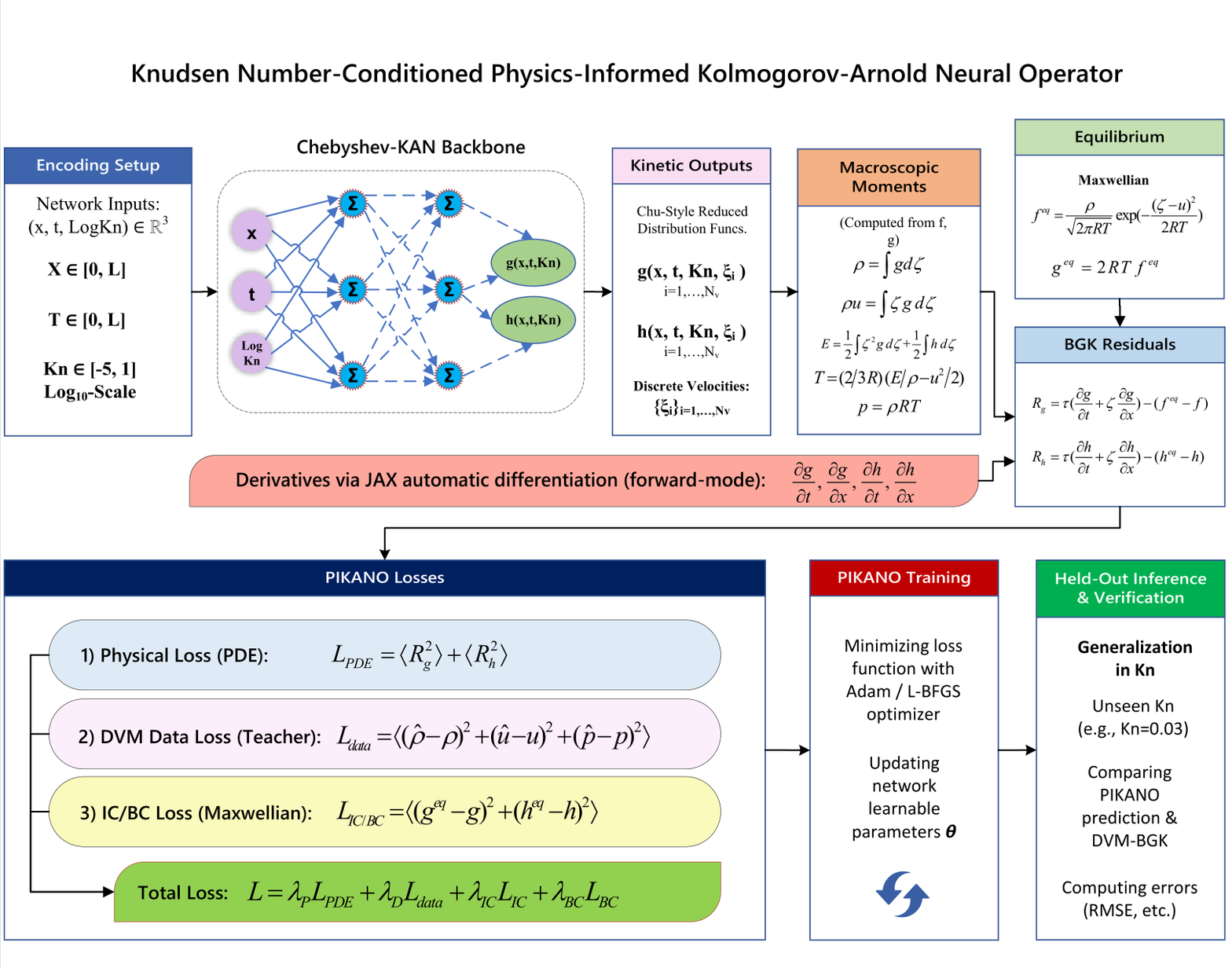}}
\caption{Schematic of the proposed Knudsen-number-conditioned PIKANO framework. The same neural mapping receives $(x,t,\mathrm{Kn})$ and returns the reduced kinetic populations $(g,h)$, while sparse DVM data and the reduced physical BGK residuals jointly constrain the solution family.}
\label{fig:pikano_schematic}
\end{figure}

Fig.~\ref{fig:pikano_schematic} illustrates this architecture schematically, showing how the encoded inputs $(x,t,\mathrm{Kn})$ are propagated through the stacked KAN layers, using either the Chebyshev-polynomial or the B-spline edge basis, to the reduced-population outputs $(g,h)$, how these outputs are converted into macroscopic moments and the local Maxwellian equilibrium, and how the resulting BGK residuals, together with the sparse DVM teacher data and the prescribed initial/boundary states, are combined into the total training loss.

\noindent With $L$ KAN layers, using either edge basis, the overall network mapping is expressed by Eq.~\eqref{eq:operator_stack}.
\begin{equation}
	\mathcal{G}_{\theta}(x,t,\mathrm{Kn})
	=\Phi^{L}\!\left(\Phi^{L-1}\!\left(\cdots
	\Phi^{2}\!\left(\Phi^{1}(x,t,\kappa)\right)\right)\cdots\right),
	\label{eq:operator_stack}
\end{equation}
where the final output contains the reduced populations $(\hat{\mathbf g},\hat{\mathbf h})$ evaluated on the prescribed velocity grid. This formulation allows a single set of parameters $\theta$ to be queried at multiple Knudsen numbers after training. It does not, by itself, guarantee extrapolation outside the training interval; all generalization claims in this work therefore concern withheld values within the sampled range unless explicitly stated otherwise.
\subsection{Hybrid Physics-Informed Training Objective}
\label{sec:pde_loss}

The four components of the training objective are combined according to Eq.~\eqref{eq:loss}.
\begin{equation}
L_{\mathrm{total}}
=\lambda_{\mathrm{PDE}}L_{\mathrm{PDE}}
+\lambda_{\mathrm{data}}L_{\mathrm{data}}
+\lambda_{\mathrm{IC}}L_{\mathrm{IC}}
+\lambda_{\mathrm{BC}}L_{\mathrm{BC}},
\label{eq:loss}
\end{equation}
where the weights are positive constants. The first term enforces the kinetic equations, the second anchors the solution to sparse numerical data, and the final two impose the prescribed initial and boundary states. Because the network output is differentiable with respect to the continuous coordinates $(x,t)$, the derivatives required by Eqs.~\eqref{eq:bgk_g}-\eqref{eq:bgk_h} are obtained directly by JAX automatic differentiation \cite{JAX1}, rather than by finite differences. The residual associated with the reduced distribution $g$ is defined in Eq.~\eqref{eq:residual_g}, while the corresponding residual for $h$ is defined in Eq.~\eqref{eq:residual_h}.
\begin{equation}
\mathcal{R}_g
=\tau\left(\frac{\partial\hat g}{\partial t}
+v_x\frac{\partial\hat g}{\partial x}\right)
-\left(g^{\mathrm{eq}}-\hat g\right),
\label{eq:residual_g}
\end{equation}

\noindent The corresponding residual for the transverse-energy population $h$ is defined by Eq.~\eqref{eq:residual_h}.

\begin{equation}
\mathcal{R}_h
=\tau\left(\frac{\partial\hat h}{\partial t}
+v_x\frac{\partial\hat h}{\partial x}\right)
-\left(h^{\mathrm{eq}}-\hat h\right).
\label{eq:residual_h}
\end{equation}
The mean-squared physics residual loss is defined by Eq.~\eqref{eq:pde_residual_loss}.
\begin{equation}
L_{\mathrm{PDE}}
=\frac{1}{N_cN_v}\sum_{i=1}^{N_c}\sum_{m=1}^{N_v}
\left(\mathcal{R}_{g,i,m}^2+\mathcal{R}_{h,i,m}^2\right).
\label{eq:pde_residual_loss}
\end{equation}
Multiplication by $\tau$ places the residual in a relaxation-scaled form and avoids explicit division by a very small relaxation time in the continuum limit. The DVM data provide sparse macroscopic supervision at selected training Knudsen numbers. For a batch of $M$ samples, the macroscopic data loss is defined by Eq.~\eqref{eq:data_loss}.
\begin{equation}
L_{\mathrm{data}}
=\frac{1}{M}\sum_{j=1}^{M}
\left[
(\hat\rho_j-\rho_j)^2
+(\hat u_j-u_j)^2
+(\hat p_j-p_j)^2
\right].
\label{eq:data_loss}
\end{equation}
The use of macroscopic variables deliberately leaves the kinetic distribution constrained primarily by the BGK residual and the equilibrium conditions rather than directly copying a dense distribution function dataset.

\noindent The initial condition loss enforcing the prescribed Maxwellian states through the corresponding reduced equilibria is defined by Eq.~\eqref{eq:ic_loss}.
\begin{equation}
L_{\mathrm{IC}}
=\frac{1}{N_{\mathrm{IC}}N_v}\sum_{i,m}
\left[(\hat g_{i,m}-g^{\mathrm{IC}}_{i,m})^2
+(\hat h_{i,m}-h^{\mathrm{IC}}_{i,m})^2\right],
\label{eq:ic_loss}
\end{equation}
The boundary condition loss for the prescribed boundary state is defined analogously by Eq.~\eqref{eq:bc_loss}.
\begin{equation}
L_{\mathrm{BC}}
=\frac{1}{N_{\mathrm{BC}}N_v}\sum_{i,m}
\left[(\hat g_{i,m}-g^{\mathrm{BC}}_{i,m})^2
+(\hat h_{i,m}-h^{\mathrm{BC}}_{i,m})^2\right].
\label{eq:bc_loss}
\end{equation}
The exact boundary state is chosen according to the benchmark configuration; the loss therefore enforces the physical state prescribed for that problem rather than assuming that the interior distribution remains Maxwellian. The collocation coordinates $(x,t)$ are sampled over the space-time domain, with additional sampling near sharp structures where used in the numerical implementation. Knudsen numbers are sampled approximately uniformly in logarithmic space over the training interval. Consequently, the physics residual constrains the model not only at the discrete Knudsen numbers for which data are available, but also between them.

\subsection{Training Procedure}
\label{sec:training}

Algorithm~\ref{alg:pikano_training} summarizes the complete training procedure. First, sparse reference data are generated with the DVM-BGK solver at selected training Knudsen numbers. The PIKANO parameters are initialized with an equilibrium-consistent output state. 
\begin{algorithm}[H]
\caption{Training procedure for the Knudsen-number-conditioned PIKANO-BGK model.}
\label{alg:pikano_training}
\begin{algorithmic}[1]
\Require Training Knudsen set $\{\mathrm{Kn}_k\}_{k=1}^{K}$; space-time domain; velocity grid $\{v_m\}_{m=1}^{N_v}$; reference state and VHS exponent $\omega$; loss weights; Adam parameters; number of iterations.
\Ensure Trained parameters $\theta^\star$
\State Generate sparse DVM-BGK teacher data at $\{\mathrm{Kn}_k\}_{k=1}^{K}$.
\State Initialize the PIKANO parameters with an equilibrium-consistent output.
\For{$n=1,\ldots,N_{\mathrm{iter}}$}
\State Sample collocation points $(x_i,t_i)$ and $\mathrm{Kn}_i$ log-uniformly over the training interval.
\State Evaluate $(\hat{\mathbf g},\hat{\mathbf h})=\mathcal{G}_\theta(x_i,t_i,\mathrm{Kn}_i)$.
\State Compute $(\hat\rho,\hat u,\hat T,\hat p)$ from Eqs.~\eqref{eq:reduced_moments1}--\eqref{eq:reduced_moments2}.
\State Construct $(\mathbf g^{\mathrm{eq}},\mathbf h^{\mathrm{eq}})$ and $\tau$ from the predicted moments and Eq.~\eqref{eq:tau_kn}.
\State Compute $\partial_x\hat{\mathbf g}$, $\partial_t\hat{\mathbf g}$, $\partial_x\hat{\mathbf h}$, and $\partial_t\hat{\mathbf h}$ by forward-mode automatic differentiation.
\State Evaluate $L_{\mathrm{PDE}}$ from Eqs.~\eqref{eq:residual_g}--\eqref{eq:pde_residual_loss}.
\State Sample a teacher-data batch and evaluate $L_{\mathrm{data}}$ from Eq.~\eqref{eq:data_loss}.
\State Sample initial and boundary batches and evaluate $L_{\mathrm{IC}}$ and $L_{\mathrm{BC}}$ from Eqs.~\eqref{eq:ic_loss}--\eqref{eq:bc_loss}.
\State Form $L_{\mathrm{total}}$ using Eq.~\eqref{eq:loss} and compute $\nabla_\theta L_{\mathrm{total}}$ by reverse-mode automatic differentiation.
\State Update $\theta$ using Adam.
\EndFor
\State \Return $\theta^\star$
\end{algorithmic}
\end{algorithm}

\noindent During each optimization iteration, space-time collocation points and logarithmically sampled Knudsen numbers are generated; the network predicts $(\hat g,\hat h)$; the macroscopic moments and local equilibria are reconstructed; the two reduced BGK residuals are evaluated by automatic differentiation; and the physics, data, initial condition, and boundary condition losses are combined. The parameters are then updated using Adam or L-BFGS optimizer.

\subsection{Reference DVM-BGK Solver}
\label{sec:dvm_solver}
The teacher data, the reference solutions, and the timing comparison are all obtained with an in-house discrete-velocity (DVM) solver for the reduced BGK system, Eqs.~\eqref{eq:reduced_pop}--\eqref{eq:tau_kn}, following Mieussens~\cite{Mieussens2000}. Velocity space is discretized by $N_v$ uniformly spaced velocities on $[-V_{\max},V_{\max}]$, with all moments evaluated by the corresponding rectangle rule. Physical space uses a cell-centred finite-volume scheme on $N$ uniform cells with the first-order upwind flux $F_{i+1/2,m}=v_m^{+}g_{i,m}+v_m^{-}g_{i+1,m}$ (likewise for $h$). Time integration uses first-order operator splitting: an explicit transport step with $\Delta t=0.4\,\Delta x/V_{\max}$ is followed by the exact solution of the relaxation step, $g^{n+1}=g^{\mathrm{eq}}+(g^{*}-g^{\mathrm{eq}})e^{-\Delta t/\tau}$, which is unconditionally stable as $\tau\to0$ and allows the same solver to be used from $\mathrm{Kn}=10^{-5}$ to $10$. Zero-gradient ghost cells are used for the Sod problem, and fixed upstream and downstream Rankine-Hugoniot Maxwellians for the normal shock, which is integrated to steady state. Teacher data are generated with $N=120$, $N_v=100$, $V_{\max}=14$ at $t=0,\,t_{\mathrm{end}}/3,\,2t_{\mathrm{end}}/3,\,t_{\mathrm{end}}$, and reference solutions with $N=200$, $N_v=140$, $V_{\max}=14$ ($16$ for the normal shock).

\section{Results and Discussion}\label{Results}

We evaluate the proposed Knudsen-number-conditioned Physics-Informed Kolmogorov-Arnold solution operator (PIKANO) for the Boltzmann-BGK equation across continuum, transitional, and rarefied conditions. The evaluation addresses four questions: whether the model reproduces the reference kinetic solutions, whether its behavior remains consistent as Knudsen number changes, whether the kinetic and data loss terms are both necessary, and whether the proposed representation offers an advantage over representative operator baselines. The benchmark suite combines smooth wave propagation with strongly nonlinear discontinuous flows, including the Sod shock tube, a steady normal shock, shock-density wave interaction (the Osher-Shu problem), such that accuracy, stability, and generalization can be assessed together under varying compressibility and rarefaction, encompassing the resolution of shocks and contact discontinuities, the recovery of correct continuum-limit hydrodynamics, and the representation of non-equilibrium effects in rarefied regimes.\\

\subsection{Sod Shock-Tube Dynamics Across Knudsen Regimes}

The Sod shock tube problem is a classical one-dimensional Riemann problem for compressible gas dynamics \cite{Sod1978}, consisting of two constant states separated by a diaphragm located at $x=0.5$ in the domain $x \in [0,1]$. At $t=0$, the diaphragm is removed and the system evolves according to kinetic transport and collision processes. The initial macroscopic states for the Sod shock tube are specified by Eq.~\eqref{eq:sod_initial_macro}.
\begin{equation}
	(\rho,u,p)_{(x,0)} =
	\begin{cases}
		(\rho_L,u_L,p_L) = (1, 0, 1), & x < 0.5, \\
		(\rho_R,u_R,p_R) = (0.125, 0, 0.1), & x > 0.5,
	\end{cases}
\label{eq:sod_initial_macro}
\end{equation}
\noindent The corresponding piecewise Maxwellian initial distribution is defined by Eq.~\eqref{eq:sod_initial_distribution}.
\begin{equation}
	f(x,v,0) =
	\begin{cases}
		f^{eq}(\rho_L,u_L,T_L), & x < 0.5, \\
		f^{eq}(\rho_R,u_R,T_R), & x \ge 0.5,
	\end{cases}
\label{eq:sod_initial_distribution}
\end{equation}
where $T = p/(\rho R)$. The solution is evaluated at $t = 0.2$, and macroscopic variables are obtained from velocity moments of the distribution function. To assess the multiscale capability of the proposed BGK framework, simulations are performed across a wide range of Knudsen numbers, spanning continuum ($\mathrm{Kn} \ll 1$), transitional ($\mathrm{Kn} \sim 10^{-2} - 10^{-1}$), and rarefied to highly rarefied regimes ($\mathrm{Kn} \ge 1$), by varying the relaxation time in the BGK model.\\

\begin{figure}[H]
	\centering
	\subfloat [Distribution function (t=0, Kn=$10^{-4}$)]{\includegraphics[width=0.32\textwidth]{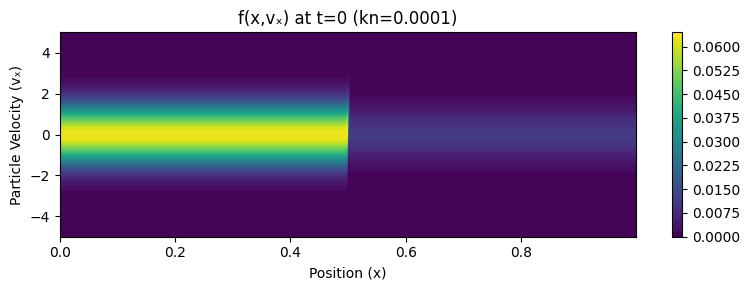}}  
	\subfloat [Distribution function (t=0.1, Kn=$10^{-4}$)]{\includegraphics[width=0.32\textwidth]{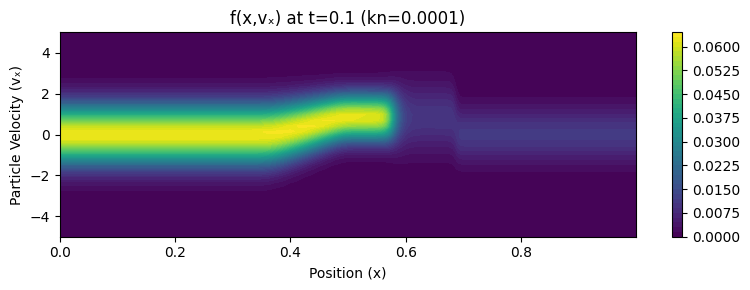}}  
	\subfloat [Distribution function (t=0.2, Kn=$10^{-4}$)]{\includegraphics[width=0.32\textwidth]{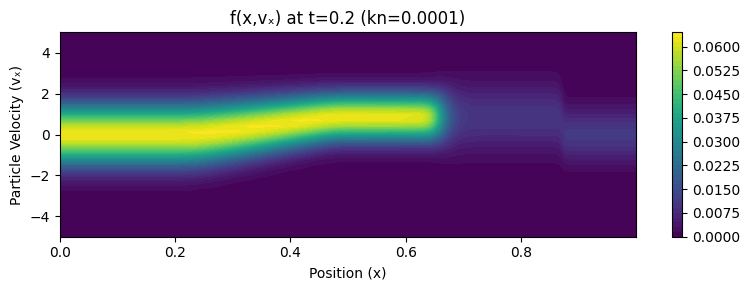}}  	
	\\
	\subfloat [Distribution function (t=0, Kn=0.01)]{\includegraphics[width=0.32\textwidth]{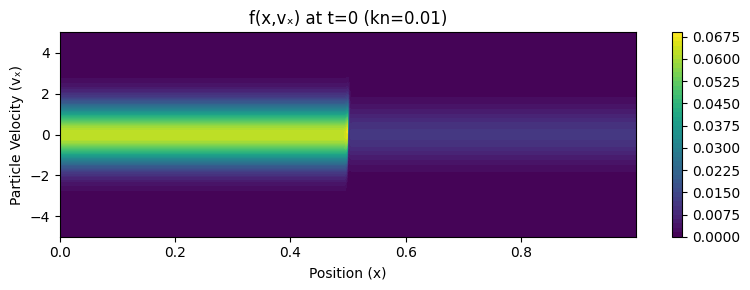}}
	\subfloat [Distribution function (t=0.1, Kn=0.01)]{\includegraphics[width=0.32\textwidth]{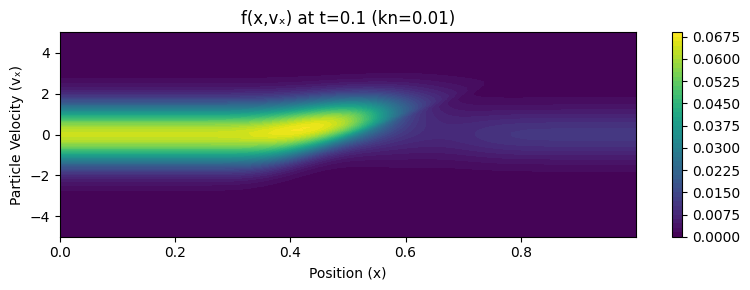}}
	\subfloat [Distribution function (t=0.2, Kn=0.01)]{\includegraphics[width=0.32\textwidth]{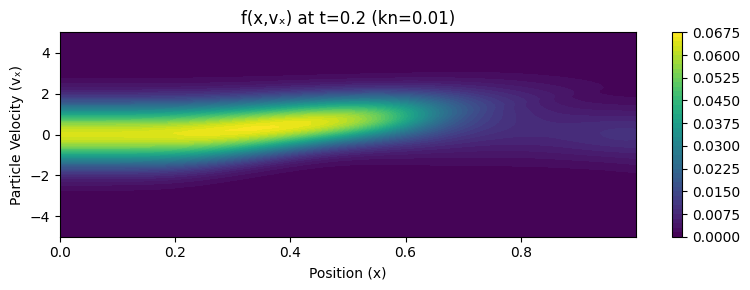}}
	\\
	\subfloat [Distribution function (t=0, Kn=1)]{\includegraphics[width=0.32\textwidth]{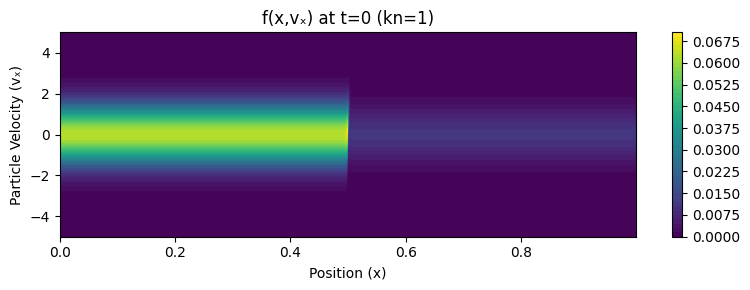}}
	\subfloat [Distribution function (t=0.1, Kn=1)]{\includegraphics[width=0.32\textwidth]{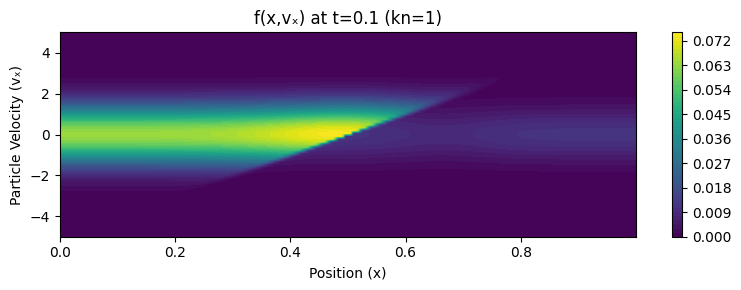}}
	\subfloat [Distribution function (t=0.2, Kn=1)]{\includegraphics[width=0.32\textwidth]{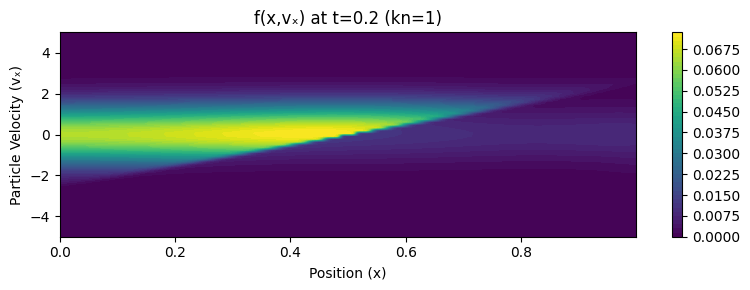}}    	  	  	

	\caption{Evolution of phase-space distribution functions (PDFs) for different Knudsen numbers.}
	\label{fig:sod_pdf}
\end{figure}

\begin{figure}[H]
\centering
\subfloat [Density (Kn$\rightarrow$0 )]{\includegraphics[width=0.282\textwidth]{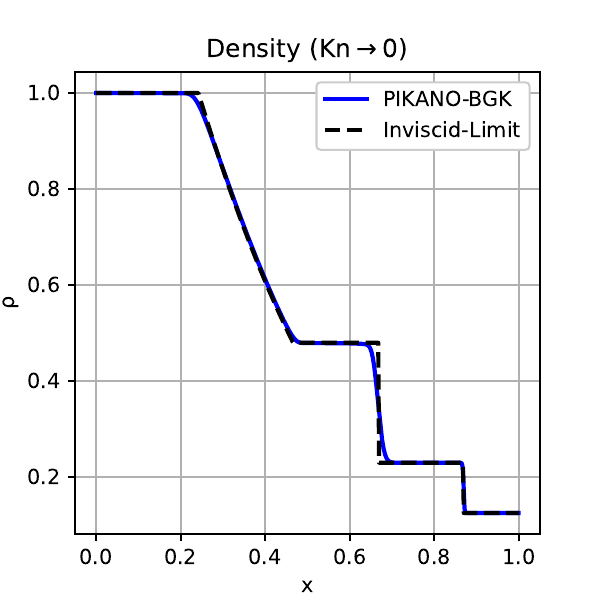}}  
\subfloat [Velocity (Kn$\rightarrow$0 )]{\includegraphics[width=0.282\textwidth]{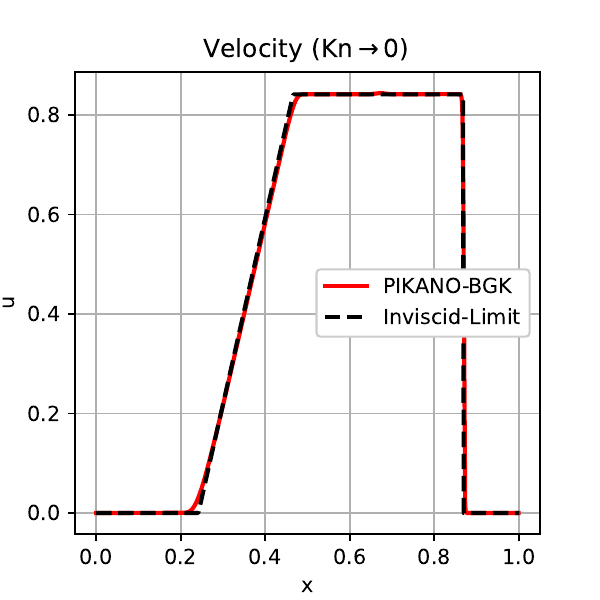}}  
\subfloat [Pressure (Kn$\rightarrow$0 )]{\includegraphics[width=0.282\textwidth]{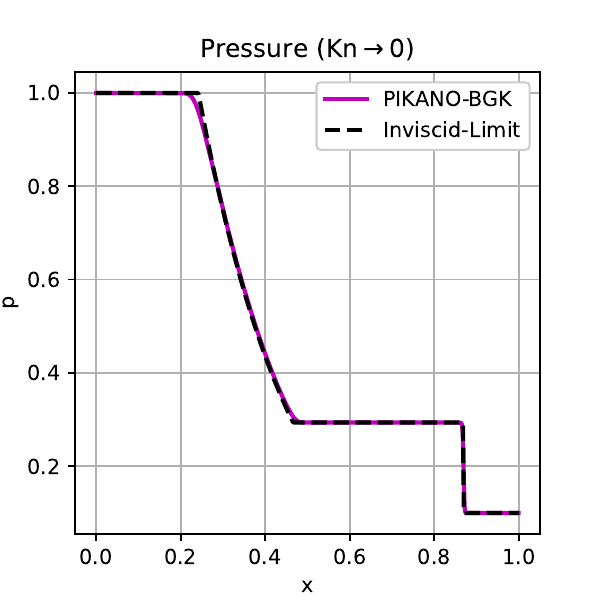}}  	
\\	
\subfloat [Density (Kn=0.001)]{\includegraphics[width=0.282\textwidth]{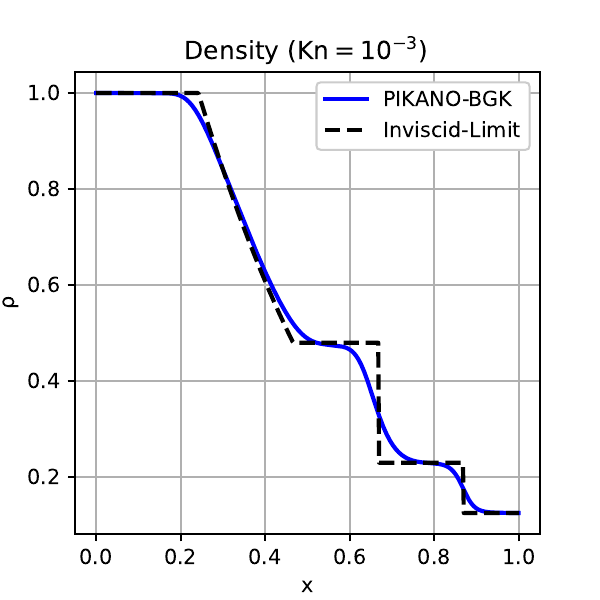}}  
\subfloat [Velocity (Kn=0.001)]{\includegraphics[width=0.282\textwidth]{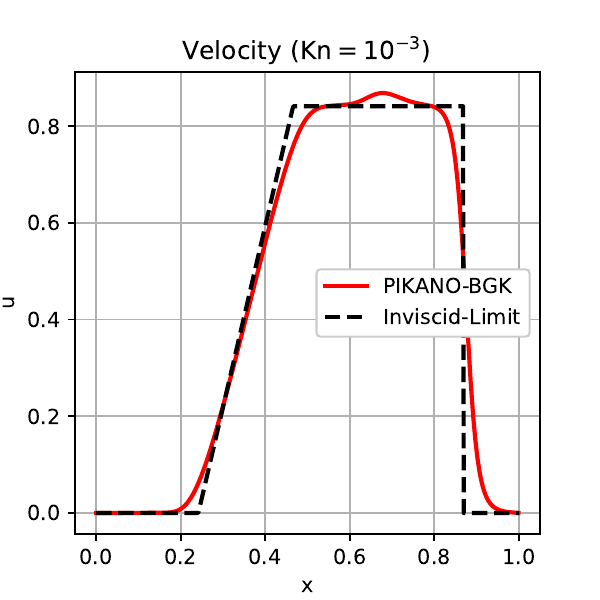}}  
\subfloat [Pressure (Kn=0.001)]{\includegraphics[width=0.282\textwidth]{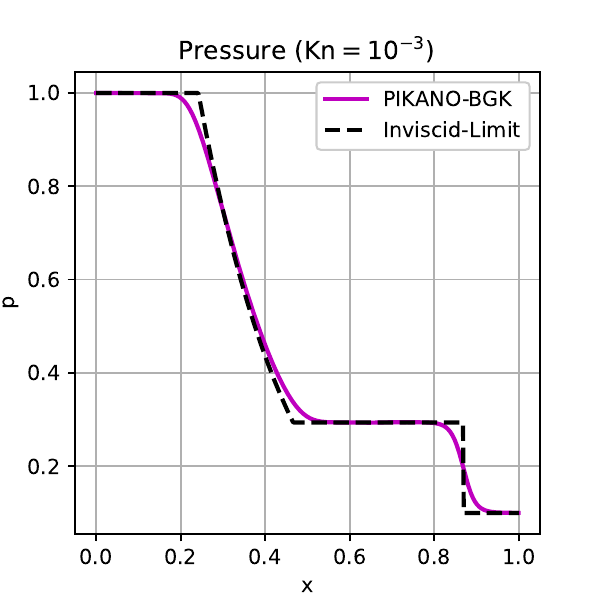}}  	
\\
\subfloat [Density (Kn=0.1)]{\includegraphics[width=0.282\textwidth]{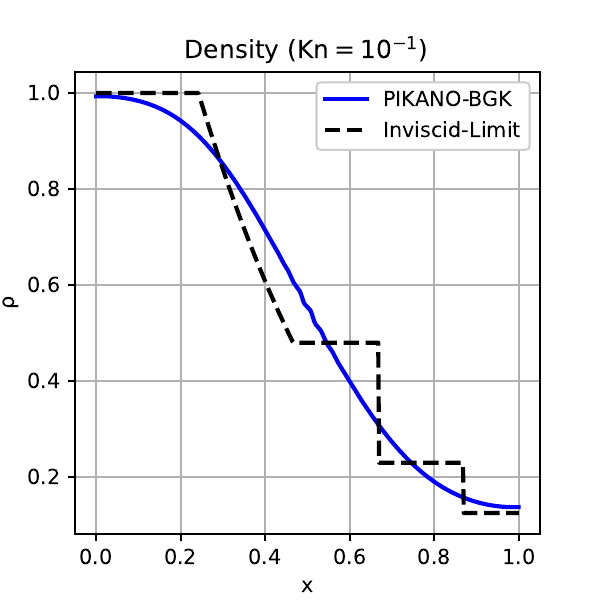}}  
\subfloat [Velocity (Kn=0.1)]{\includegraphics[width=0.282\textwidth]{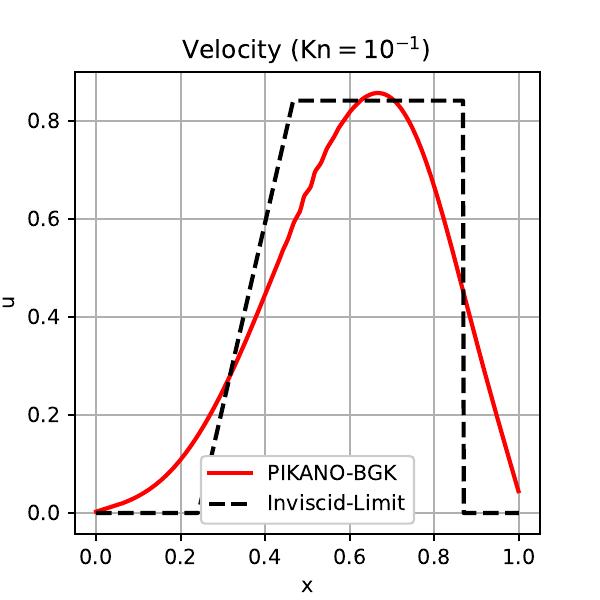}}  
\subfloat [Pressure (Kn=0.1)]{\includegraphics[width=0.282\textwidth]{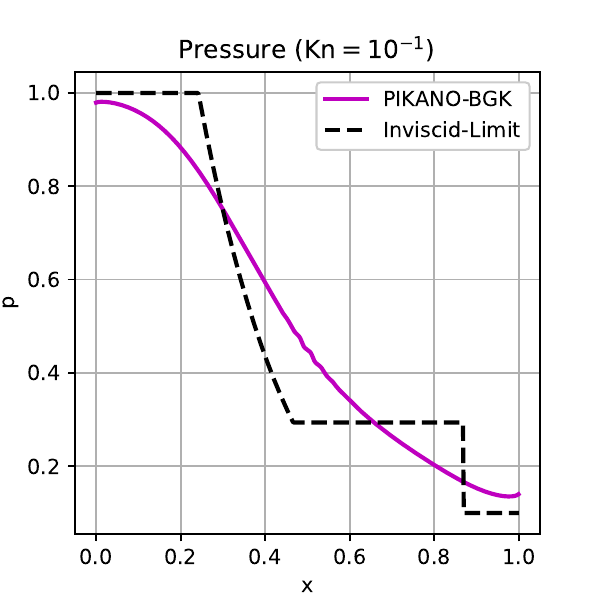}}  	
\\
\subfloat [Density (Kn=10)]{\includegraphics[width=0.282\textwidth]{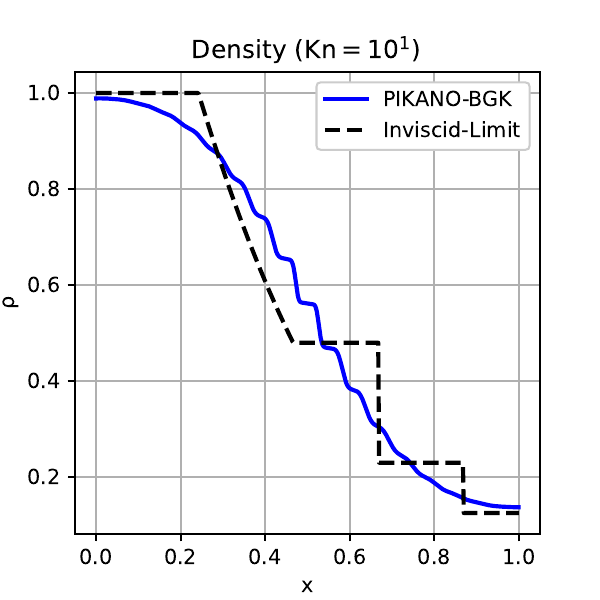}}  
\subfloat [Velocity (Kn=10)]{\includegraphics[width=0.282\textwidth]{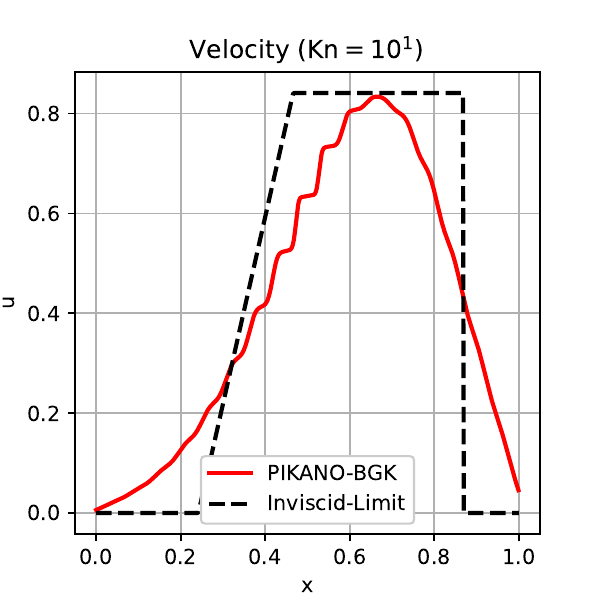}}  
\subfloat [Pressure (Kn=10)]{\includegraphics[width=0.282\textwidth]{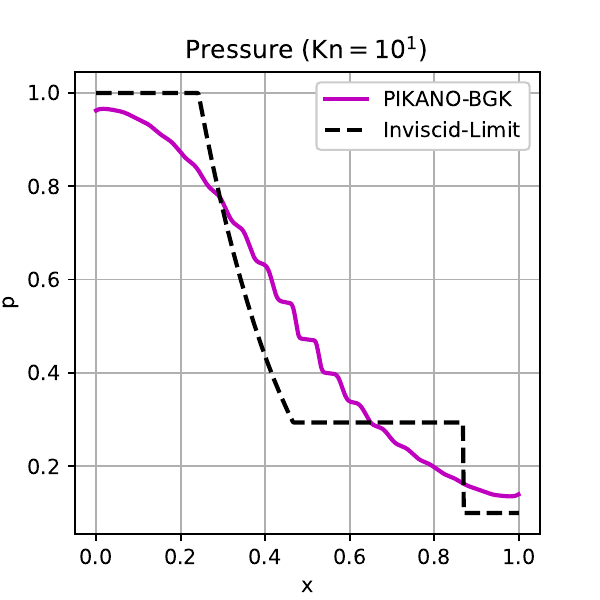}}  	

	\caption{Macroscopic properties vs.~position for Sod shock tube problem.}
	\label{fig:sod_macro}
\end{figure}

Fig.~\ref{fig:sod_pdf} shows the phase-space results, which confirm that the proposed BGK solver captures both equilibrium and non-equilibrium kinetics. At low Knudsen numbers, the distribution remains close to local Maxwellian equilibrium, whereas at higher Knudsen numbers, significant deviations and non-Maxwellian structures emerge due to reduced collisionality. Moreover, Fig.~\ref{fig:sod_macro} presents the corresponding macroscopic profiles of density, velocity, pressure, and temperature at $t=0.2$ for four representative Knudsen numbers, together with the inviscid (Euler-limit) analytical reference solution. In the near-continuum limit ($\mathrm{Kn}\to0$), the PIKANO-BGK prediction closely tracks the exact Riemann solution, correctly reproducing the rarefaction fan, the constant intermediate state, and the sharp shock front.\\ 

As the Knudsen number increases to the transitional regime ($\mathrm{Kn}=0.1$), intermolecular collisions become less frequent and non-equilibrium transport begins to influence the flow evolution: the shock thickness increases substantially, the contact discontinuity becomes progressively diffused, and the extrema of pressure and temperature are noticeably reduced relative to the inviscid prediction, consistent with the classical rarefied gas dynamics picture of shock-layer broadening with increasing Knudsen number \cite{Bird1994,ChapmanCowling1970}.\\ 

These changes reflect the increasing importance of a finite molecular mean free path, which cannot be captured by purely hydrodynamic models. For the highly rarefied case ($\mathrm{Kn}=10$), the solution is governed primarily by ballistic particle transport rather than collective fluid behavior; the classical wave pattern is largely erased, and all four macroscopic variables evolve into smooth profiles without distinct discontinuities, since information now propagates predominantly through molecular free-streaming rather than hydrodynamic wave interactions. 

\begin{figure}[H]
	\centering
	\subfloat [Density evolution (Kn=$10^{-4}$)  ]{\includegraphics[width=0.32\textwidth]{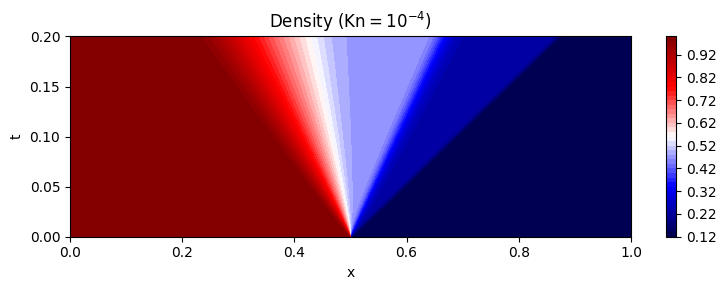}}  
	\subfloat [Density evolution (Kn=0.01) ]{\includegraphics[width=0.32\textwidth]{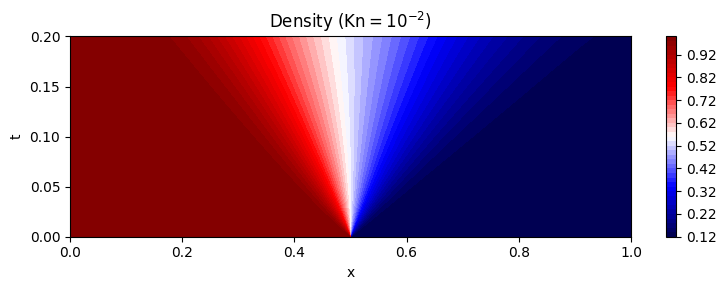}}
	\subfloat [Density evolution (Kn=1) ]{\includegraphics[width=0.32\textwidth]{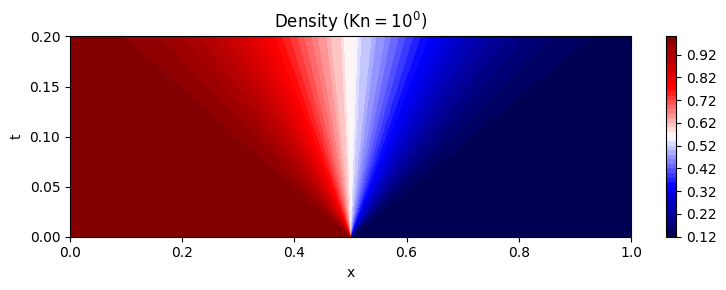}}
	\\  
	\subfloat [Velocity evolution (Kn=$10^{-4}$)]{\includegraphics[width=0.32\textwidth]{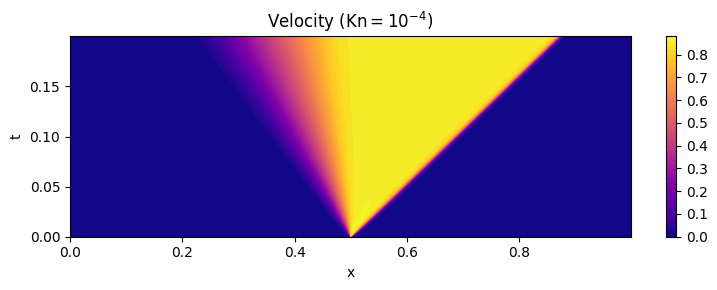}}  	
	\subfloat [Velocity evolution (Kn=0.01)]{\includegraphics[width=0.32\textwidth]{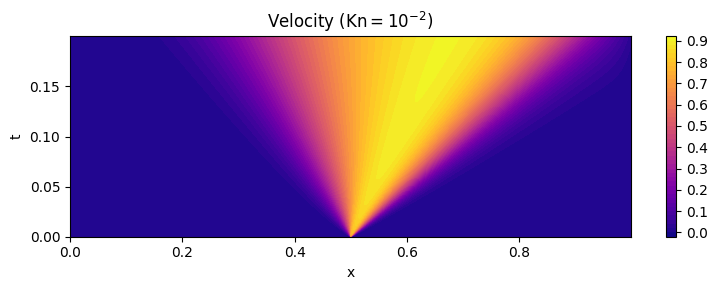}}
	\subfloat [Velocity evolution (Kn=1)]{\includegraphics[width=0.32\textwidth]{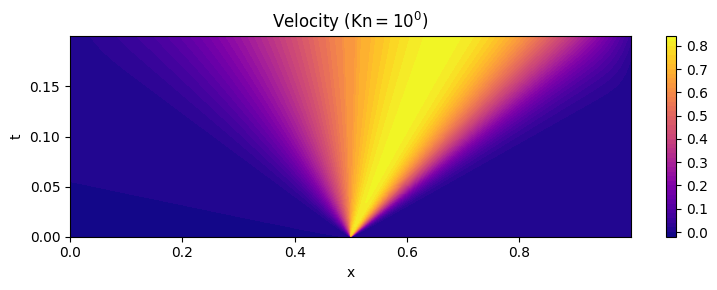}}
	\\
	\subfloat [Pressure evolution (Kn=$10^{-4}$)]{\includegraphics[width=0.32\textwidth]{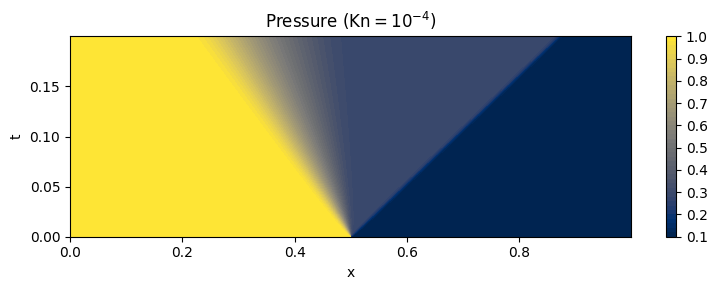}}
	\subfloat [Pressure evolution (Kn=0.01)]{\includegraphics[width=0.32\textwidth]{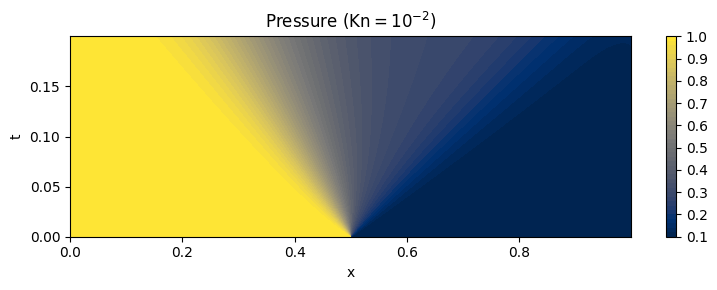}} 
	\subfloat [Pressure evolution (Kn=1)]{\includegraphics[width=0.32\textwidth]{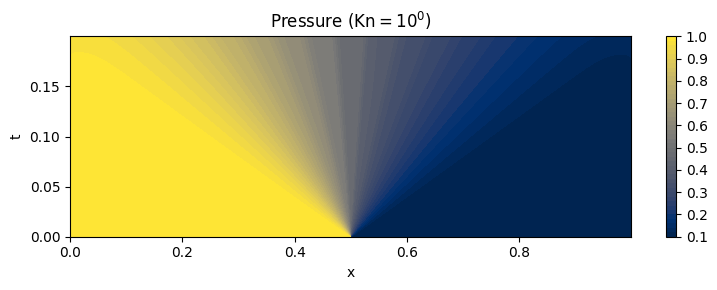}}  	 

	\caption{Macroscopic properties evolution for different Knudsen numbers.}
	\label{fig:sod_macro_contour}
\end{figure}

\noindent Fig.~\ref{fig:sod_macro_contour} presents the corresponding space-time ($x$-$t$) evolution of density, velocity, pressure, and temperature for three representative Knudsen numbers, illustrating the development and propagation of the characteristic wave structures under varying degrees of rarefaction.\\ 

At $\mathrm{Kn}=10^{-4}$, the characteristic lines bounding the rarefaction fan, contact discontinuity, and shock front remain sharp and well separated throughout the simulated time window, consistent with classical inviscid wave propagation. As $\mathrm{Kn}$ increases to $0.01$ and then to $1$, the boundaries between these regions visibly broaden into diffuse fronts rather than sharp characteristic lines, and the overall disturbance cone spreads over a wider portion of the domain at a given time, directly visualizing the progressive loss of a purely hydrodynamic wave structure as collisionality decreases.\\

\begin{figure}[H]
	\centering
	\subfloat [N.~Stress (Kn=$10^{-4}$)  ]{\includegraphics[width=0.3\textwidth]{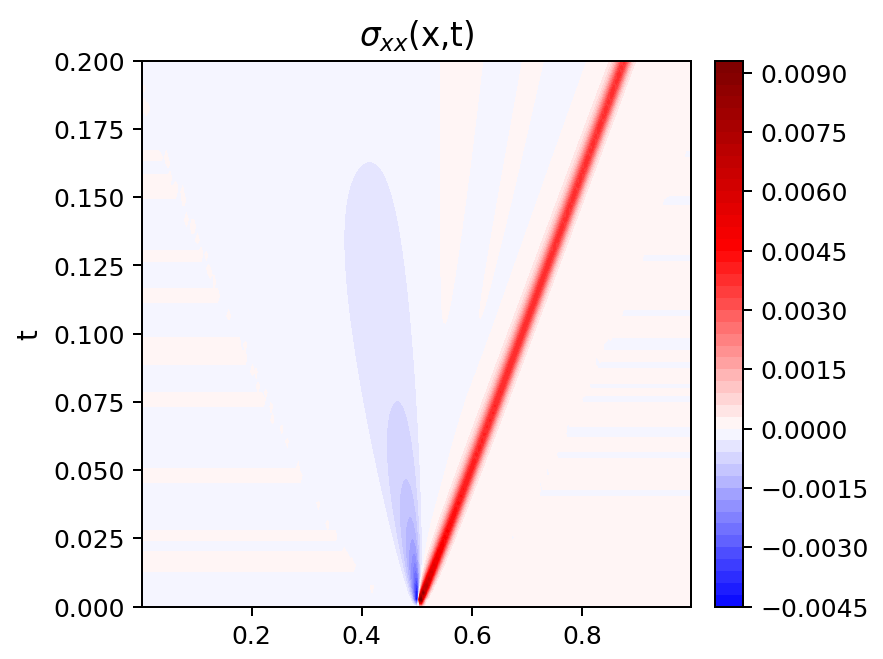}}  
	\subfloat [N.~Stress (Kn=$10^{-2}$) ]{\includegraphics[width=0.3\textwidth]{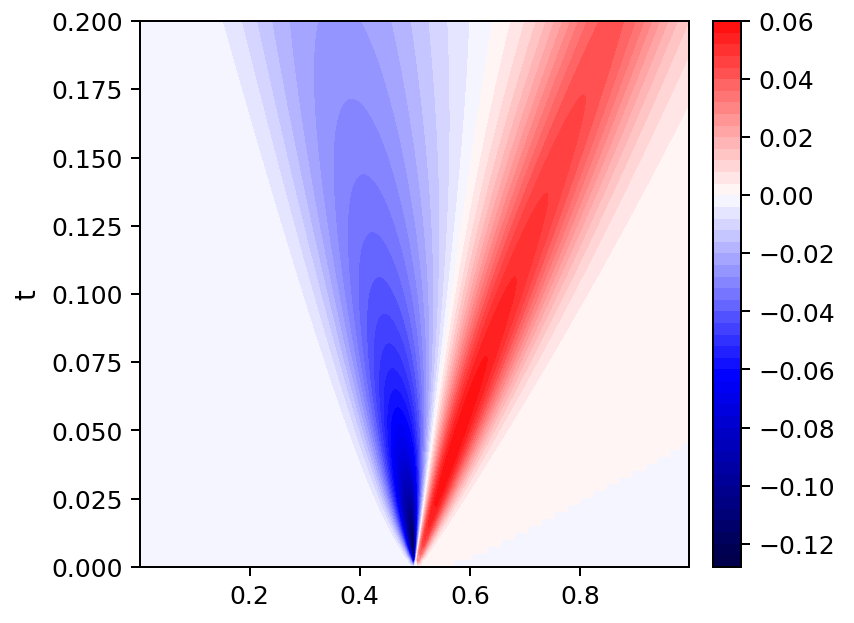}}
	\subfloat [N.~Stress (Kn=1) ]{\includegraphics[width=0.3\textwidth]{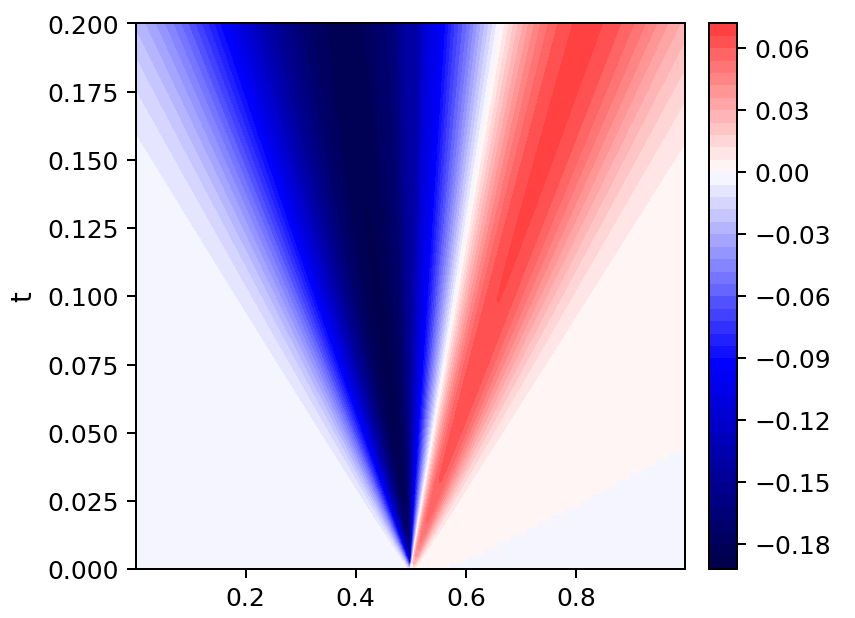}}
	\\  
	\subfloat [Heat Flux (Kn=$10^{-4}$)]{\includegraphics[width=0.3\textwidth]{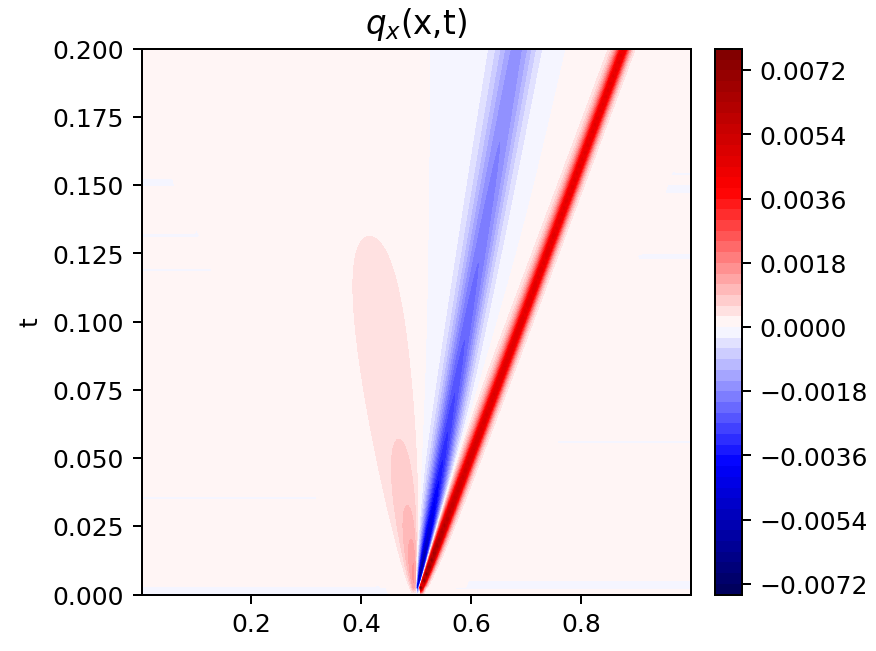}}  	
	\subfloat [Heat Flux (Kn=$10^{-2}$)]{\includegraphics[width=0.3\textwidth]{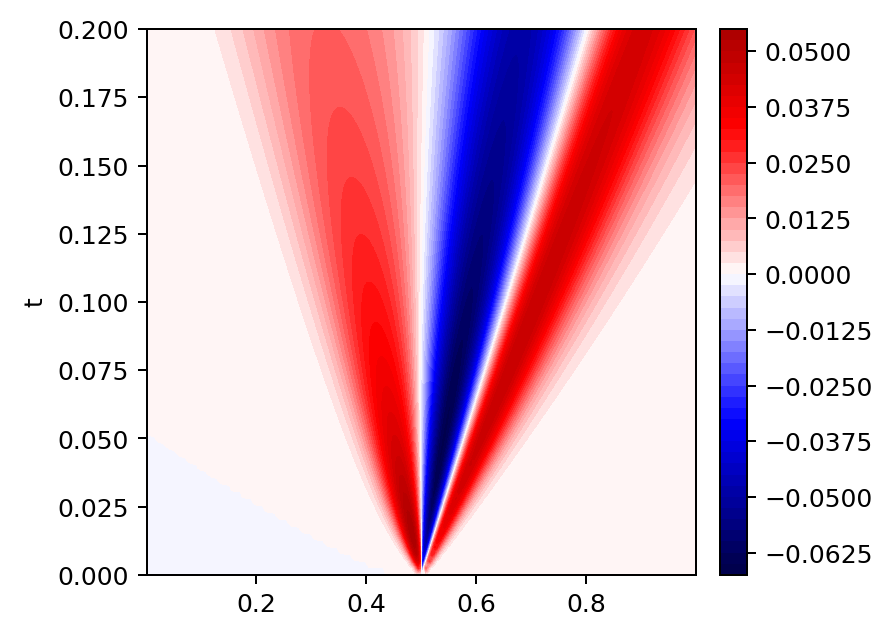}}
	\subfloat [Heat Flux (Kn=1)]{\includegraphics[width=0.3\textwidth]{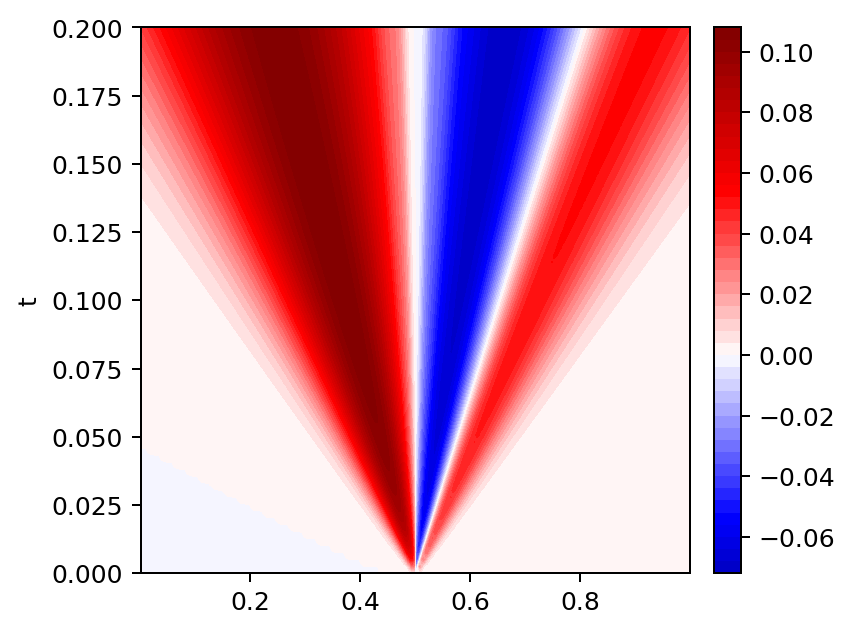}}
	\\
	\subfloat [Non-equ. (Kn=$10^{-4}$)]{\includegraphics[width=0.3\textwidth]{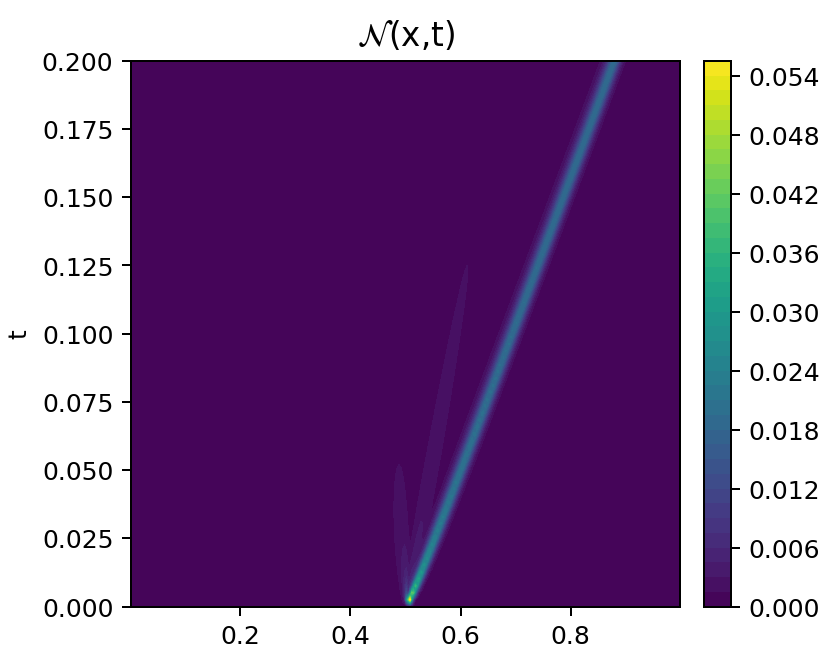}}
	\subfloat [Non-equ. (Kn=$10^{-2}$)]{\includegraphics[width=0.3\textwidth]{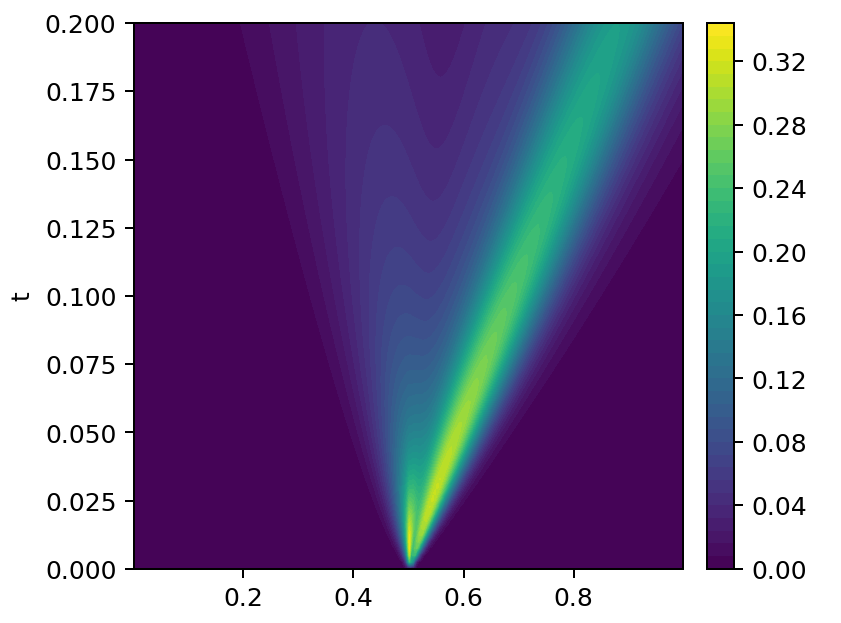}} 
	\subfloat [Non-equ. (Kn=1)]{\includegraphics[width=0.3\textwidth]{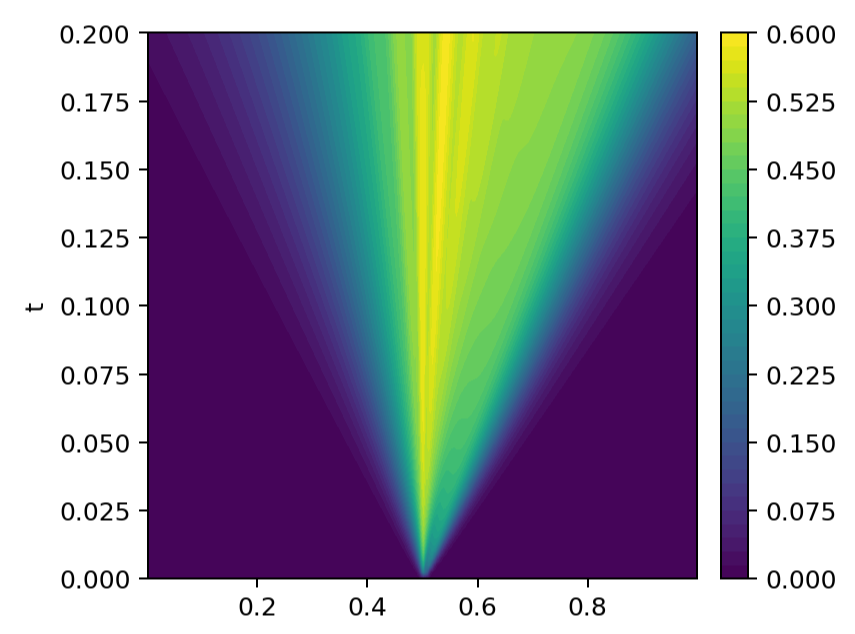}}  
	\caption{Time-space evolution of kinetic diagnostics for Sod shock tube problem (Normal kinetic stress, kinetic heat flux and non-equilibrium indicator respectively).}
	\label{fig:sod_kinetic_contour}
\end{figure}

Fig.~\ref{fig:sod_kinetic_contour} complements the macroscopic evolution of Fig.~\ref{fig:sod_macro_contour} with the corresponding kinetic diagnostics: the streamwise normal stress $\sigma_{xx}$, the heat flux $q_x$, and the non-equilibrium deviation measure $\mathcal{N}$, each shown in the space-time plane at three representative Knudsen numbers ($10^{-4}$, $10^{-2}$, and $1$). At $\mathrm{Kn}=10^{-4}$, all three quantities remain confined to a razor-thin locus tracing the shock and contact characteristics, consistent with the near-equilibrium, near-inviscid limit in which $\sigma_{xx}$ and $q_x$ should vanish away from these fronts. 

\begin{figure}[H]
	\centering
	\subfloat [Density ($\mathrm{Kn}_{\mathrm{ref}}=0.0018054$)]{\includegraphics[width=0.35\textwidth]{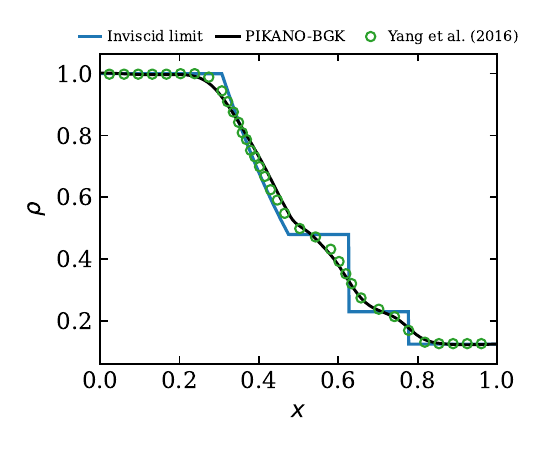}}
	\subfloat [Temperature ($\mathrm{Kn}_{\mathrm{ref}}=0.0018054$)]{\includegraphics[width=0.35\textwidth]{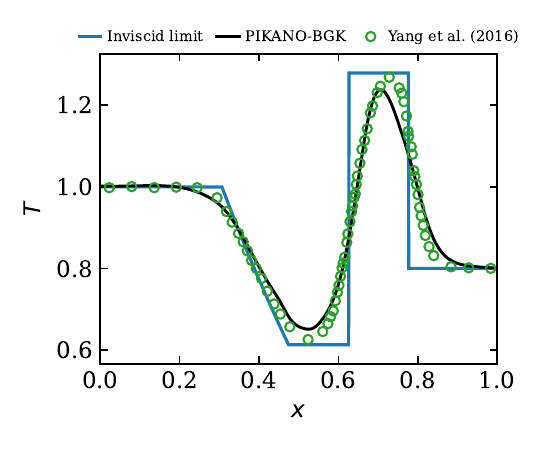}}
	\\
	\subfloat [Density ($\mathrm{Kn}_{\mathrm{ref}}=18.054$)]{\includegraphics[width=0.35\textwidth]{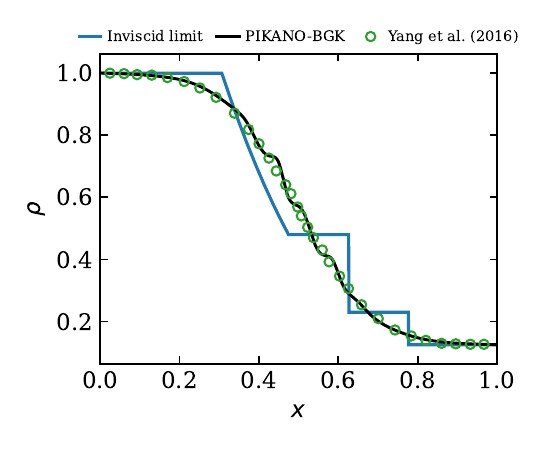}}
	\subfloat [Temperature ($\mathrm{Kn}_{\mathrm{ref}}=18.054$)]{\includegraphics[width=0.35\textwidth]{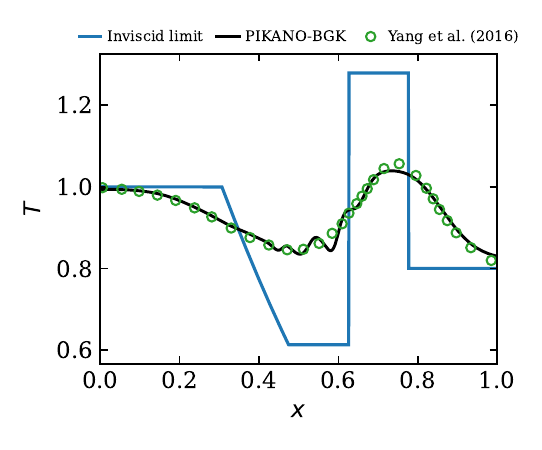}}
	\caption[Sod shock tube validation]{Validation of PIKANO-BGK for Sod shock tube against the solution of Yang et al.~\cite{Yang2016DVM} at $t=0.15$, $\mathrm{Kn}_{\mathrm{ref}}=0.0018054$ (top) and $\mathrm{Kn}_{\mathrm{ref}}=18.054$ (bottom).}
	\label{fig:sod_yang}
\end{figure}

\paragraph{Validation against an independent discrete-velocity reference.}
The PIKANO predictions are also additionally compared with the published discrete-velocity solutions of Yang et al.~\cite{Yang2016DVM}. The reference configuration uses the initial states of Eq.~\eqref{eq:sod_initial_macro}, hard-sphere molecules ($\gamma=5/3$), and reports density and temperature at $t=0.15$ for $\mathrm{Kn}_{\mathrm{ref}}=0.0018054$ (near-continuum) and $\mathrm{Kn}_{\mathrm{ref}}=18.054$ (near free-molecular). With the reference velocity $\sqrt{2RT_{\mathrm{ref}}}$ and $T_{\mathrm{ref}}=T_L/2$ used in Refs.~\cite{Yang2016DVM}, the density, velocity, pressure, time, and plotted temperature $T=p/\rho$ coincide with the present non-dimensional variables, therefore only the Knudsen number has to be converted. The reference Knudsen number is based on the VHS mean free path of Bird~\cite{Bird1994}, $\lambda=2(5-2\omega)(7-2\omega)\mu/[15\rho(2\pi RT)^{1/2}]$, whereas Eq.~\eqref{eq:tau_kn} corresponds to $\lambda=(\mu/p)(\pi RT/2)^{1/2}$; for hard-sphere molecules ($\omega=1/2$) the two definitions are related by Eq.~\eqref{eq:kn_mapping}.
\begin{equation}
	\mathrm{Kn}=\frac{5\pi}{16}\,\mathrm{Kn}_{\mathrm{ref}}\approx0.9817\,\mathrm{Kn}_{\mathrm{ref}},
	\label{eq:kn_mapping}
\end{equation}
Hence, the operator is queried at $\mathrm{Kn}=1.7724\times10^{-3}$ and $\mathrm{Kn}=17.72$ with $\omega=1/2$. The reference points were extracted from the published results; estimated from the known uniform states (e.g.\ the right-hand density $\rho_R=0.125$, recovered as $0.1265$, and the Rankine-Hugoniot downstream states of the normal shock, recovered to within $0.3\%$), is approximately $0.002$ in $\rho$ and $T$ for the Sod problem, which is small compared with the differences discussed below. The first value lies inside the training interval, whereas the second lies above the upper training bound $\mathrm{Kn}_{\max}=10$ and is therefore an extrapolation test of the production operator. Both comparisons use the production Chebyshev-KAN operator of Section~\ref{sec:training} without any retraining, evaluated at $t=0.15$, which coincides with the training time horizon. Fig.~\ref{fig:sod_yang} compares the PIKANO prediction with the reference solution and with the inviscid limit. In the near-continuum case, the PIKANO density follows the reference points through the rarefaction fan, the contact region, and the shock, with relative $L_2$ errors of $2.2\%$ in density and $3.3\%$ in temperature (Table~\ref{tab:yang_errors}). The largest deviations are located at the shock, where the PIKANO temperature peak ($T\approx1.24$) is slightly lower and broader than the reference peak ($T\approx1.27$); this smoothing of the steepest gradient is the expected behaviour of a smooth global network representation. In the near free-molecular case, the PIKANO profiles reproduce the smooth density decay and the characteristic temperature minimum near $x\approx0.5$ and maximum near $x\approx0.75$, with errors of $1.9\%$ in density and $1.2\%$ in temperature, even though this Knudsen number lies outside the training interval; small spurious oscillations near $x\approx0.45$--$0.6$ are, however, present in this extrapolated case and are absent at the in-range Knudsen number.\\

\subsection{Normal-Shock Structure and Kinetic Non-Equilibrium}
\label{sec:normal_shock}

The steady normal shock wave problem is a classical benchmark in compressible kinetic gas dynamics used to investigate non-equilibrium effects in stationary shock structures. In this configuration, a planar shock wave is fixed in space at $x = 0.5$ within a one-dimensional computational domain. The flow is characterized by a uniform supersonic upstream state and a subsonic downstream state, connected through a finite-thickness shock layer that emerges naturally from kinetic relaxation processes. The upstream flow is prescribed by a supersonic equilibrium Maxwellian characterized by a Mach number $M_1 = 2$. For the stationary-shock configuration used here, the downstream equilibrium state is prescribed consistently with the Rankine-Hugoniot relations and is used together with the upstream state to construct the initial and boundary distributions. The kinetic solution is therefore not used to determine the far-field downstream state; rather, it resolves the finite-thickness non-equilibrium shock layer connecting two prescribed, thermodynamically consistent equilibrium states. The initial distribution for the steady normal shock is specified by Eq.~\eqref{eq:shock_initial_distribution}.
\begin{equation}
	f(x,v,0) = f^{\mathrm{eq}}(\rho_1, u_1, T_1),
\label{eq:shock_initial_distribution}
\end{equation} 
which evolves under the competing effects of free molecular transport and collisions, ultimately leading to the formation of a stationary shock structure centered at $x = 0.5$. The upstream (pre-shock) Mach number is defined by Eq.~\eqref{eq:mach_number}.
\begin{equation}
	M_1 = \frac{u_1}{\sqrt{\gamma R T_1}} > 1,
\label{eq:mach_number}
\end{equation}
where $\gamma$ is the heat capacity ratio and $R$ is the gas constant. The downstream (post-shock) Mach number $M_2 < 1$ and the corresponding downstream macroscopic state are determined from the upstream state through the Rankine-Hugoniot conservation laws. The resulting upstream and downstream states are then imposed in the piecewise initial/boundary construction of Eq.~\eqref{eq:shock_boundary_state}.
\begin{equation}
	(\rho,u,p)(x) =
	\begin{cases}
		(\rho_1,u_1,p_1), & x<0.5, \\
		(\rho_2,u_2,p_2), & x>=0.5
	\end{cases}
\label{eq:shock_boundary_state}
\end{equation}

\begin{figure}[H]
	\centering
	\subfloat [Distribution function (Kn=$10^{-4}$)]{\includegraphics[width=0.325\textwidth]{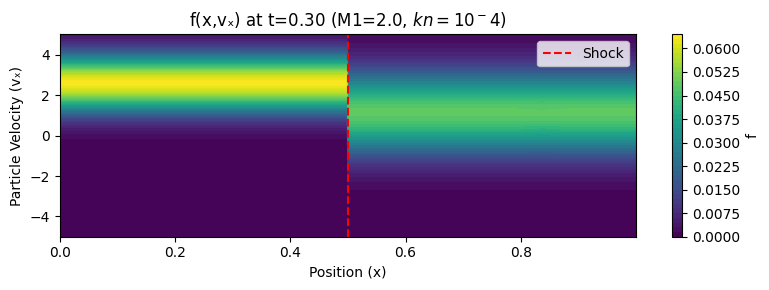}}  
	\subfloat [Distribution function (Kn=0.01)]{\includegraphics[width=0.325\textwidth]{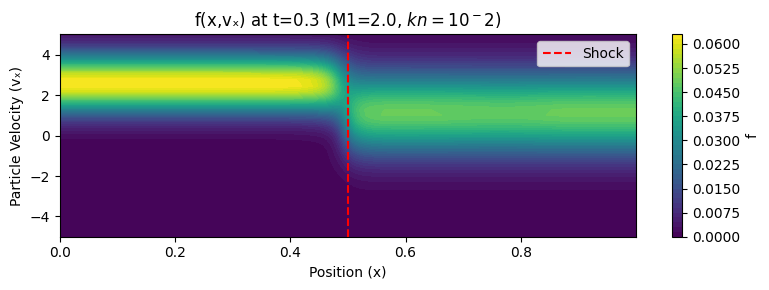}}  
	\subfloat [Distribution function (Kn=0.05)]{\includegraphics[width=0.325\textwidth]{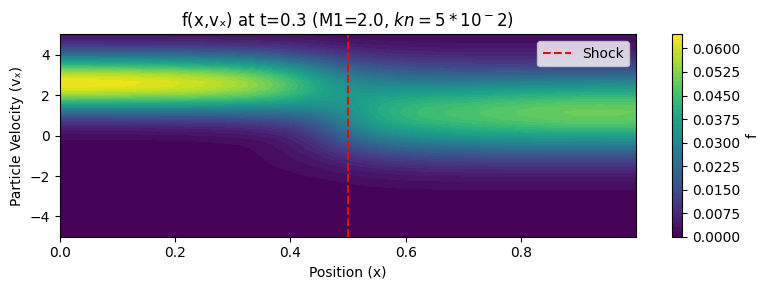}}  	
	\\ 	  	
	\subfloat [Distribution function (Kn=0.1)]{\includegraphics[width=0.325\textwidth]{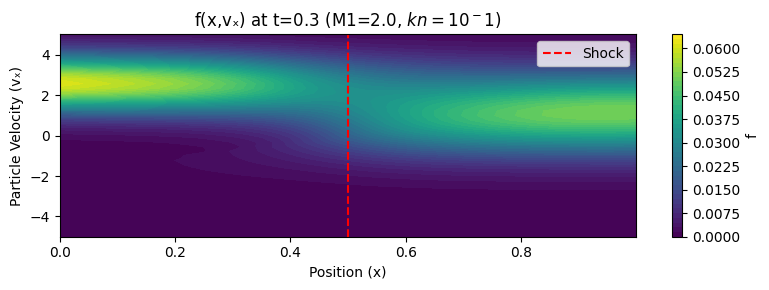}}  
	\subfloat [Distribution function (Kn=0.5)]{\includegraphics[width=0.325\textwidth]{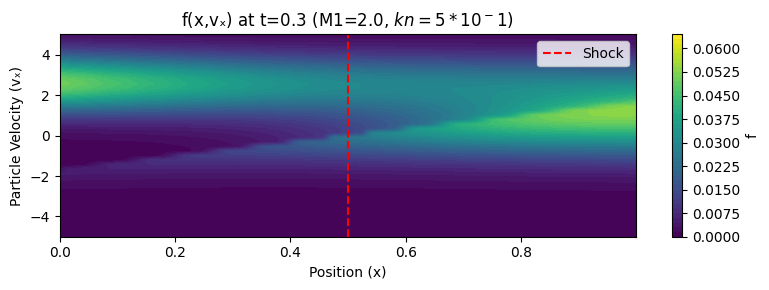}}  
	\subfloat [Distribution function (Kn=1)]{\includegraphics[width=0.325\textwidth]{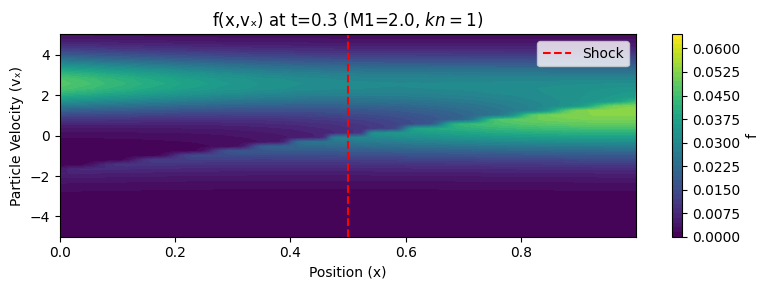}}  	

	\caption[Normal shock distribution functions]{Phase-space distribution functions for normal shock problem ($M_{1}=2$, t=0.3).}
	\label{fig:normalshock_pdf}
\end{figure}

\begin{figure}[H]
	\centering
	\subfloat [Density (Kn=$10^{-4}$)]{\includegraphics[width=0.282\textwidth]{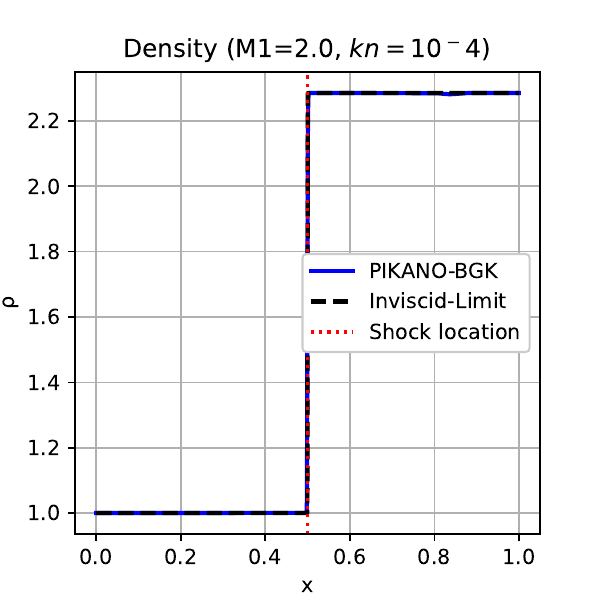}}  
	\subfloat [Velocity (Kn=$10^{-4}$)]{\includegraphics[width=0.282\textwidth]{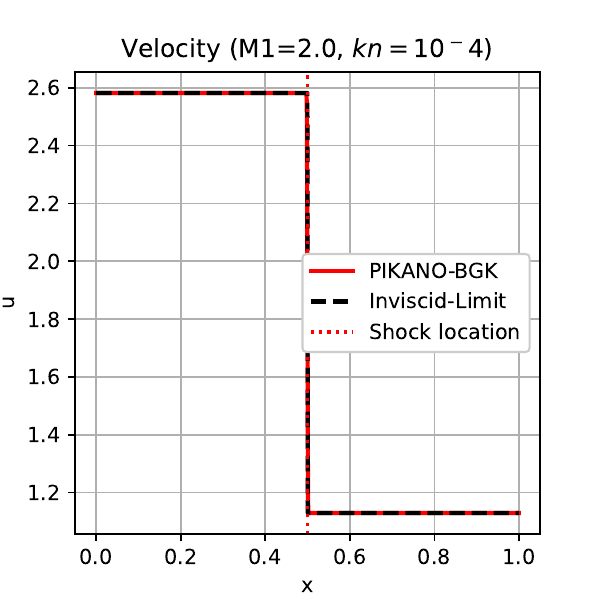}}  
	\subfloat [Pressure (Kn=$10^{-4}$)]{\includegraphics[width=0.282\textwidth]{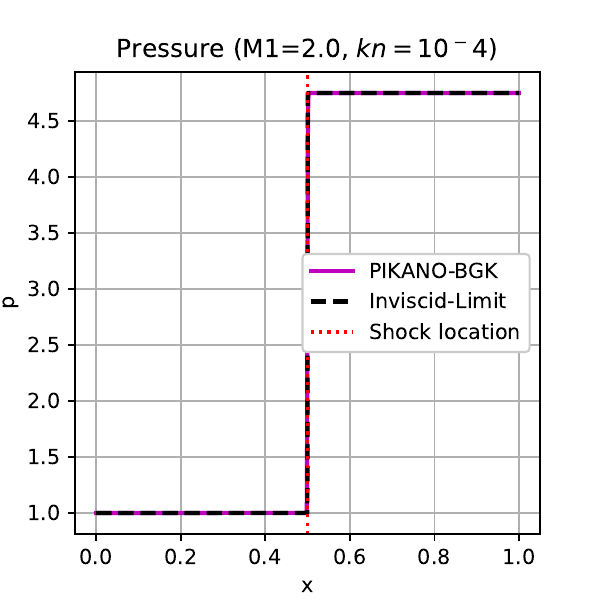}}  	
	\\	
	\subfloat [Density (Kn=0.01)]{\includegraphics[width=0.282\textwidth]{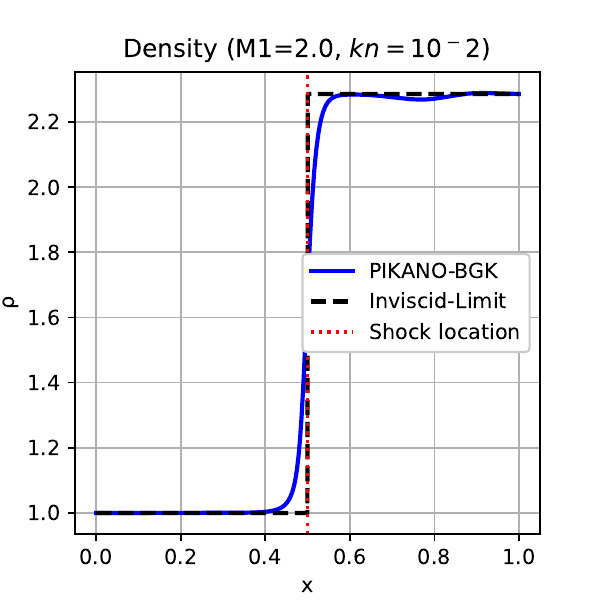}}  
	\subfloat [Velocity (Kn=0.01)]{\includegraphics[width=0.282\textwidth]{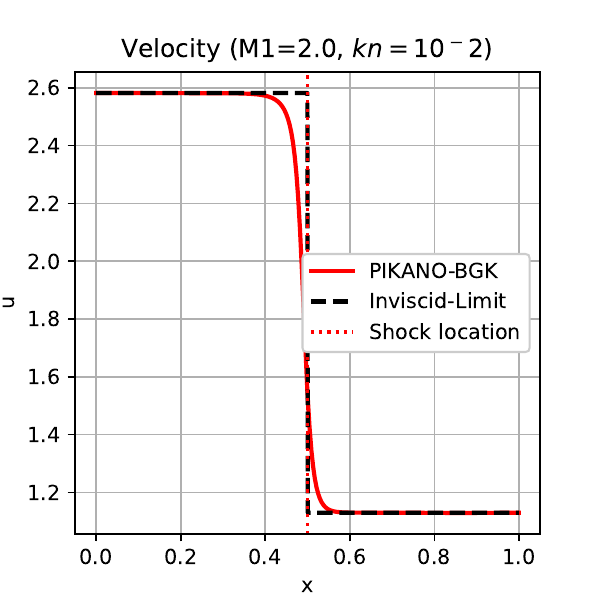}}  
	\subfloat [Pressure (Kn=0.01)]{\includegraphics[width=0.282\textwidth]{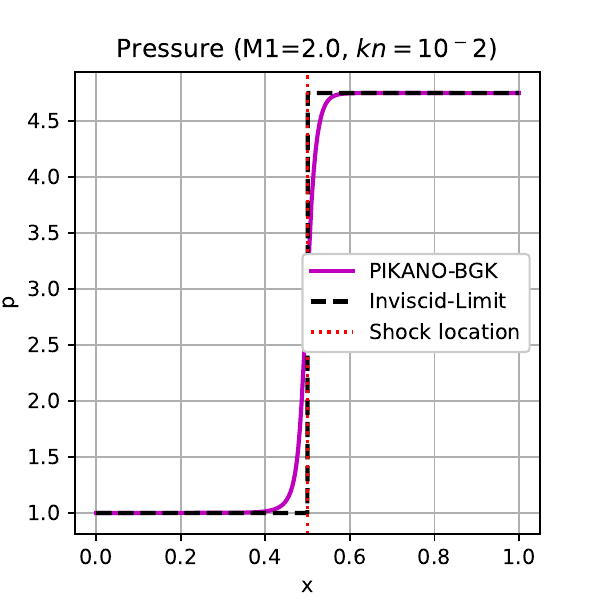}}  	
	\\
	\subfloat [Density (Kn=0.05)]{\includegraphics[width=0.282\textwidth]{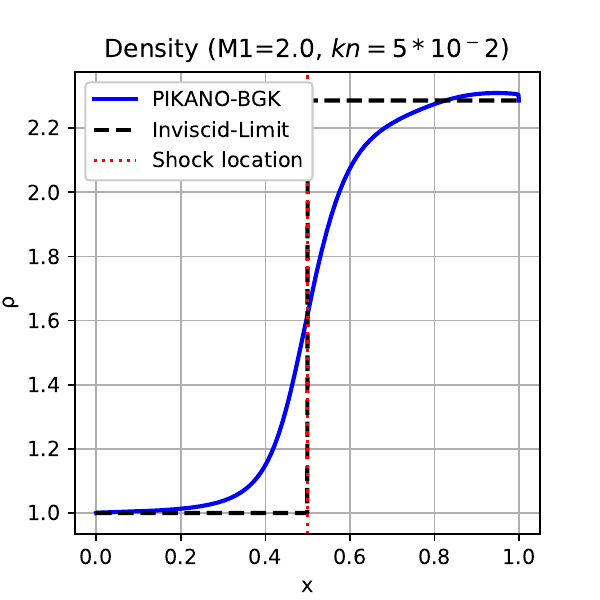}}  
	\subfloat [Velocity (Kn=0.05)]{\includegraphics[width=0.282\textwidth]{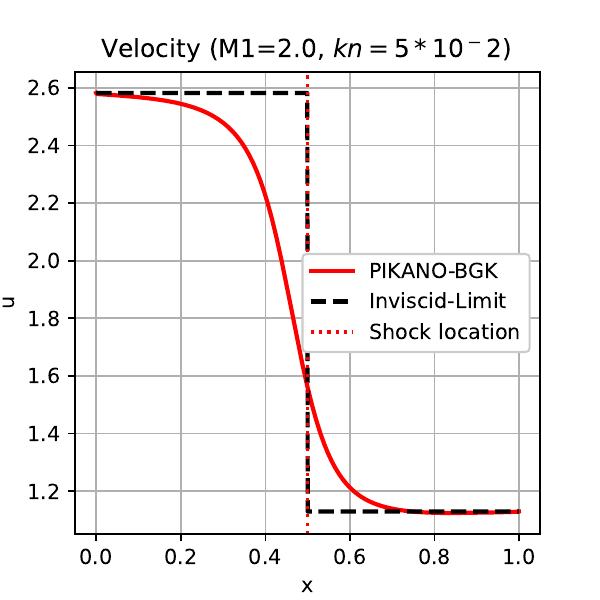}}  
	\subfloat [Pressure (Kn=0.05)]{\includegraphics[width=0.282\textwidth]{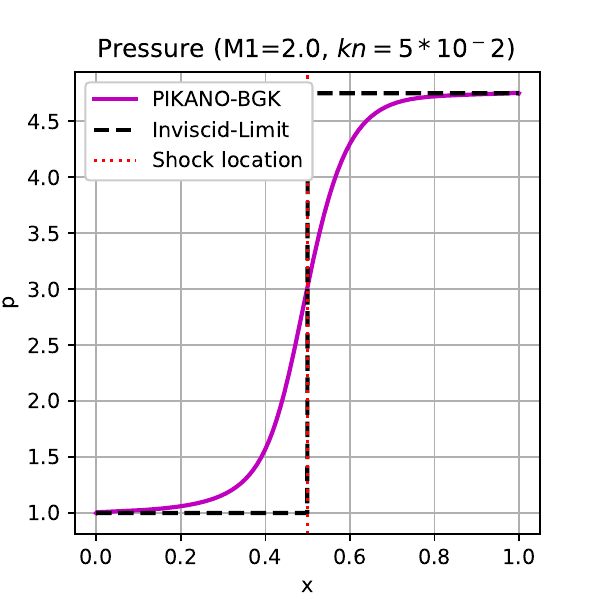}}  	
	\\
	\subfloat [Density (Kn=0.1)]{\includegraphics[width=0.282\textwidth]{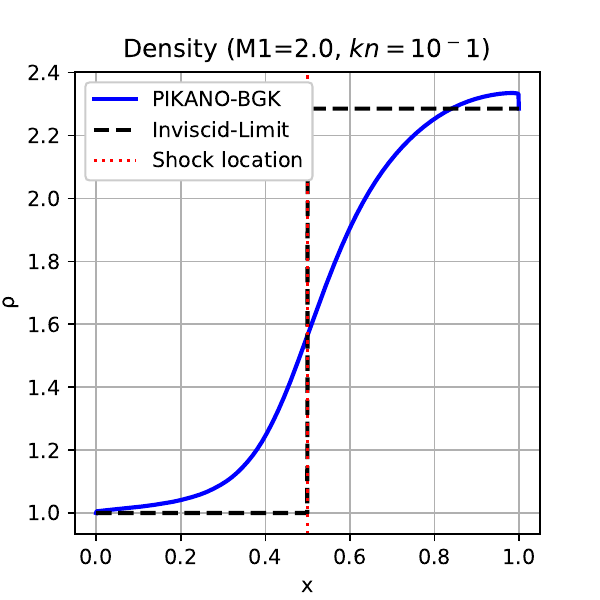}}  
	\subfloat [Velocity (Kn=0.1)]{\includegraphics[width=0.282\textwidth]{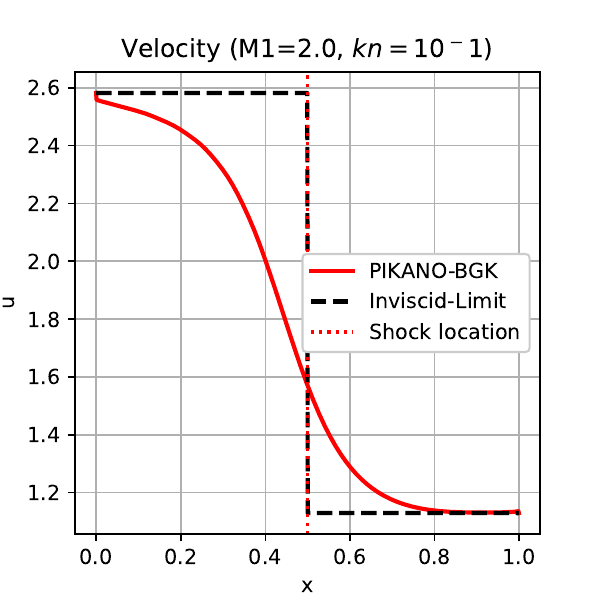}}  
	\subfloat [Pressure (Kn=0.1)]{\includegraphics[width=0.282\textwidth]{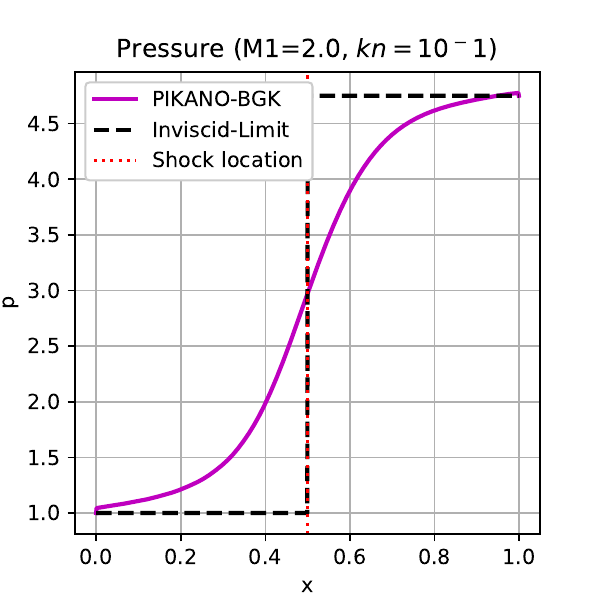}}  	

	\caption[Normal shock macroscopic properties]{Macroscopic properties for steady normal shock wave problem ($M_{1}$=2, t=0.3).}
	\label{fig:normalshock_macro}
\end{figure}

\noindent Fig.~\ref{fig:normalshock_pdf} shows the corresponding phase-space distribution function across the shock layer for six Knudsen numbers spanning $10^{-4}$ to $1$. At $\mathrm{Kn}=10^{-4}$, the distribution exhibits a sharp, near-discontinuous transition at $x=0.5$ between the narrow, high-velocity upstream population and the broader, lower-velocity downstream population, consistent with a shock layer that is thin compared to the domain. As the Knudsen number increases, this transition visibly broadens in $x$, and at $\mathrm{Kn}=1$ the distribution varies smoothly and continuously across the shock region, reflecting the fact that particles now travel, on average, a distance comparable to the domain length between collisions. Also, Fig.~\ref{fig:normalshock_macro} shows the corresponding macroscopic profiles of density, velocity, pressure, and temperature at $t=0.3$, together with the inviscid Rankine-Hugoniot jump and the fitted shock location. At $\mathrm{Kn}=10^{-4}$, the PIKANO-BGK prediction reproduces an essentially discontinuous jump at $x=0.5$ that matches the Rankine-Hugoniot values on both sides to within the resolution of the plot, confirming that the kinetic formulation recovers the correct macroscopic jump conditions in the near-continuum limit. As $\mathrm{Kn}$ increases through $0.01$, $0.05$, and $0.1$, the jump progressively smooths into a continuous sigmoidal profile centered near the nominal shock location, with the transition width growing monotonically with $\mathrm{Kn}$; this broadening is the macroscopic signature of the increasing shock thickness expected as the mean free path grows relative to the shock layer. 

\begin{figure}[H]
	\centering
	\subfloat [Density (Kn=0.01)]{\includegraphics[width=0.32\textwidth]{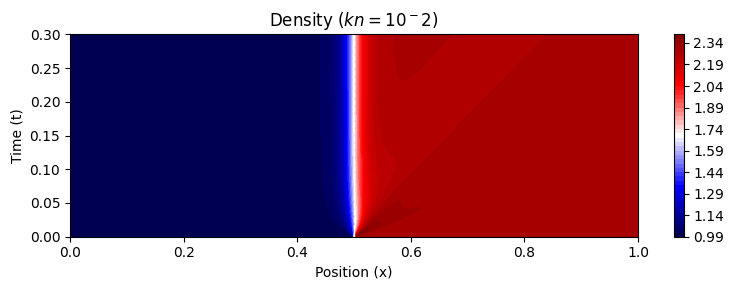}}
	\subfloat [Density (Kn=0.1)]{\includegraphics[width=0.32\textwidth]{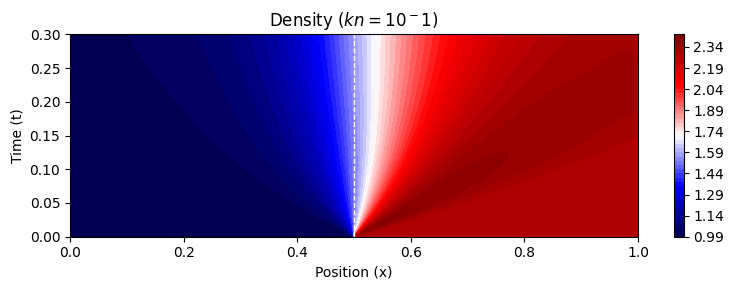}}  
	\subfloat [Density (Kn=1)]{\includegraphics[width=0.32\textwidth]{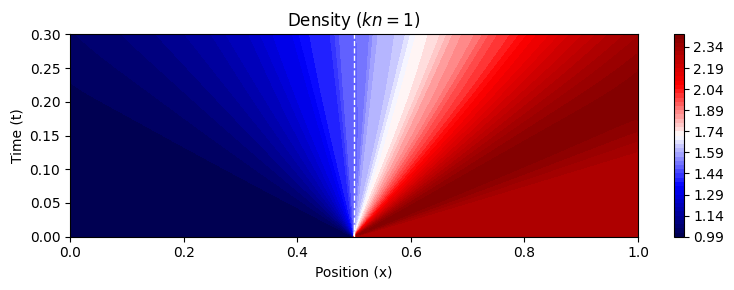}}
	\\  
	\subfloat [Velocity (Kn=0.01)]{\includegraphics[width=0.32\textwidth]{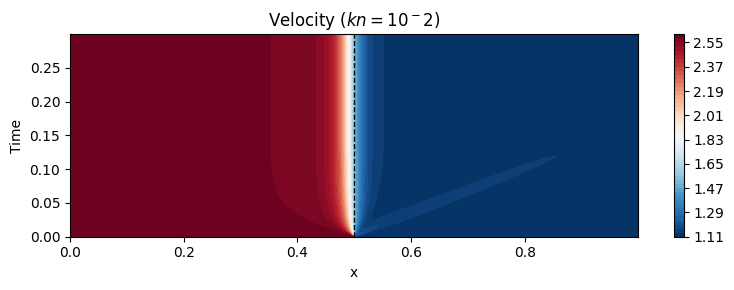}}
	\subfloat [Velocity (Kn=0.1)]{\includegraphics[width=0.32\textwidth]{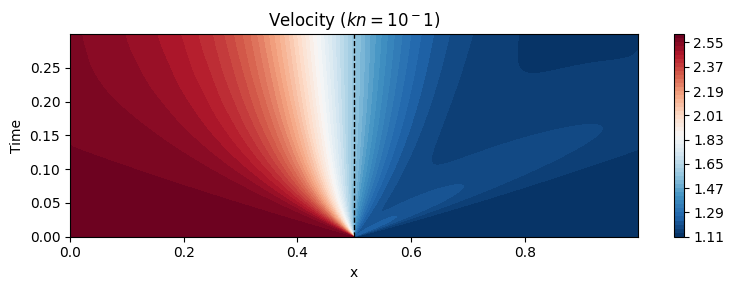}}  
	\subfloat [Velocity (Kn=1)]{\includegraphics[width=0.32\textwidth]{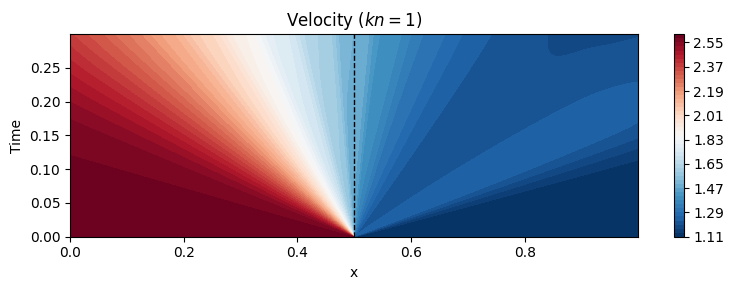}}
	\\
	\subfloat [Pressure (Kn=0.01)]{\includegraphics[width=0.32\textwidth]{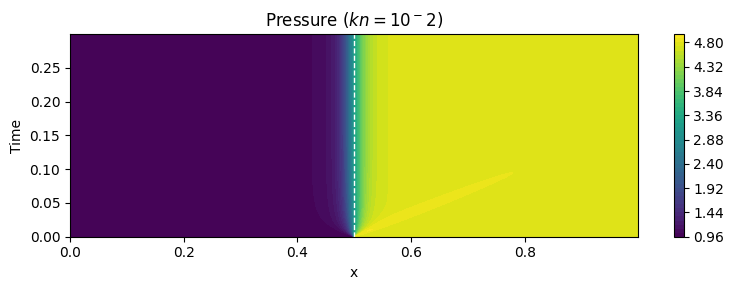}}
	\subfloat [Pressure (Kn=0.1)]{\includegraphics[width=0.32\textwidth]{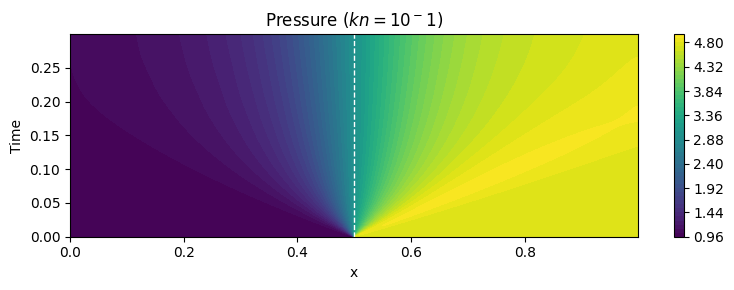}}  
	\subfloat [Pressure (Kn=1)]{\includegraphics[width=0.32\textwidth]{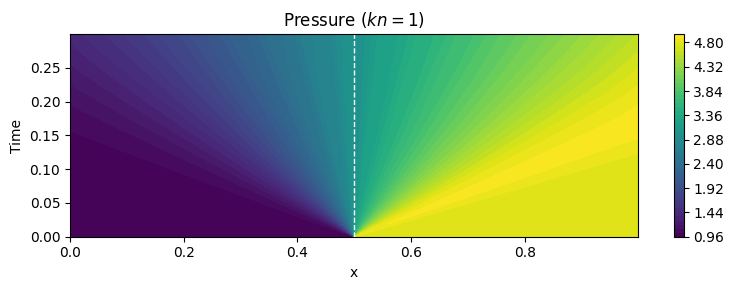}}
	\\

	\caption[Evolution of normal shock properties]{Macroscopic properties evolution for steady normal shock wave problem ($M_{1}=2$).}
	\label{fig:normalshock_macro_contour}
\end{figure}

Fig.~\ref{fig:normalshock_macro_contour} shows the corresponding space-time evolution of the four macroscopic fields for $\mathrm{Kn}=0.01$, $0.1$, and $1$. In contrast to the Sod shock tube, where the wave pattern propagates and spreads across the domain, the normal shock problem relaxes toward a stationary layer centered at $x=0.5$: after an initial transient in which the prescribed upstream and downstream states adjust to the kinetic transport and collision dynamics, each field approaches a time-independent profile, visible as horizontal bands of nearly constant color on either side of a vertical transition region. The width of this transition region increases visibly from $\mathrm{Kn}=0.01$ to $\mathrm{Kn}=1$, consistent with the thickening already noted in Fig.~\ref{fig:normalshock_macro}, and the time required to approach the stationary state also lengthens with $\mathrm{Kn}$, reflecting the longer relaxation time at larger Knudsen number.

\begin{figure}[H]
	\centering
	\subfloat [N.~Stress (Kn=$10^{-4}$)  ]{\includegraphics[width=0.3\textwidth]{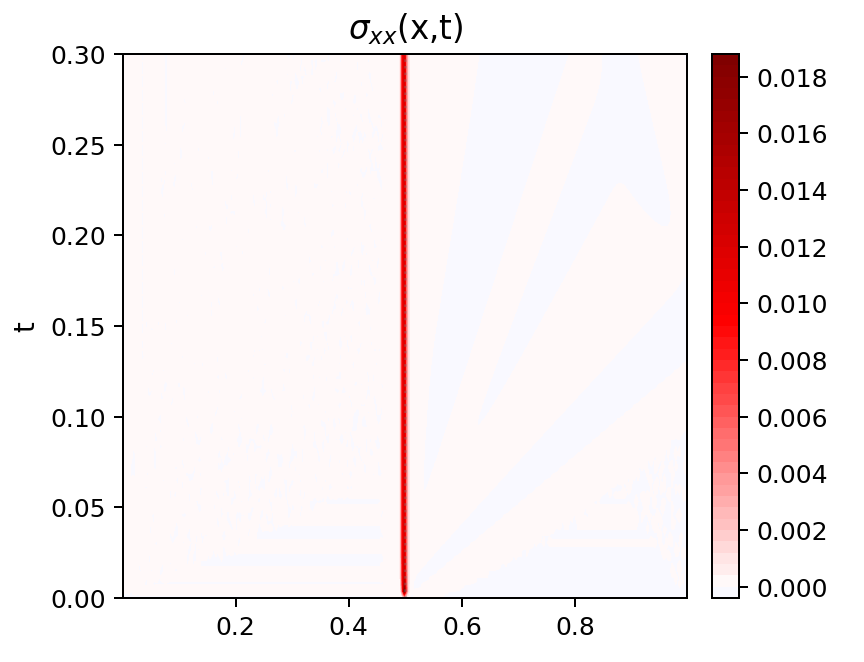}}  
	\subfloat [N.~Stress (Kn=$10^{-2}$) ]{\includegraphics[width=0.3\textwidth]{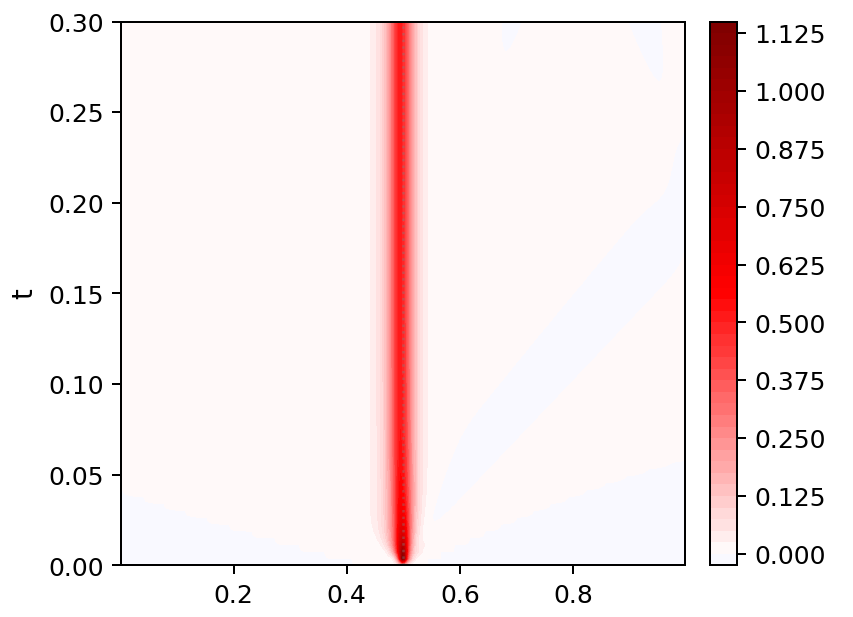}}
	\subfloat [N.~Stress (Kn=1) ]{\includegraphics[width=0.3\textwidth]{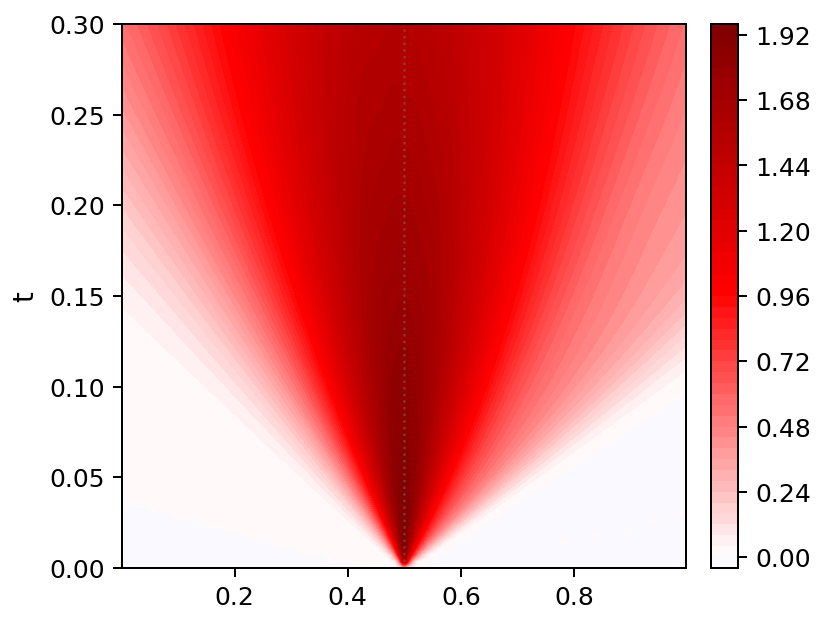}}
	\\  
	\subfloat [Heat Flux (Kn=$10^{-4}$)]{\includegraphics[width=0.3\textwidth]{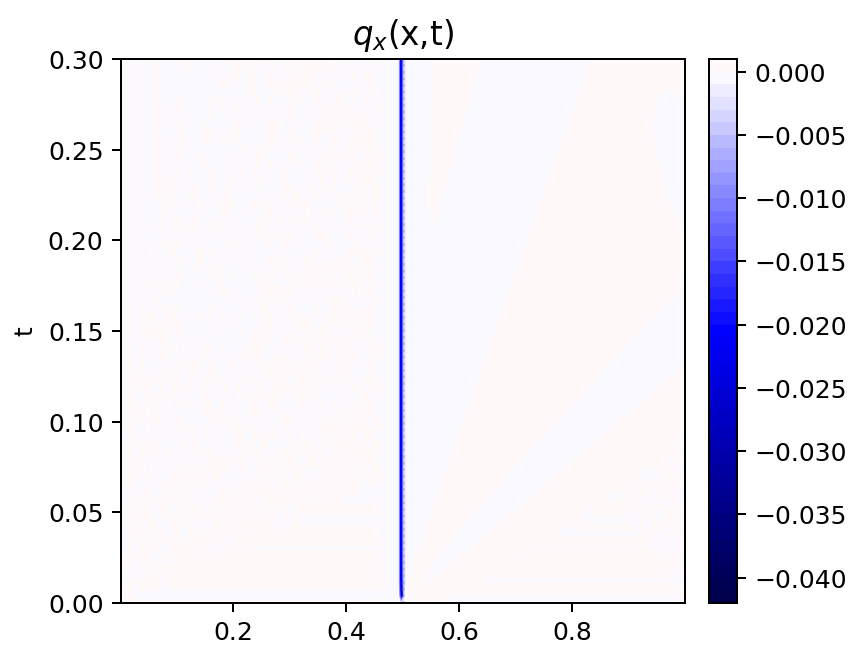}}  	
	\subfloat [Heat Flux (Kn=$10^{-2}$)]{\includegraphics[width=0.3\textwidth]{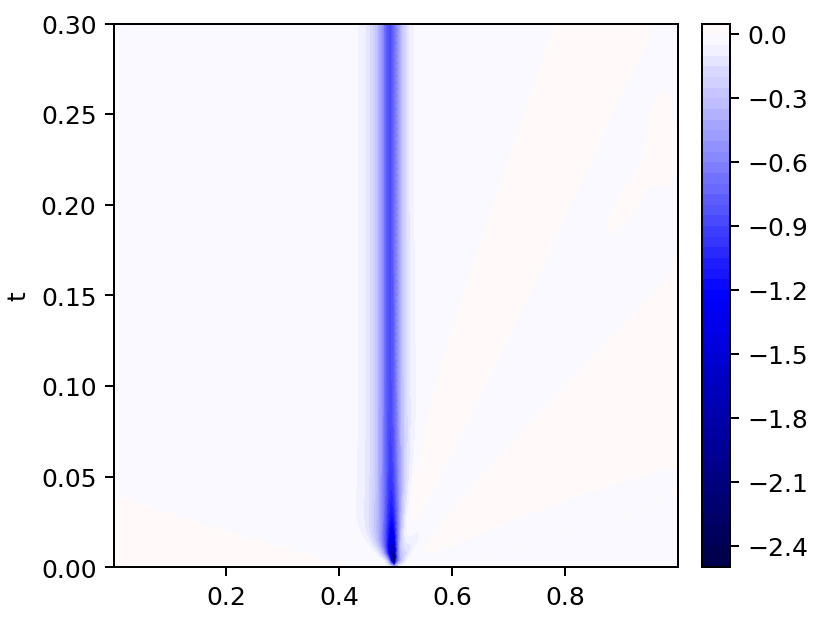}}
	\subfloat [Heat Flux (Kn=1)]{\includegraphics[width=0.3\textwidth]{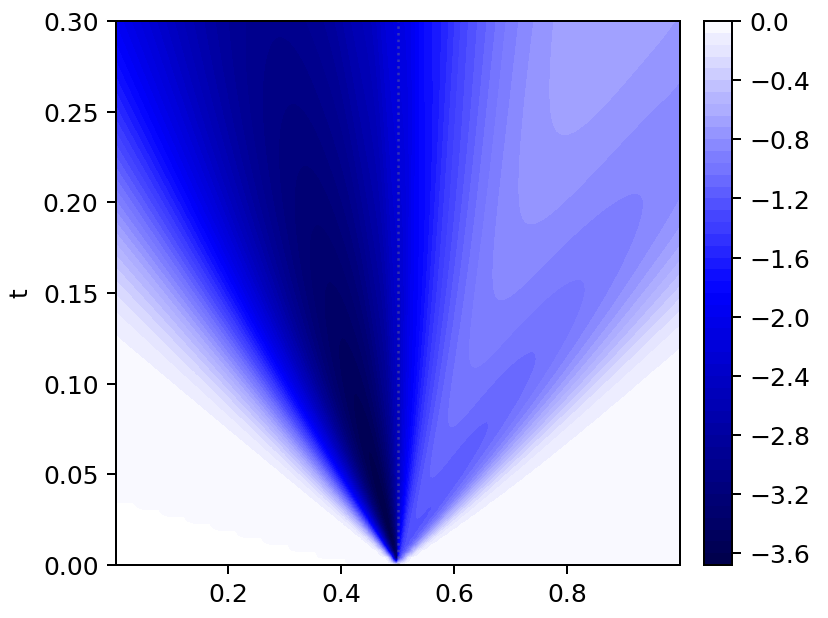}}
	\\
	\subfloat [Non-equ. (Kn=$10^{-4}$)]{\includegraphics[width=0.3\textwidth]{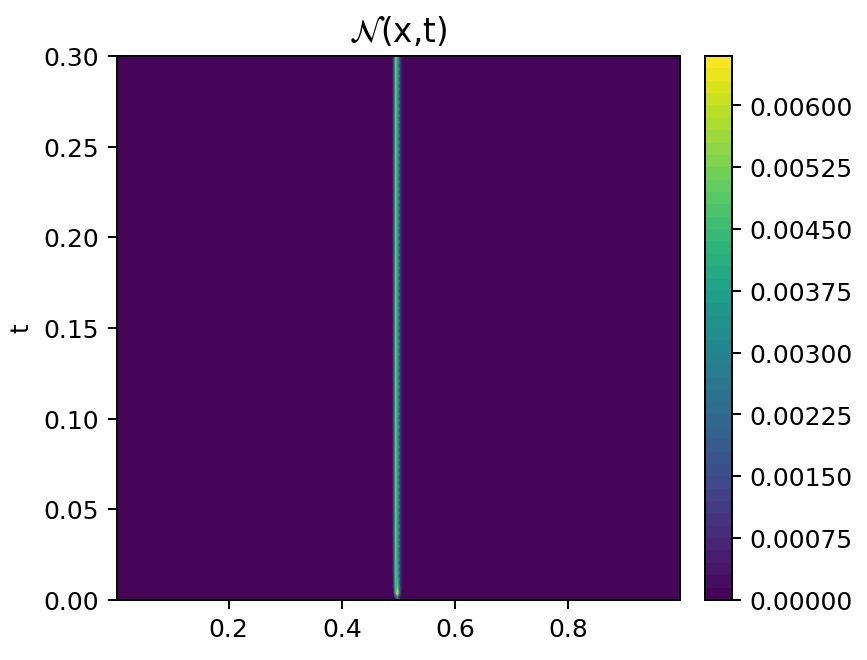}}
	\subfloat [Non-equ. (Kn=$10^{-2}$)]{\includegraphics[width=0.3\textwidth]{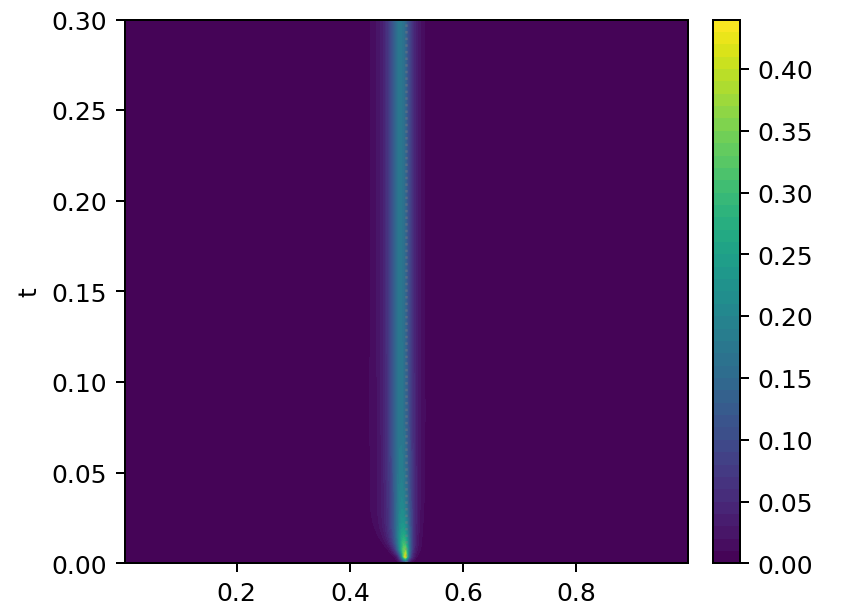}} 
	\subfloat [Non-equ. (Kn=1)]{\includegraphics[width=0.3\textwidth]{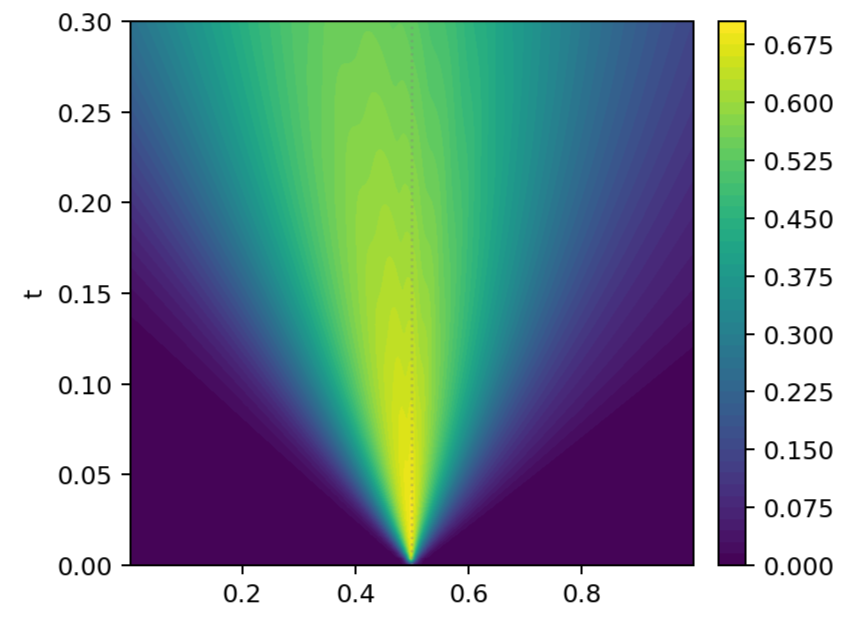}}  
	\caption{Time-space evolution of kinetic diagnostics for steady normal shock problem (Normal kinetic stress, kinetic heat flux and non-equilibrium indicator respectively).}
	\label{fig:normalshock_kinetic_contour}
\end{figure}

\noindent Fig.~\ref{fig:normalshock_kinetic_contour} presents the corresponding streamwise normal stress $\sigma_{xx}$, heat flux $q_x$, and non-equilibrium measure $\mathcal{N}$ in the space-time plane, at the same three Knudsen numbers used for the Sod shock tube. At $\mathrm{Kn}=10^{-4}$, all three quantities are confined to a razor-thin, essentially time-independent vertical stripe at $x=0.5$, indicating a shock layer far thinner than the domain and negligible non-equilibrium departure elsewhere. As $\mathrm{Kn}$ increases to $10^{-2}$ and then to $1$, this stripe broadens dramatically into a wide, V-shaped region whose width grows in time before saturating, directly visualizing the same shock-thickening trend evident in the macroscopic fields of Fig.~\ref{fig:normalshock_macro_contour}, now expressed through the underlying kinetic quantities. Considering the plots at $\mathrm{Kn}=1$, it can be mentioned that at this level of rarefaction, the shock layer has effectively stopped thickening further within the simulated domain.

\paragraph{Validation against an independent discrete-velocity reference.}
The normal-shock structure is also compared with the steady discrete-velocity solutions of Yang et al.~\cite{Yang2016DVM} for $M_1=1.2$, $\mathrm{Kn}_{\mathrm{ref}}=0.02$ and $M_1=3$, $\mathrm{Kn}_{\mathrm{ref}}=0.05$ (hard-sphere molecules, $\gamma=5/3$). Each PIKANO operator is trained over $\mathrm{Kn}\in[3\times10^{-3},10^{-1}]$, with DVM-BGK teacher data at $\mathrm{Kn}=3\times10^{-3},10^{-2},3\times10^{-2},10^{-1}$ and far-field Maxwellian (Dirichlet) states for the incoming molecules at both ends, up to $t=1$, at which the profiles have reached a steady state; the velocity grid is $N_v=64$, $|v_x|\le10$ for $M_1=1.2$ and $N_v=80$, $|v_x|\le13$ for $M_1=3$, and $16{,}000$ Adam iterations are used, all other settings being those of the Sod operator. The operators are then queried at the Knudsen numbers given by Eq.~\eqref{eq:kn_mapping}, $\mathrm{Kn}=0.01963$ and $\mathrm{Kn}=0.04909$. For this configuration the reference variables are scaled with the upstream state, such that the plotted density and temperature ratios are directly comparable with the present ones. Since the position of a steady kinetic shock is defined only up to a translation, the PIKANO profiles are shifted such that the mid-density point $\rho=(\rho_1+\rho_2)/2$ coincides with that of the reference solution; the required shifts are small ($\Delta x=0.0054$ for $M_1=1.2$ and $0.0003$ for $M_1=3$).\\

\begin{figure}[H]
	\centering
	\subfloat [Density ($M_1=1.2$, $\mathrm{Kn}_{\mathrm{ref}}=0.02$)]{\includegraphics[width=0.42\textwidth]{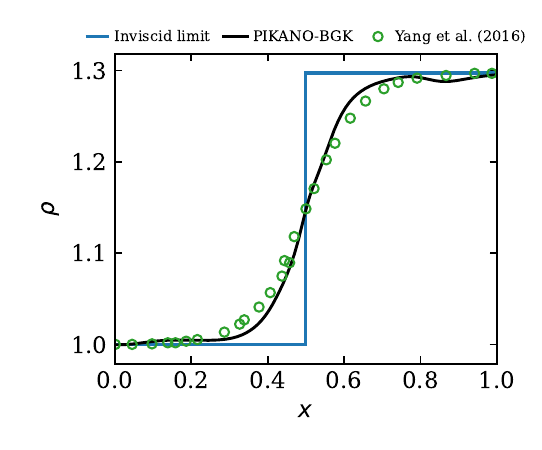}}
	\subfloat [Temperature ($M_1=1.2$, $\mathrm{Kn}_{\mathrm{ref}}=0.02$)]{\includegraphics[width=0.42\textwidth]{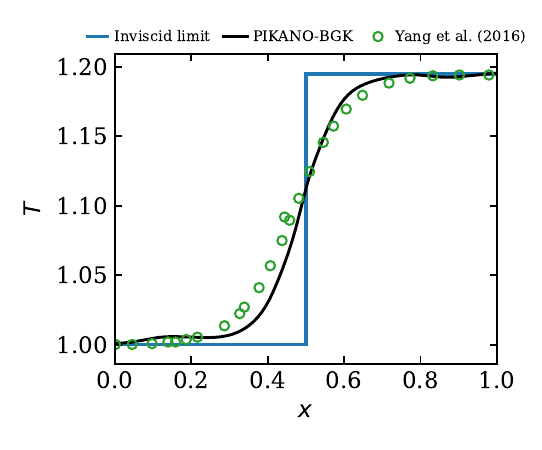}}
	\\
	\subfloat [Density ($M_1=3$, $\mathrm{Kn}_{\mathrm{ref}}=0.05$)]{\includegraphics[width=0.42\textwidth]{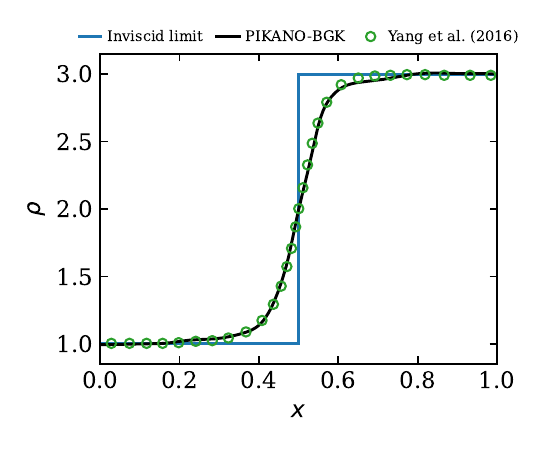}}
	\subfloat [Temperature ($M_1=3$, $\mathrm{Kn}_{\mathrm{ref}}=0.05$)]{\includegraphics[width=0.42\textwidth]{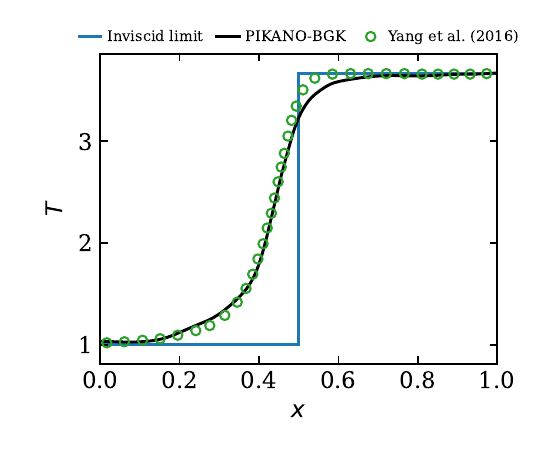}}
	\caption[Normal shock validation]{Validation of the steady normal-shock structure predicted by PIKANO-BGK against the discrete-velocity solution of Yang et al.~\cite{Yang2016DVM}, together with the inviscid (Rankine-Hugoniot) limit: $M_1=1.2$, $\mathrm{Kn}_{\mathrm{ref}}=0.02$ (top) and $M_1=3$, $\mathrm{Kn}_{\mathrm{ref}}=0.05$ (bottom).}
	\label{fig:ns_yang}
\end{figure}

In both cases the downstream PIKANO states reproduce the Rankine-Hugoniot values to within $0.15\%$ ($\rho_2/\rho_1=1.297$, $T_2/T_1=1.195$ for $M_1=1.2$; $\rho_2/\rho_1=3$, $T_2/T_1=3.667$ for $M_1=3$), and the density and temperature profiles agree with the reference solution to within $1$--$3\%$ (Fig.~\ref{fig:ns_yang} and Table~\ref{tab:yang_errors}). At $M_1=1.2$ the PIKANO profiles are slightly steeper than the reference on the upstream side of the shock and show a weak undershoot downstream of it ($1.0\%$ and $1.1\%$ error in density and temperature). At $M_1=3$ the density profile practically coincides with the reference ($1.1\%$), and the largest difference occurs in temperature ($2.9\%$), where the reference temperature rises somewhat further upstream. This difference is not a network error; the present DVM-BGK solution (not shown in the figure) deviates from the reference by $8.4\%$ in temperature, more than PIKANO itself.

\begin{table}[H]
	\centering
	\caption[Comparison with the solutions of Yang et al.]{Relative $L_2$ error of the PIKANO-BGK (Chebyshev-KAN) prediction with respect to the discrete-velocity solutions of Yang et al.~\cite{Yang2016DVM}, evaluated at the reference data points (Figs.~\ref{fig:sod_yang} and~\ref{fig:ns_yang}).}
	\label{tab:yang_errors}
	\small
	\begin{tabular}{@{}lcc@{}}
		\toprule
		Case & $\rho$ & $T$ \\
		\midrule
		\multicolumn{3}{@{}l}{\textit{PIKANO-BGK vs.\ reference (Yang et al.)}} \\
		Sod, $\mathrm{Kn}_{\mathrm{ref}}=0.0018054$, $t=0.15$ & 0.0216 & 0.0330 \\
		Sod, $\mathrm{Kn}_{\mathrm{ref}}=18.054$, $t=0.15$ & 0.0188 & 0.0115 \\
		Normal shock, $M_1=1.2$, $\mathrm{Kn}_{\mathrm{ref}}=0.02$ & 0.0096 & 0.0113 \\
		Normal shock, $M_1=3$, $\mathrm{Kn}_{\mathrm{ref}}=0.05$ & 0.0109 & 0.0290 \\
		\bottomrule
	\end{tabular}
\end{table}

\paragraph{Validation against shock-structure experiments.}
To complement the comparison with kinetic reference solutions, the PIKANO-BGK shock structure is also compared with the electron-beam absorption measurements of Alsmeyer~\cite{Alsmeyer1976} in argon, which are the standard experimental benchmark for rarefied shock structure.   

\begin{figure}[H]
	\centering
	\subfloat [Density profile ($M_s=1.55$)]{\includegraphics[width=0.45\textwidth]{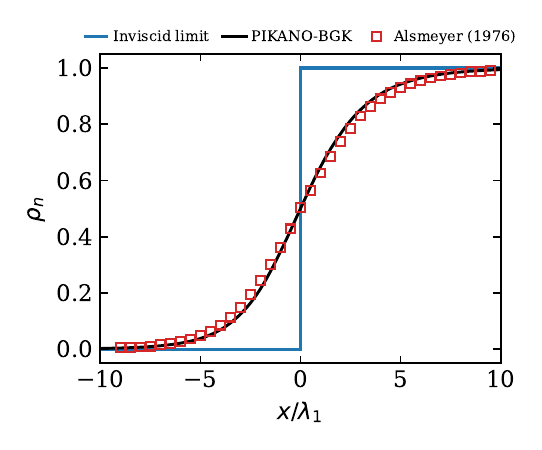}}
	\subfloat [Density profile ($M_s=3.38$)]{\includegraphics[width=0.45\textwidth]{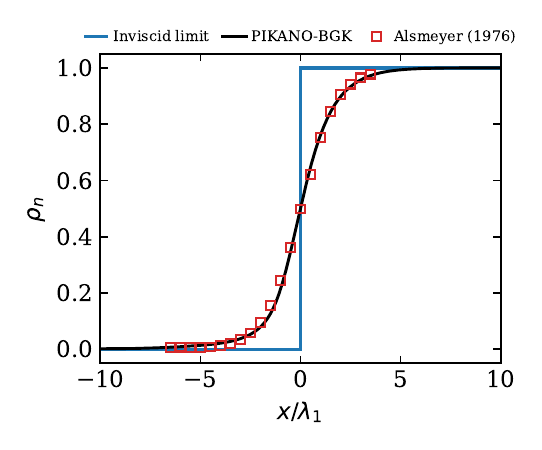}}
	\caption[Argon shock structure]{Validation of the PIKANO-BGK normal-shock structure in argon ($\gamma=5/3$, $\omega=0.72$) against the experiments of Alsmeyer~\cite{Alsmeyer1976}: normalized density profiles $\rho_n=(\rho-\rho_1)/(\rho_2-\rho_1)$ for $M_s=1.55$ and $3.38$.}
	\label{fig:alsmeyer}
\end{figure}
The experiments cover shock Mach numbers $M_s=1.55$--$9$ at an upstream temperature of $300$~K, and report the normalized density $\rho_n=(\rho-\rho_1)/(\rho_2-\rho_1)$ as a function of $x/\lambda_1$, with the upstream mean free path $\lambda_1=\frac{16}{5}(\gamma/2\pi)^{1/2}\mu_1/(\rho_1a_1)$, together with the reciprocal shock thickness $\delta=\lambda_1/L$, $L=(\rho_2-\rho_1)/\max|d\rho/dx|$. The stated accuracy is $\pm1\%$ in $\rho_n$, $\pm1.3\%$ in the length scale, and $\pm4\%$ in $\delta$~\cite{Alsmeyer1976}.\\

Following Alsmeyer, who found the best agreement with molecular simulations for $\mu\propto T^{0.72}$, the viscosity exponent in Eq.~\eqref{eq:tau_kn} is set to $\omega=0.72$, and separate normal-shock operators are trained for $M_s=1.55$, $2.05$, $3.38$, and $5$, with the settings described above and teacher data at $\mathrm{Kn}=5\times10^{-3}$, $10^{-2}$, $2\times10^{-2}$, and $4\times10^{-2}$. The steady profiles are evaluated at $\mathrm{Kn}=0.02$, for which $\lambda_1=16\mathrm{Kn}\,L_{\mathrm{ref}}/(5\pi)$, and are centred at $\rho_n=0.5$. The experimental density profiles for $M_s=1.55$ and $3.38$ and the reciprocal shock thicknesses were digitized from Figs.~7, 1(b), and 2 of Ref.~\cite{Alsmeyer1976}; only the measurements of Alsmeyer himself (the symbols with error bars in his Fig.~2) are used.\\

The predicted density profiles agree closely with the measurements (Fig.~\ref{fig:alsmeyer} and Table~\ref{tab:alsmeyer}); the relative $L_2$ difference is $2.5\%$ at $M_s=1.55$ and $2.6\%$ at $M_s=3.38$, and the largest local difference in $\rho_n$ is about $0.03$, located on the upstream side of the shock, where the measured profile rises slightly earlier. The downstream states again reproduce the Rankine-Hugoniot values to within $0.1\%$. The reciprocal shock thickness follows the measured trend at low Mach numbers, increasing steeply between $M_s=1.55$ and $3.38$, but is overestimated by $15$--$20\%$, i.e.\ the predicted shock is somewhat too thin, and the slight decrease of $\delta$ beyond $M_s\approx3.4$ observed experimentally is replaced by a plateau. These deviations are consistent with Alsmeyer's observation that BGK solutions differ significantly from the measured profiles even at the lowest Mach number~\cite{Alsmeyer1976}, and are attributed primarily to the BGK model rather than to the network: the present DVM-BGK solutions at the same conditions give even larger values, $\delta=0.183$, $0.282$, $0.369$, and $0.367$ for $M_s=1.55$, $2.05$, $3.38$, and $5$. The closer agreement of PIKANO-BGK with the experimental thickness is therefore partly a consequence of the slight smoothing of the steepest gradient by the network representation, and should not be interpreted as an improvement of the underlying kinetic model; a Shakhov or ES-BGK collision operator, with the correct Prandtl number, would be required for a quantitatively accurate shock thickness.

\begin{table}[H]
	\centering
	\caption[Comparison with the experiments of Alsmeyer]{Comparison of PIKANO-BGK with the argon shock-structure experiments of Alsmeyer~\cite{Alsmeyer1976}. Profile errors are relative $L_2$ differences in $\rho_n$ at the digitized experimental points; the experimental $\delta$ is interpolated from the measured values at the indicated Mach number.}
	\label{tab:alsmeyer}
	\small
	\begin{tabular}{@{}lccccc@{}}
		\toprule
		$M_s$ & Profile error & $\delta$ (experiment) & $\delta$ (PIKANO-BGK) & Difference & $\delta$ (DVM-BGK) \\
		\midrule
		1.55 & 0.0245 & 0.136 & 0.158 & $+16\%$ & 0.183 \\
		2.05 & -- & 0.208 & 0.245 & $+17\%$ & 0.282 \\
		3.38 & 0.0256 & 0.274 & 0.314 & $+15\%$ & 0.369 \\
		5.00 & -- & 0.263 & 0.315 & $+20\%$ & 0.367 \\
		\bottomrule
	\end{tabular}
\end{table}

\subsection{Multi-Scale Wave Interaction}	

The shock-density wave interaction problem proposed by Osher \& Shu \cite{osher} is a classical benchmark used to evaluate the capability of numerical schemes in resolving complex wave interactions involving both discontinuous and smooth structures. This problem is particularly challenging because it combines a propagating shock wave with a high-frequency smooth entropy (density) perturbation, leading to nonlinear wave coupling and multi-scale interactions.\\

The computational domain is defined as $x \in [0,10]$, where a right-moving shock wave interacts with a sinusoidal density perturbation initially located upstream of the shock. The flow is governed by the one-dimensional BGK kinetic equation, and macroscopic variables are obtained from velocity moments of the distribution function. The initial macroscopic state for the shock--density-wave interaction is specified by Eq.~\eqref{eq:sdwi_initial_macro}.
\begin{equation}
	(\rho,u,p)_{(x,0)} =
	\begin{cases}
		(\rho_L + A \sin(2\pi k x), u_L, p_L), & x < x_s, \\
		(\rho_R, u_R, p_R), & x \ge x_s,
	\end{cases}
\label{eq:sdwi_initial_macro}
\end{equation}
where $x_s=1$ denotes the initial shock location, and $A$ and $k$ are the amplitude and wave number of the imposed density fluctuation, respectively. The right state $(\rho_R, u_R, p_R)$ is chosen such that a right-moving shock propagates into the perturbed region. The corresponding local Maxwellian initial distribution is defined by Eq.~\eqref{eq:sdwi_initial_distribution}.
\begin{equation}
	f(x,v,0) = f^{\mathrm{eq}}(\rho(x,0), u(x,0), T(x,0)),
\label{eq:sdwi_initial_distribution}
\end{equation}
where the temperature is obtained from the equation of state $T = p/(\rho R)$. The physical mechanism underlying this problem is the nonlinear interaction between a compressive shock wave and small-scale entropy fluctuations. As the shock propagates, it distorts the smooth density oscillations, leading to amplification, phase shift, and dissipation of wave structures. This interaction generates a complex multi-scale flow field characterized by both discontinuous shock dynamics.\\

This configuration is designed so that, once the shock begins to propagate into the oscillatory region, the resulting nonlinear interaction between the compressive front and the smooth entropy wave can be directly observed in the subsequent macroscopic evolution.

\begin{figure}[H]
	\centering
	\subfloat [Distribution function (Kn=$10^{-3}$)]{\includegraphics[width=0.325\textwidth]{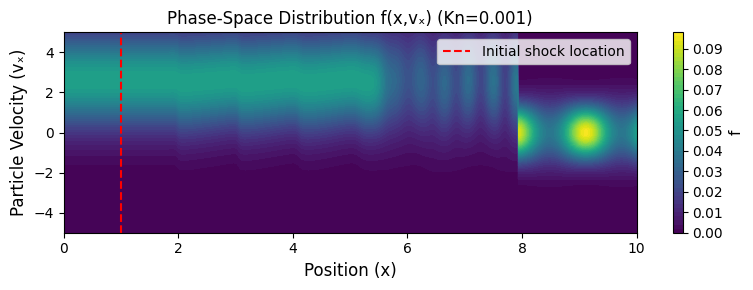}} 
	\subfloat [Distribution function (Kn=$10^{-2}$)]{\includegraphics[width=0.325\textwidth]{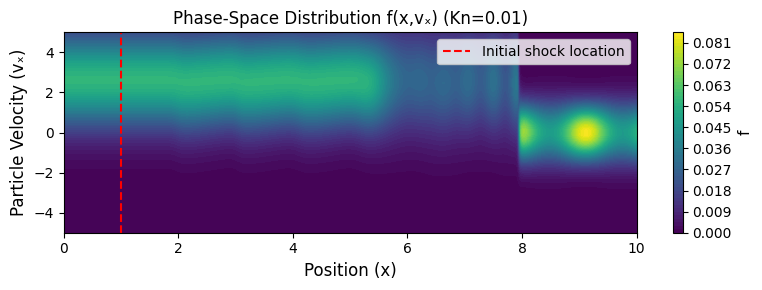}} 
	\subfloat [Distribution function (Kn=$10^{-1}$)]{\includegraphics[width=0.325\textwidth]{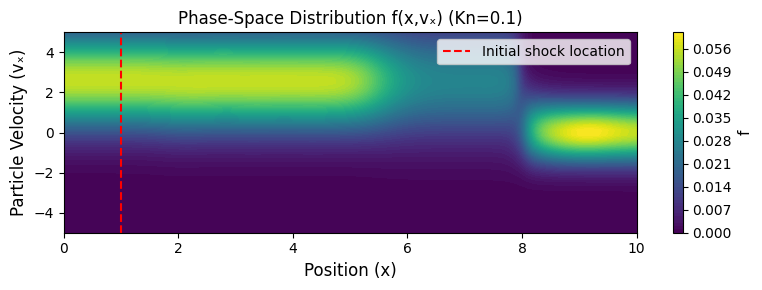}}  	 		 	 	
	\caption{Phase-space distribution functions (PDFs) for different Knudsen numbers (t=1.8).}
	\label{fig:sdwi_pdf}
\end{figure}	

\noindent Fig.~\ref{fig:sdwi_pdf} shows the corresponding phase-space distribution at $t=1.8$, by which time the shock has propagated well into the initially perturbed region. The velocity distribution exhibits a pronounced, spatially oscillatory modulation superimposed on the overall shock transition, directly reflecting the imprint of the density-wave train on the underlying kinetic populations. 

\begin{figure}[H]
	\centering
	\subfloat [Density (Kn=$10^{-3}$)]{\includegraphics[width=0.277\textwidth]{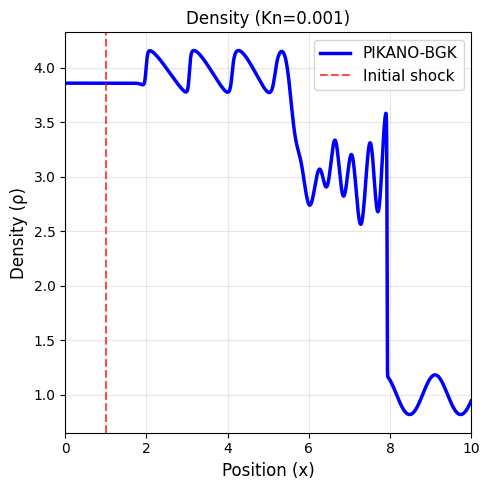}}  
	\subfloat [Velocity (Kn=$10^{-3}$)]{\includegraphics[width=0.277\textwidth]{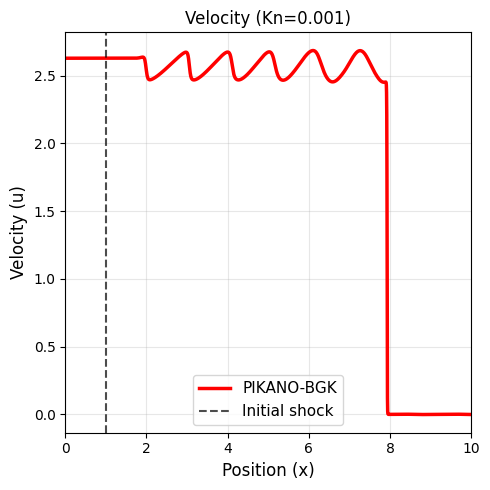}}  
	\subfloat [Pressure (Kn=$10^{-3}$)]{\includegraphics[width=0.277\textwidth]{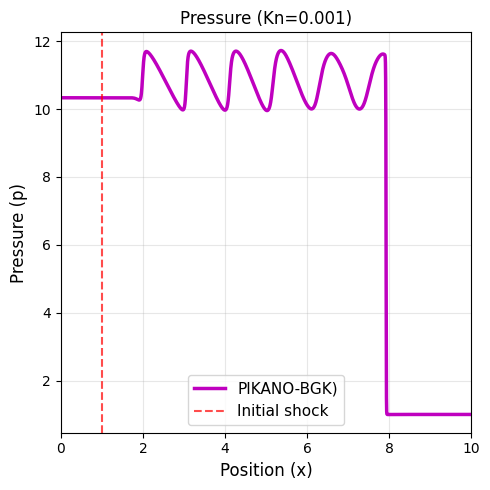}}  	
	\\
	\subfloat [Density (Kn=0.01)]{\includegraphics[width=0.277\textwidth]{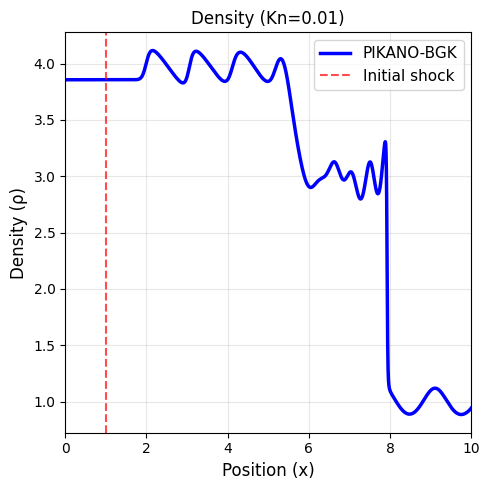}}  
	\subfloat [Velocity (Kn=0.01)]{\includegraphics[width=0.277\textwidth]{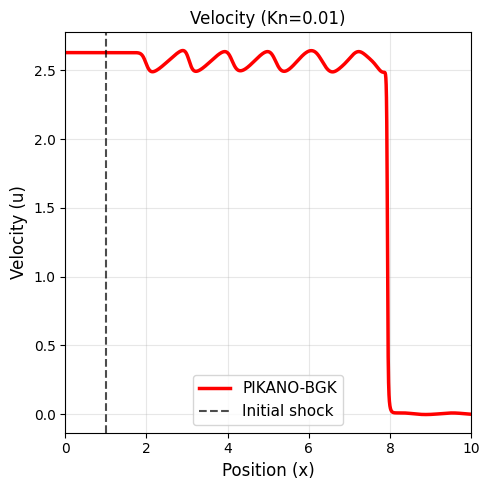}}  
	\subfloat [Pressure (Kn=0.01)]{\includegraphics[width=0.277\textwidth]{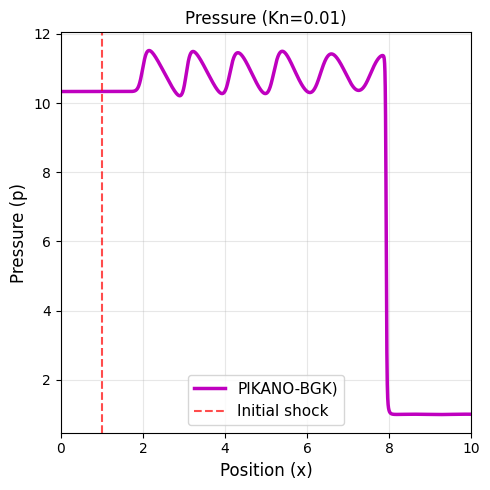}}  	
	\\
	\subfloat [Density (Kn=0.05)]{\includegraphics[width=0.277\textwidth]{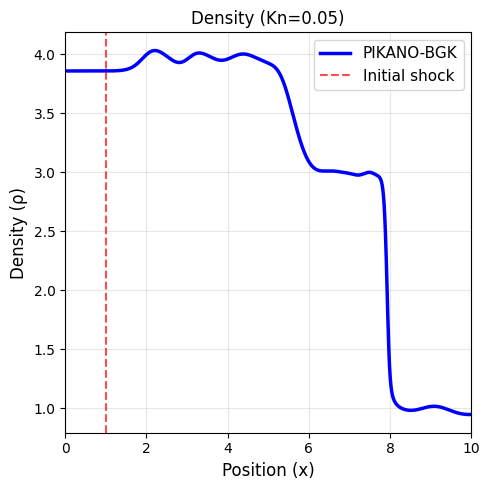}}  
	\subfloat [Velocity (Kn=0.05)]{\includegraphics[width=0.277\textwidth]{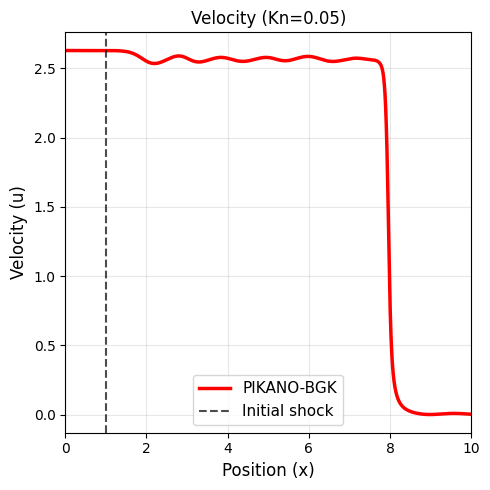}}  
	\subfloat [Pressure (Kn=0.05)]{\includegraphics[width=0.277\textwidth]{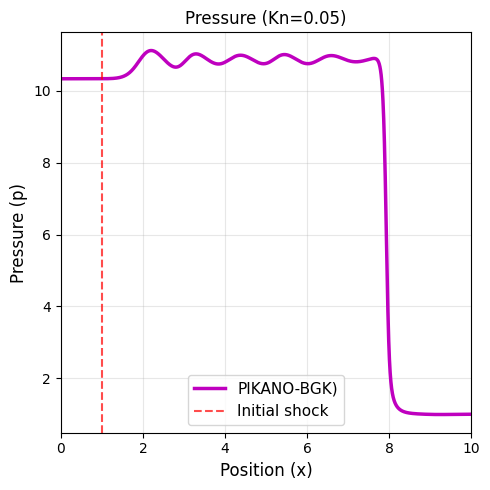}}  	
	\\
	\subfloat [Density (Kn=0.1)]{\includegraphics[width=0.277\textwidth]{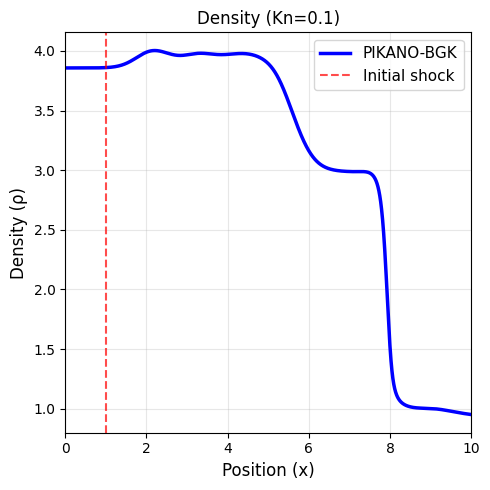}}  
	\subfloat [Velocity (Kn=0.1)]{\includegraphics[width=0.277\textwidth]{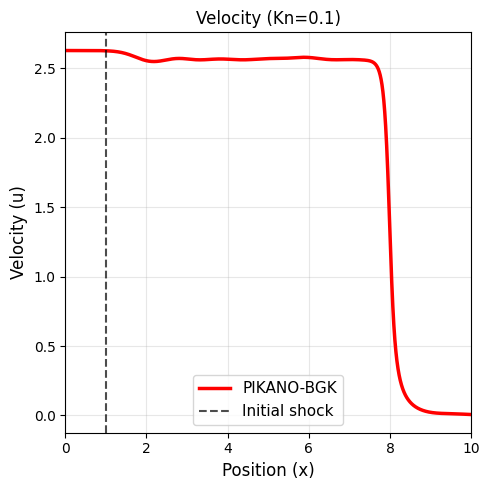}}  
	\subfloat [Pressure (Kn=0.1)]{\includegraphics[width=0.277\textwidth]{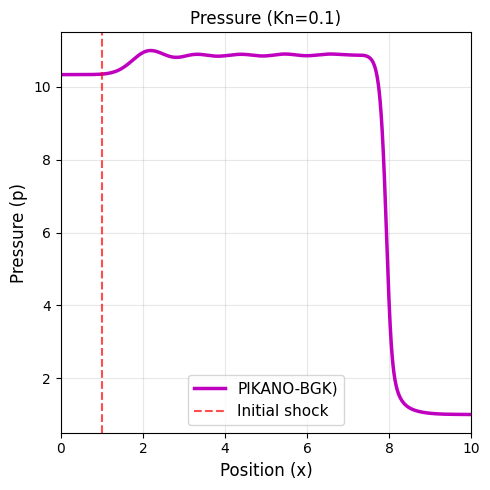}}  	

	\caption{Macroscopic properties for shock density wave interaction (SDWI) problem (t=1.8).}
	\label{fig:sdwi_macro}
\end{figure}	

\noindent As $\mathrm{Kn}$ increases from $10^{-3}$ to $10^{-1}$, this modulation becomes visibly smoother and less sharply resolved in $x$, consistent with the progressive kinetic smoothing of the density oscillations noted below. Fig.~\ref{fig:sdwi_macro} presents the corresponding macroscopic profiles at $t=1.8$ for four Knudsen numbers. In every case, the profiles show the compressed post-shock plateau at low $x$, a train of decaying density and temperature oscillations immediately behind the shock front where the density wave has already been overtaken and processed, and the still-unperturbed oscillatory ambient state ahead of the front. As $\mathrm{Kn}$ increases from $10^{-3}$ to $0.1$, the amplitude of the processed oscillations decreases visibly and the shock front itself broadens, indicating that increased rarefaction damps the density-wave train more strongly as the shock sweeps through it, in addition to thickening the shock layer itself.

\begin{figure}[H]
	\centering
	\subfloat [Density (Kn=$10^{-3}$)]{\includegraphics[width=0.325\textwidth]{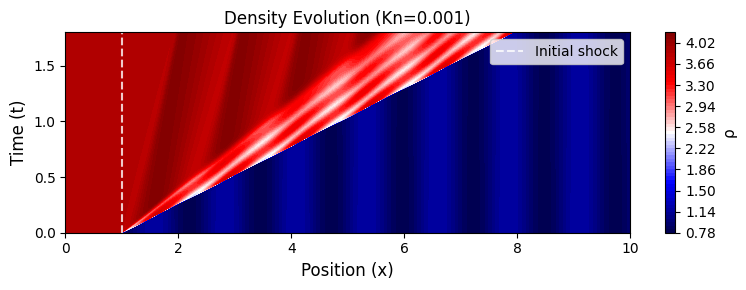}}  
	\subfloat [Density (Kn=$10^{-2}$)]{\includegraphics[width=0.325\textwidth]{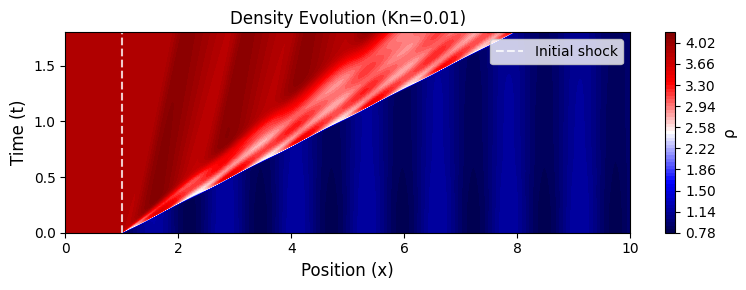}} 
	\subfloat [Density (Kn=$10^{-1}$)]{\includegraphics[width=0.325\textwidth]{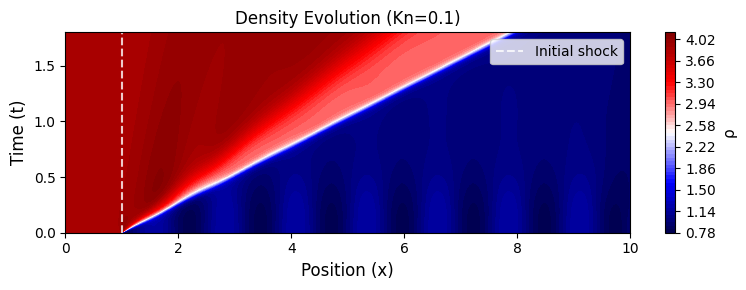}} 
	\\ 
	\subfloat [Velocity (Kn=$10^{-3}$)]{\includegraphics[width=0.325\textwidth]{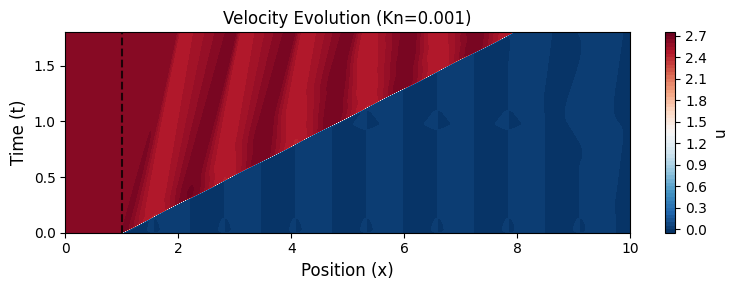}}
	\subfloat [Velocity (Kn=$10^{-2}$)]{\includegraphics[width=0.325\textwidth]{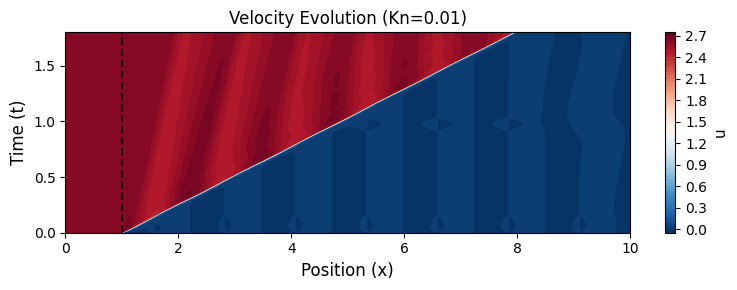}}
	\subfloat [Velocity (Kn=$10^{-1}$)]{\includegraphics[width=0.325\textwidth]{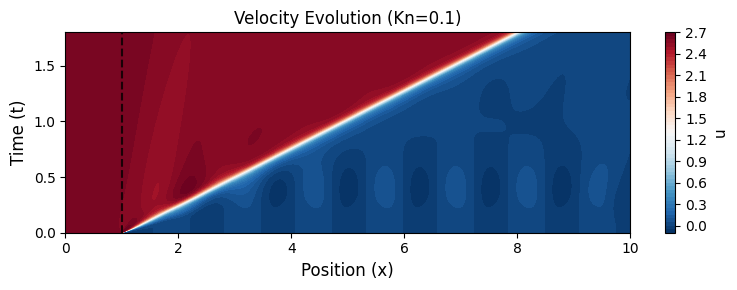}}    	    
	\\
	\subfloat [Pressure (Kn=$10^{-3}$)]{\includegraphics[width=0.325\textwidth]{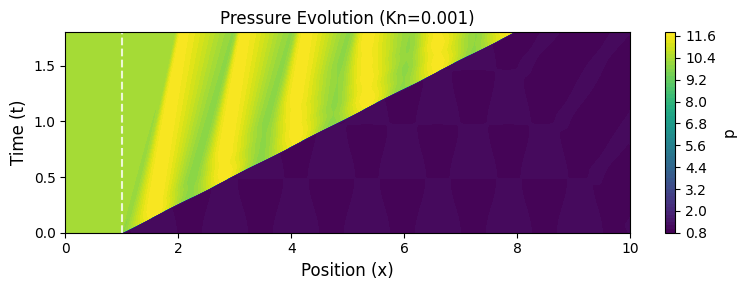}} 
	\subfloat [Pressure (Kn=$10^{-2}$)]{\includegraphics[width=0.325\textwidth]{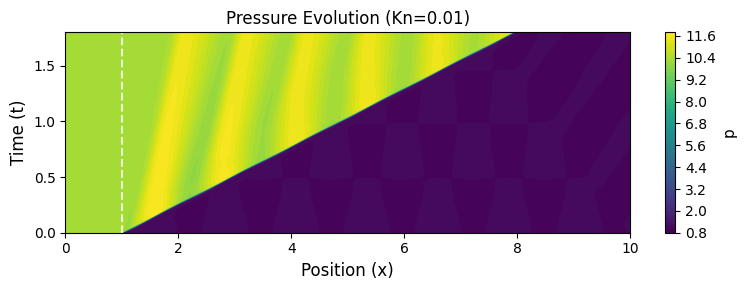}} 
	\subfloat [Pressure (Kn=$10^{-1}$)]{\includegraphics[width=0.325\textwidth]{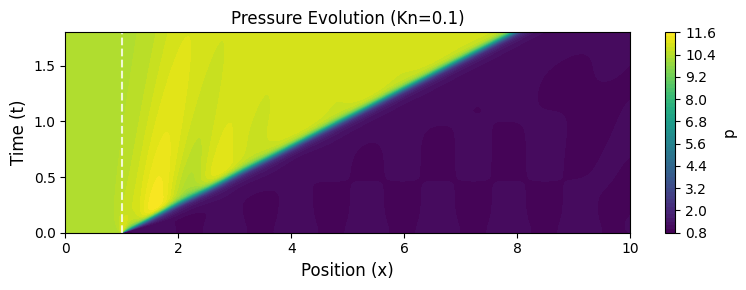}} 
	\caption{Macroscopic properties evolution of SDWI problem for different Knudsen numbers.}
	\label{fig:sdwi_macro_contour}
\end{figure}	

\noindent Fig.~\ref{fig:sdwi_macro_contour} shows the corresponding space-time evolution. From a kinetic perspective, the BGK model describes the evolution of the distribution function through transport and relaxation processes, allowing the simultaneous resolution of macroscopic shock motion and microscopic non-equilibrium effects induced by wave interaction. The Knudsen number is varied via the relaxation time, enabling analysis across continuum ($\mathrm{Kn} \ll 1$), transitional, and rarefied regimes. In this context, the macroscopic fields exhibit regime-dependent behavior: in the continuum limit, the solution closely follows inviscid Euler dynamics with sharp shock propagation and weak attenuation of smooth waves; in the transitional regime, dispersive and dissipative effects become significant, leading to attenuation of the density oscillations; while in the rarefied regime, kinetic effects dominate and the interaction between shock and wave structure becomes strongly diffused due to non-equilibrium transport. 

\begin{figure}[H]
	\centering
	\subfloat [N.~Stress (Kn=$10^{-4}$)  ]{\includegraphics[width=0.3\textwidth]{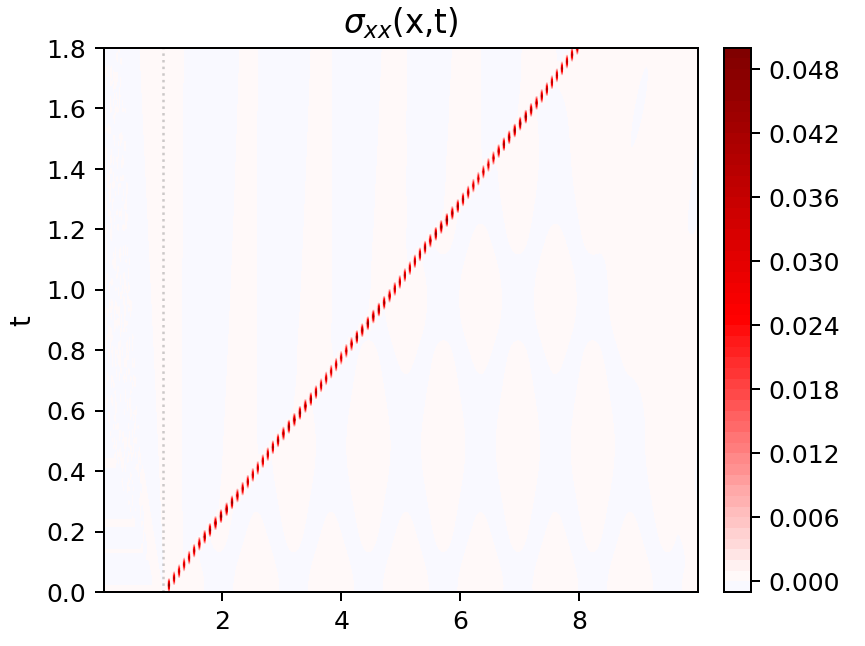}}  
	\subfloat [N.~Stress (Kn=$10^{-2}$) ]{\includegraphics[width=0.3\textwidth]{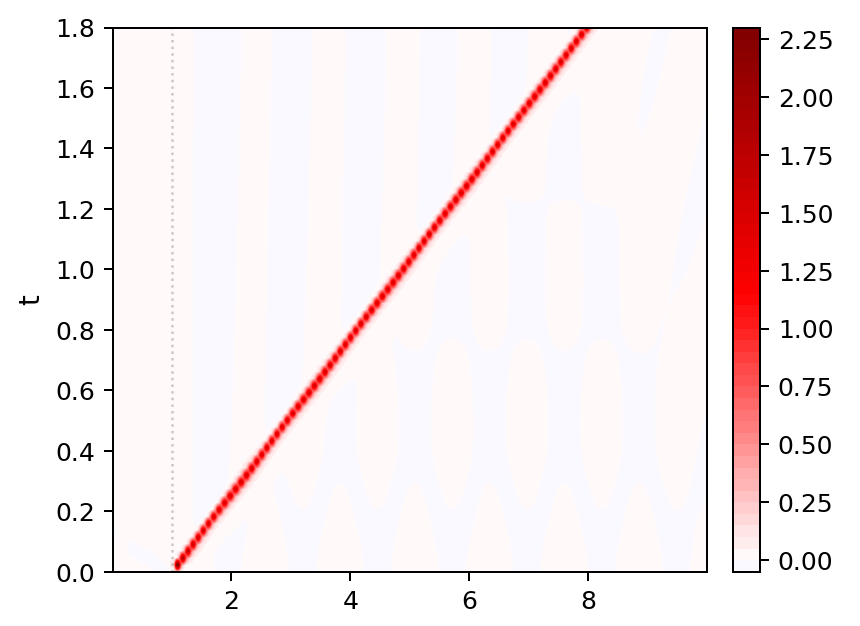}}
	\subfloat [N.~Stress (Kn=1) ]{\includegraphics[width=0.3\textwidth]{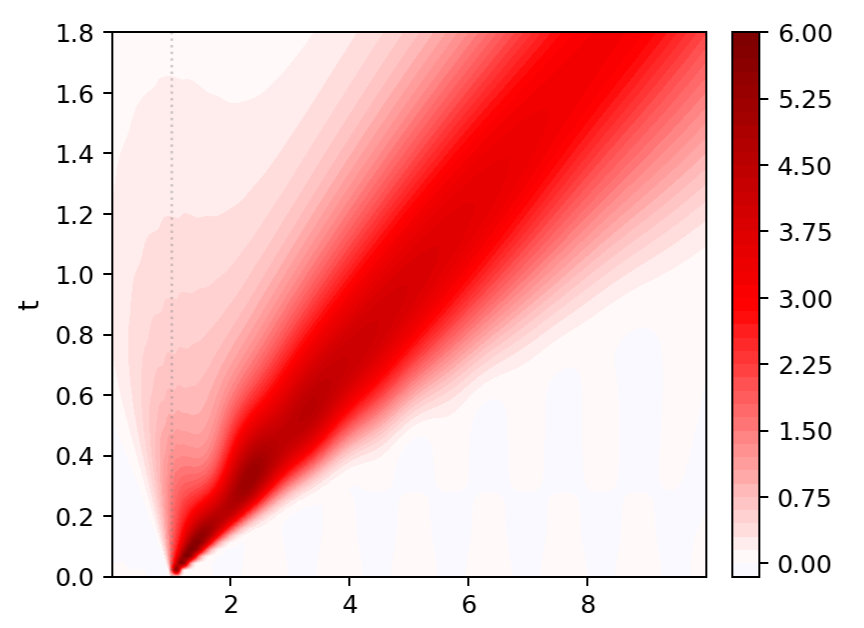}}
	\\  
	\subfloat [Heat Flux (Kn=$10^{-4}$)]{\includegraphics[width=0.3\textwidth]{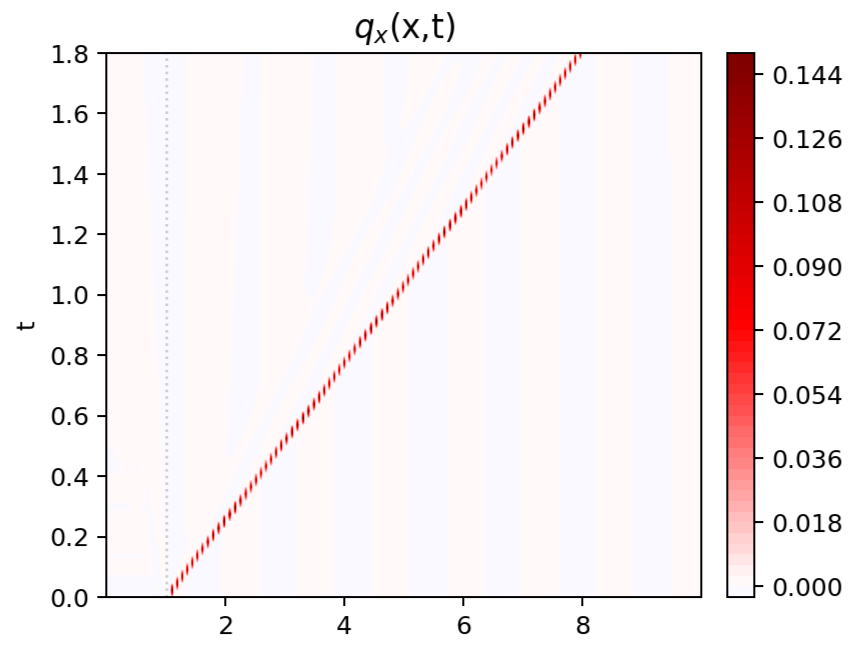}}  	
	\subfloat [Heat Flux (Kn=$10^{-2}$)]{\includegraphics[width=0.3\textwidth]{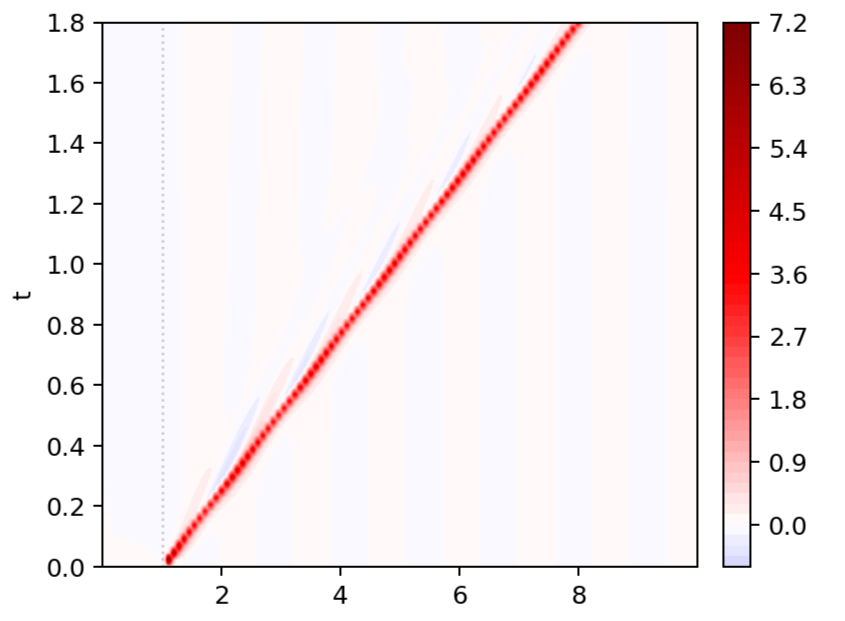}}
	\subfloat [Heat Flux (Kn=1)]{\includegraphics[width=0.3\textwidth]{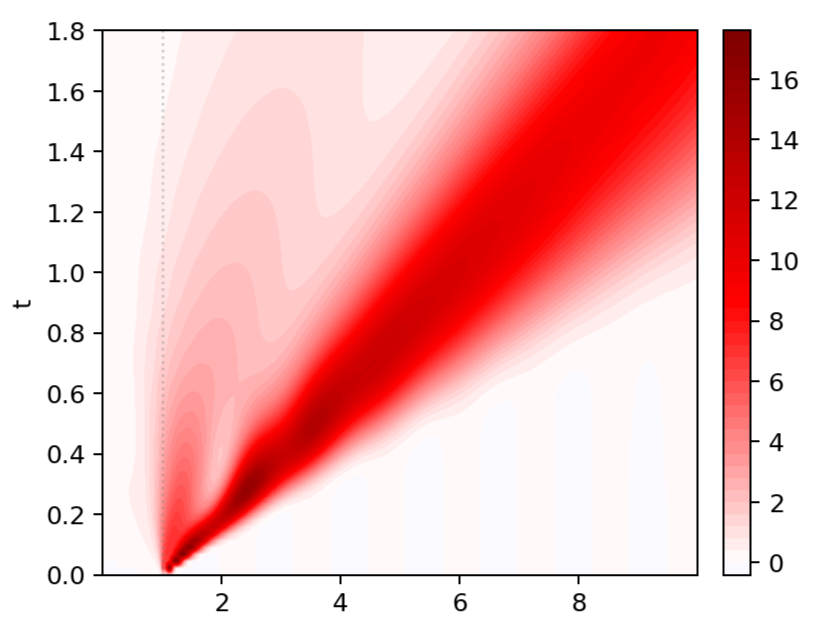}}
	\\
	\subfloat [Non-equ. (Kn=$10^{-4}$)]{\includegraphics[width=0.3\textwidth]{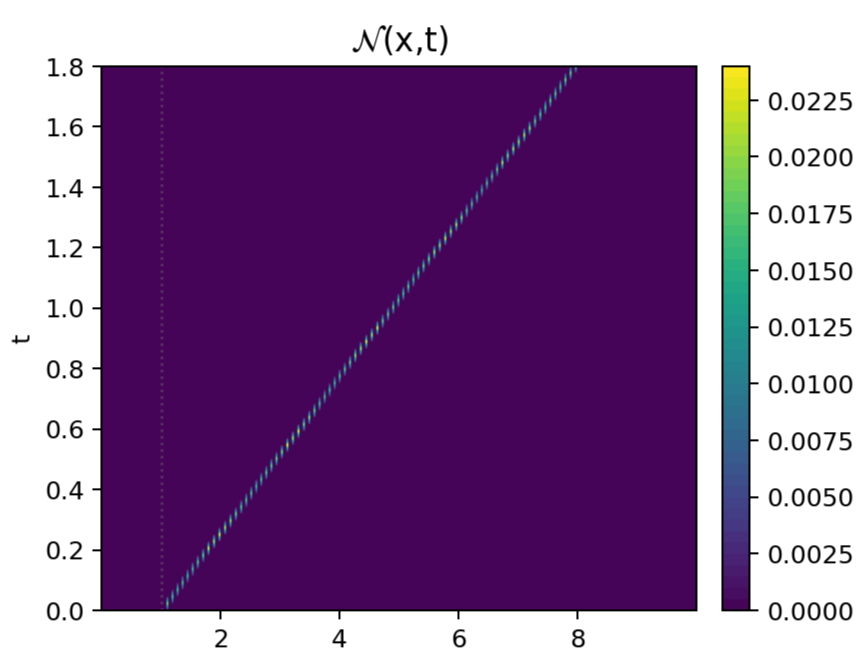}}
	\subfloat [Non-equ. (Kn=$10^{-2}$)]{\includegraphics[width=0.305\textwidth]{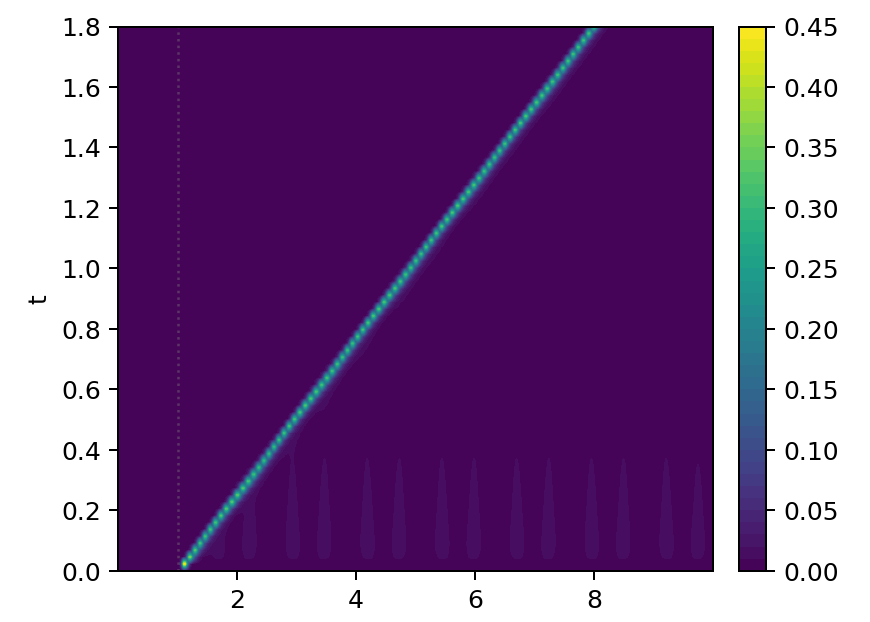}} 
	\subfloat [Non-equ. (Kn=1)]{\includegraphics[width=0.295\textwidth]{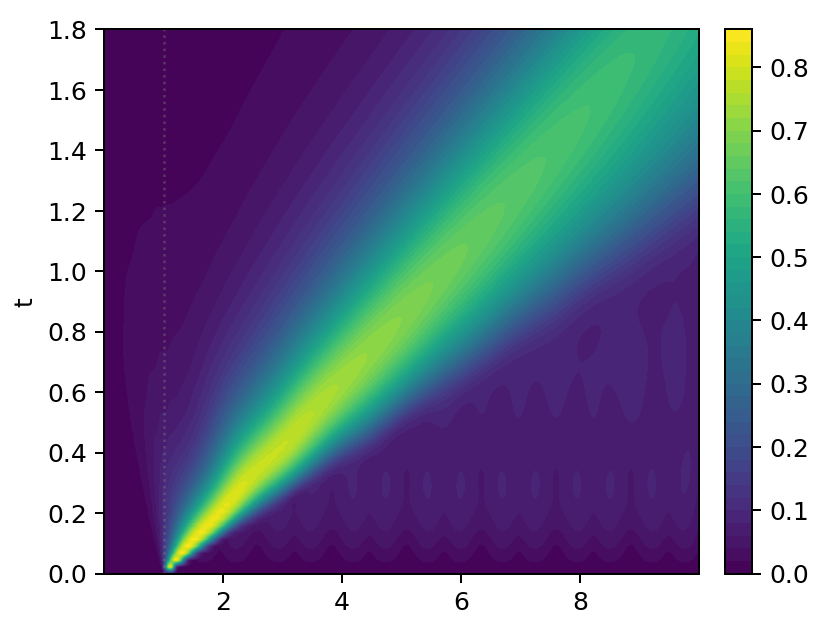}}  
	\caption{Time-space evolution of kinetic diagnostics for the shock--density wave interaction (normal kinetic stress, kinetic heat flux, and non-equilibrium indicator, respectively).}
	\label{fig:sdwi_kinetic_contour}
\end{figure}

\noindent Fig.~\ref{fig:sdwi_kinetic_contour} presents the corresponding streamwise normal stress $\sigma_{xx}$, heat flux $q_x$, and non-equilibrium measure $\mathcal{N}$ in the space-time plane for three representative Knudsen numbers. At $\mathrm{Kn}=10^{-4}$, the three kinetic quantities remain sharply localized around the propagating shock and the associated density-wave structures, forming narrow, well-defined trajectories in the space-time plane and indicating a highly localized departure from equilibrium. As the Knudsen number increases to $10^{-2}$ and then to $1$, these localized structures progressively broaden and become more diffuse, while their trajectories reveal the propagation and interaction of the shock with the density-wave disturbance. The resulting widening of $\sigma_{xx}$, $q_x$, and $\mathcal{N}$ demonstrates the increasing spatial and temporal extent of kinetic non-equilibrium during the interaction, with the strongest signatures concentrated near the shock front and the regions where the wave is compressed, transmitted, or reflected. At $\mathrm{Kn}=1$, the kinetic fields exhibit substantially broader and smoother structures, reflecting the increasingly collisionless character of the dynamics; nevertheless, the dominant space-time patterns remain qualitatively consistent, indicating that the proposed model captures the transition from a sharply localized hydrodynamic shock to a broad kinetic interaction regime. This problem therefore provides a stringent test for assessing the ability of the proposed BGK-based PIKANO framework to simultaneously capture shock stability, high-frequency wave propagation, and kinetic-scale non-equilibrium effects.

\subsection{Quantitative Kinetic Non-Equilibrium Analysis}
\label{sec:kinetic_quantitative}

The kinetic contour plots provide direct evidence of non-equilibrium structure, but their interpretation is strengthened by reducing the fields to scalar measures. Following Eq.~\eqref{eq:kinetic_diagnostic_metrics}, the peak magnitude $\Phi_{\max}$ and space-time average $\Phi_{\mathrm{int}}$ of $\sigma_{xx}$, $q_x$, and $\mathcal{N}$ are evaluated as functions of the Knudsen number for all three problems for which kinetic contour diagnostics are reported in this work: the Sod shock tube and the steady normal shock at $\mathrm{Kn}=10^{-4},10^{-2},1,$ and $50$ (Figs.~\ref{fig:sod_kinetic_contour} and~\ref{fig:normalshock_kinetic_contour}), and the shock-density-wave interaction problem at $\mathrm{Kn}=10^{-4},10^{-2},$ and $1$. 

\begin{table}[H]
	\centering
	\caption{Quantitative kinetic-diagnostic measures for the Sod shock tube, steady normal shock, and shock-density-wave interaction (SDWI) problems, computed from the PIKANO-BGK solver.}
	\label{tab:kinetic_metrics}
	\small
	\begin{tabular}{@{}c*{6}{c}@{}}
		\toprule
		$\mathrm{Kn}$ &
		$\max|\sigma_{xx}|$ & $\langle|\sigma_{xx}|\rangle_{xt}$ &
		$\max|q_x|$ & $\langle|q_x|\rangle_{xt}$ &
		$\max\mathcal{N}$ & $\langle\mathcal{N}\rangle_{xt}$ \\
		\midrule
		\multicolumn{7}{@{}l}{\textit{Sod shock tube}} \\
		$10^{-4}$ & $0.0091$ & $0.00015$ & $0.0077$ & $0.00025$ & $0.0553$ & $0.0006$ \\
		$10^{-2}$ & $0.1248$ & $0.01241$ & $0.0656$ & $0.01346$ & $0.3361$ & $0.0436$ \\
		$1$      & $0.1875$ & $0.04732$ & $0.1078$ & $0.03276$ & $0.5927$ & $0.1743$ \\
		$50$     & $0.1948$ & $0.04919$ & $0.1137$ & $0.03372$ & $0.6357$ & $0.1807$ \\
		\addlinespace
		\multicolumn{7}{@{}l}{\textit{Steady normal shock ($M_1=2$)}} \\
		$10^{-4}$ & $0.0187$ & $0.00010$ & $0.0413$ & $0.00017$ & $0.0065$ & $0.00003$ \\
		$10^{-2}$ & $1.1401$ & $0.02160$ & $2.4568$ & $0.03901$ & $0.4310$ & $0.00734$ \\
		$1$      & $1.9558$ & $0.73179$ & $3.6637$ & $1.28518$ & $0.6957$ & $0.25601$ \\
		$50$     & $2.0195$ & $0.93677$ & $3.8113$ & $1.59768$ & $0.7341$ & $0.33325$ \\
		\addlinespace
		\multicolumn{7}{@{}l}{\textit{Shock-density-wave interaction}} \\
		$10^{-4}$ & $0.0497$ & $0.00010$ & $0.1471$ & $0.00046$ & $0.0236$ & $0.00007$ \\
		$10^{-2}$ & $2.2982$ & $0.02124$ & $7.0936$ & $0.07280$ & $0.4470$ & $0.00696$ \\
		$1$      & $5.8969$ & $1.11240$ & $17.353$ & $3.04162$ & $0.8526$ & $0.21218$ \\
		\bottomrule
	\end{tabular}
\end{table}

\noindent The expected physical trend, an increase in the magnitude and spatial extent of non-equilibrium quantities as $\mathrm{Kn}$ increases, holds for all three problems and every diagnostic reported in Table~\ref{tab:kinetic_metrics}, with the near-continuum case $\mathrm{Kn}=10^{-4}$ remaining close to equilibrium away from the shock or wave fronts in every case. The quantitative measures also distinguish two effects that are difficult to separate visually: the increase in local non-equilibrium intensity, captured by $\Phi_{\max}$, and the broadening of the region over which non-equilibrium persists, captured by the growth of $\Phi_{\mathrm{int}}$ relative to $\Phi_{\max}$. This distinction is particularly clear for the normal shock and SDWI problems, where $\Phi_{\mathrm{int}}$ grows by more than three orders of magnitude between $\mathrm{Kn}=10^{-4}$ and $\mathrm{Kn}=1$, substantially faster than $\Phi_{\max}$, indicating that the dominant change with increasing
Knudsen number is the spatial spreading of the non-equilibrium region rather than a
proportional increase in its peak intensity. For the Sod and normal-shock problems, the
comparison between $\mathrm{Kn}=1$ and $50$ shows comparatively little further change in any of the six measures, consistent with the qualitative saturation already noted from the contour plots; this is interpreted only for the present non-dimensional configurations and is not taken as evidence of a universal saturation threshold. 
Table~\ref{tab:kinetic_metrics} reports this problem at $\mathrm{Kn}=10^{-4},10^{-2},$ $1$ and $50$, spanning its continuum to highly-rarefied range at the same normal-shock-derived jump strength ($M_s=3$) used to initialize the shock.

\subsection{Parametric Generalization Across Knudsen Numbers}
The trained PIKANO operator was evaluated at a systematic set of Knudsen numbers not used during training, the geometric midpoint between every pair of consecutive training Knudsen numbers, together with several additional log-uniformly sampled values, and compared against generated DVM-BGK solutions at those same, previously unseen Knudsen numbers. Table~\ref{tab:heldout_regime} reports the resulting relative $L_2$ error for every individual held-out Knudsen number, together with the regime-aggregated mean (continuum: $\mathrm{Kn}<10^{-3}$; slip-flow (slightly-rarefied): $10^{-3}\le\mathrm{Kn}<10^{-1}$; transitional (moderately-rarefied): $10^{-1}\le\mathrm{Kn}<10$; free-molecular (highly-rarefied): $\mathrm{Kn}\ge10$) and the overall mean across the full test set. The reported errors provide a direct test of generalization at Knudsen numbers that were not used for teacher-data supervision.

\begin{table}[H]
	\centering
	\caption[Generalization to held-out Knudsen numbers]{Knudsen-number generalization: relative $L_2$ error of the trained PIKANO operator against DVM-BGK reference solutions, at every individual held-out Knudsen number (none of which were used during training), together with regime-aggregated and overall means.}
	\label{tab:heldout_regime}
	\small
	\begin{tabular}{@{}llcccc@{}}
		\toprule
		$\mathrm{Kn}$ & Regime & $\rho$ & $u$ & $p$ & $T$ \\
		\midrule
		$1.26\times10^{-5}$ & Continuum   & 0.0124 & 0.0493 & 0.0151 & 0.0329 \\
		$1.76\times10^{-5}$ & Continuum   & 0.0117 & 0.0493 & 0.0146 & 0.0321 \\
		$3.16\times10^{-5}$ & Continuum   & 0.0112 & 0.0493 & 0.0144 & 0.0309 \\
		$3.16\times10^{-4}$ & Continuum   & 0.0118 & 0.0475 & 0.0138 & 0.0257 \\
		$4.16\times10^{-4}$ & Continuum   & 0.0114 & 0.0453 & 0.0133 & 0.0238 \\
		$3.16\times10^{-3}$ & Slip-flow   & 0.0088 & 0.0177 & 0.0125 & 0.0225 \\
		$3.16\times10^{-2}$ & Slip-flow   & 0.0062 & 0.0193 & 0.0060 & 0.0158 \\
		$6.63\times10^{-2}$ & Slip-flow   & 0.0066 & 0.0173 & 0.0061 & 0.0148 \\
		$3.16\times10^{-1}$ & Transitional & 0.0113 & 0.0240 & 0.0098 & 0.0112 \\
		$7.58\times10^{-1}$ & Transitional & 0.0131 & 0.0248 & 0.0106 & 0.0110 \\
		$2.996$             & Transitional & 0.0140 & 0.0285 & 0.0097 & 0.0125 \\
		$3.162$             & Transitional & 0.0140 & 0.0285 & 0.0097 & 0.0125 \\
		\midrule
		\multicolumn{2}{@{}l}{Continuum mean ($n=5$)}    & 0.0117 & 0.0481 & 0.0142 & 0.0291 \\
		\multicolumn{2}{@{}l}{Slip-flow mean ($n=3$)}    & 0.0072 & 0.0181 & 0.0082 & 0.0177 \\
		\multicolumn{2}{@{}l}{Transitional mean ($n=4$)} & 0.0131 & 0.0264 & 0.0100 & 0.0118 \\
		\multicolumn{2}{@{}l}{\textbf{Overall mean ($n=12$)}} & \textbf{0.0111} & \textbf{0.0334} & \textbf{0.0113} & \textbf{0.0205} \\
		\bottomrule
	\end{tabular}
\end{table}
\noindent As an independent, deliberately systematic complement to the held-out set of Table~\ref{tab:heldout_regime}, the trained operator was additionally evaluated at six points, each equal to $5\times$ the corresponding training Knudsen number ($\mathrm{Kn}\in\{5\times10^{-5},5\times10^{-4},5\times10^{-3},5\times10^{-2},5\times10^{-1},5\}$), providing exactly one held-out test point within every decade of the six-decade training range, including a transitional-regime point ($\mathrm{Kn}=5$) well separated from the training boundary at $\mathrm{Kn}=10$. Table~\ref{tab:heldout_middecade} reports the resulting relative $L_2$ error against DVM-BGK solutions at these points.

\begin{table}[H]
	\centering
	\caption{Knudsen-number generalization at a second, independently constructed held-out set: one point per decade of the training range ($5\times$ each training Knudsen number), against fresh DVM-BGK solutions.}
	\label{tab:heldout_middecade}
	\small
	\begin{tabular}{@{}llcccc@{}}
		\toprule
		$\mathrm{Kn}$ & Regime & $\rho$ & $u$ & $p$ & $T$ \\
		\midrule
		$5\times10^{-5}$ & Continuum    & 0.0112 & 0.0489 & 0.0145 & 0.0302 \\
		$5\times10^{-4}$ & Continuum    & 0.0110 & 0.0431 & 0.0130 & 0.0222 \\
		$5\times10^{-3}$ & Slip-flow    & 0.0082 & 0.0158 & 0.0119 & 0.0236 \\
		$5\times10^{-2}$ & Slip-flow    & 0.0064 & 0.0185 & 0.0062 & 0.0150 \\
		$5\times10^{-1}$ & Transitional & 0.0125 & 0.0252 & 0.0106 & 0.0107 \\
		$5$              & Transitional & 0.0138 & 0.0277 & 0.0095 & 0.0123 \\
		\bottomrule
	\end{tabular}
\end{table}

\begin{figure}[H]
	\centering
	\includegraphics[width=0.85\textwidth]{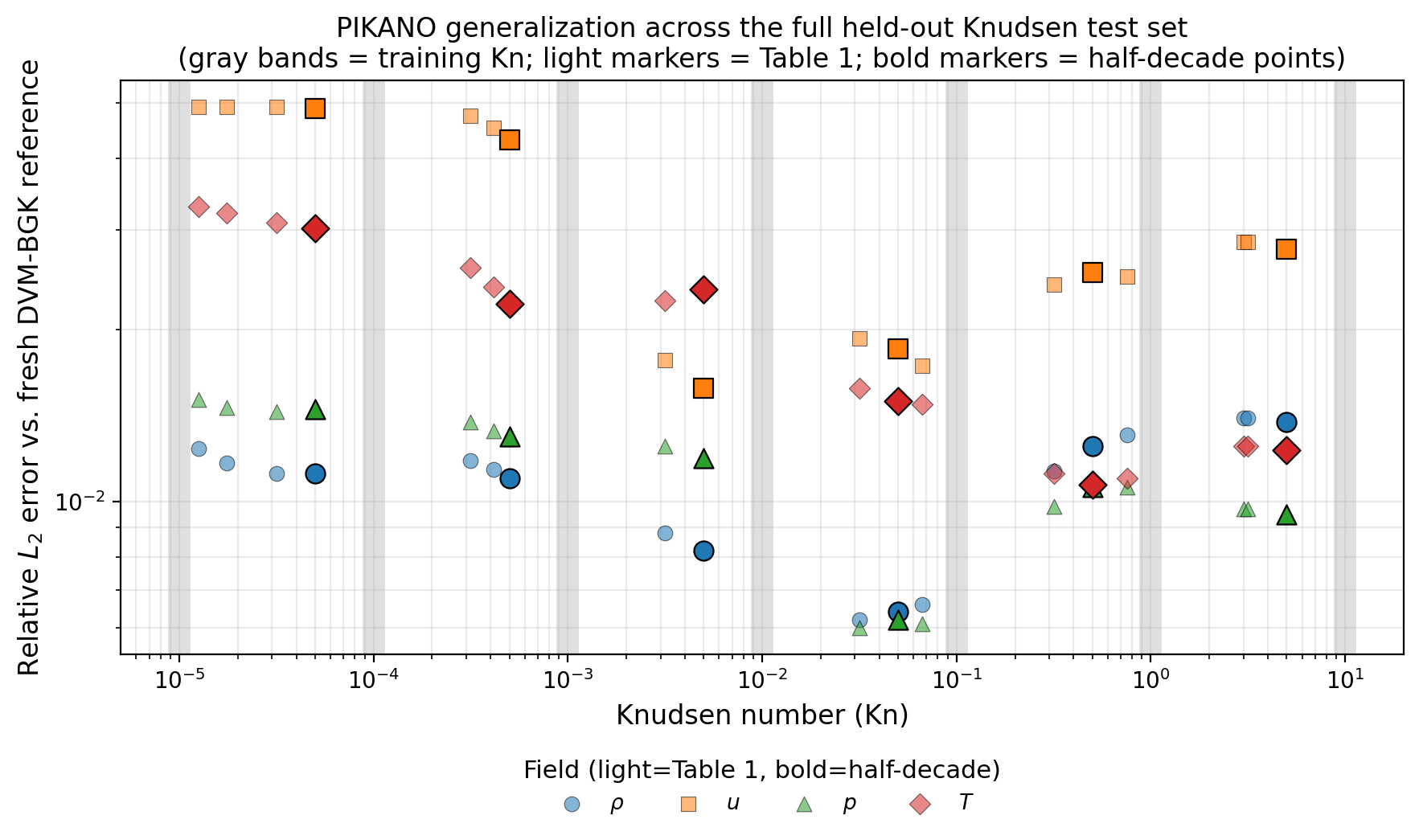}
	\caption[Error across both test sets]{Relative $L_2$ error of the trained PIKANO operator across the combined held-out Knudsen-number test set (Tables~\ref{tab:heldout_regime} and \ref{tab:heldout_middecade}, 18 points total), against fresh DVM-BGK reference solutions.}
	\label{fig:generalization_all_kn}
\end{figure}

\noindent The half-decade test set reproduces the same low-error, regime-consistent pattern as Table~\ref{tab:heldout_regime}, with every entry remaining below 5\% relative $L_2$ error and no systematic growth toward either end of the training range. Figure~\ref{fig:generalization_all_kn} combines both held-out sets (18 Knudsen numbers in total, spanning the full six-decade training range) into a single relative-$L_2$-versus-$\mathrm{Kn}$ plot, making the absence of error growth between the training Knudsen numbers (shaded bands) directly visible.

 \noindent In Table~\ref{tab:heldout_regime}, gray bands mark the seven training Knudsen numbers. Error remains within a narrow band across the full six-decade range, with no systematic drift or divergence between training points, for every held-out Knudsen number tested
\subsection{Ablation and Architecture Analysis}
\label{sec:ablation}
Three training configurations were also compared under an identical, reduced training budget, using the Chebyshev-KAN variant for this specific loss-term ablation: (a) the full PIKANO configuration (Chebyshev-KAN backbone, physics-residual and data-driven loss terms both active); (b) the Chebyshev-KAN backbone trained with the physics-residual loss only (data loss disabled); (c) the Chebyshev-KAN backbone trained with the data loss only (physics-residual loss disabled).

\begin{table}[H]
\centering
\caption[Ablation study]{Ablation study: relative $L_2$ error against DVM-BGK reference at a held-out Knudsen number (mean $\pm$ one standard deviation over three random seeds).}
\label{tab:ablation}
\begin{tabular}{@{}lcccc@{}}
\toprule
Configuration & $\rho$ & $u$ & $p$ & $T$ \\
\midrule
Full PIKANO & $0.0199\pm0.0094$ & $0.0648\pm0.0378$ & $0.0259\pm0.0078$ & $0.0217\pm0.0029$ \\
KAN, physics-only          & $0.1336\pm0.0264$ & $0.3851\pm0.0293$ & $0.3275\pm0.0394$ & $0.3385\pm0.0764$ \\
KAN, data-only             & $0.0600\pm0.0189$ & $0.1239\pm0.0398$ & $0.0581\pm0.0208$ & $0.0291\pm0.0178$ \\
\bottomrule
\end{tabular}
\end{table}

\noindent Table~\ref{tab:ablation} reports the resulting relative $L_2$ error for each configuration. Neither loss term alone is sufficient to reach the accuracy of the complete PIKANO configuration: removing the physics-residual term (data-only) increases error by roughly a factor of 1.3 to 3 across all four fields, a substantial degradation in its own right, while removing the data term (physics-only) degrades performance even further, by roughly an order of magnitude.\\ 

Both configurations therefore fall well short of the full result, confirming that the sparse macroscopic supervision and the physics residual constrain different, complementary aspects of the learned solution rather than one term simply substituting for the other. At the tested training budget, the data term happens to carry a larger share of the accuracy achieved when both are present, but the clear degradation seen in the data-only configuration shows that the physics residual is doing real, necessary work of its own; the full accuracy reported for the complete PIKANO configuration is reached only when both terms are retained together.

\subsection{Comparative Assessment against Representative Baselines}
\label{assessment}
The proposed PIKANO operator was further compared, under the same reduced training budget and an equivalent equilibrium-consistent weight initialization, against three additional configurations: a second PIKANO variant using the original B-spline Kolmogorov-Arnold edge parameterization of Liu et al.\ (Section~\ref{sec:kan}, $\phi(x)=w_bb(x)+w_s\sum_ic_iB_i(x)$, implemented with a proper Cox-de~Boor recursive basis rather than the Chebyshev expansion of Eq.~\eqref{eq:cheby_edge}) with all other architectural and training settings unchanged; and two operator-learning baselines sharing an identical branch/trunk architecture (a branch network encoding the Knudsen number and a trunk network encoding the space-time coordinates, combined bilinearly), differing only in training objective.\\ 

\begin{figure}[H]
	\centering
	\includegraphics[width=0.9\textwidth]{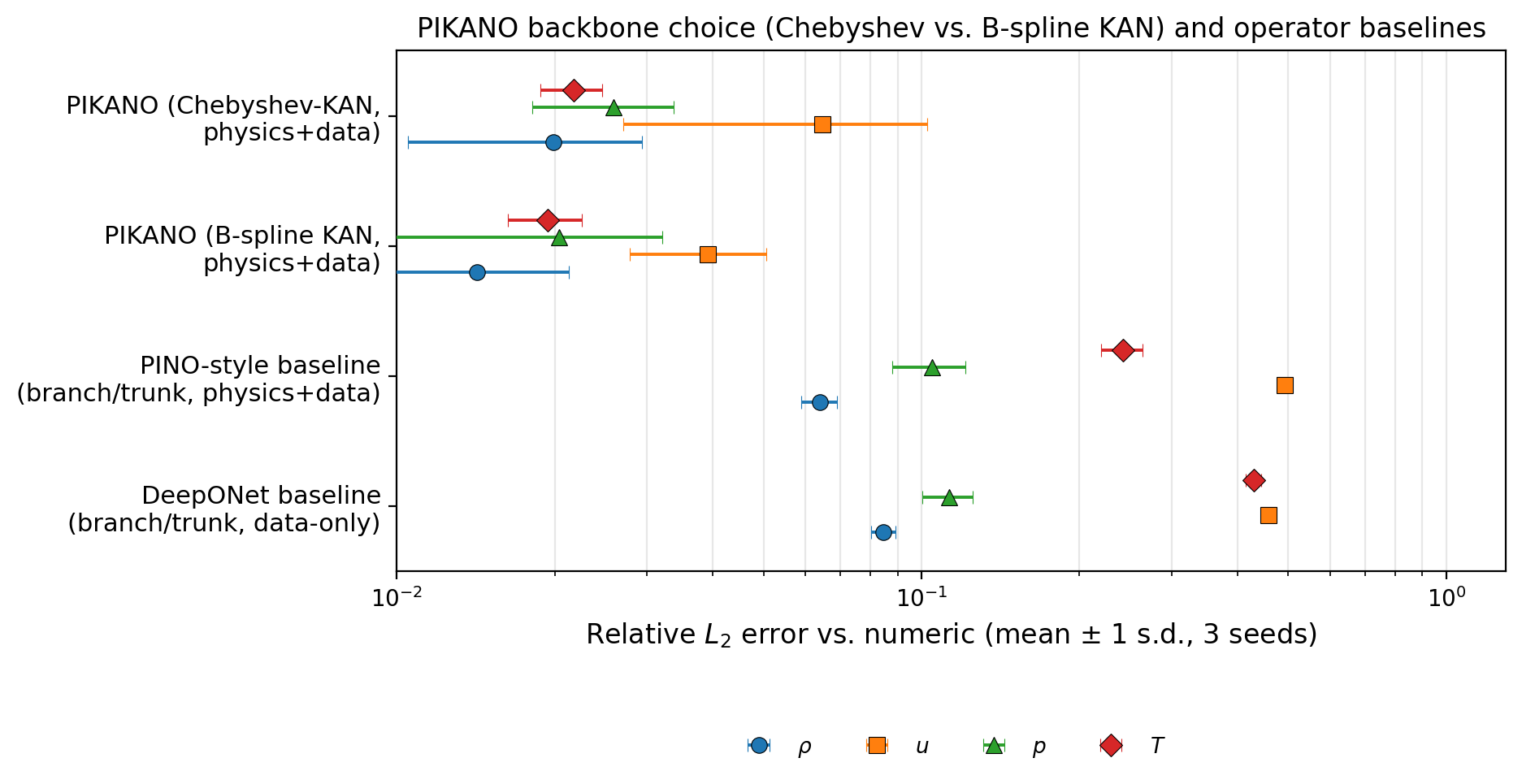}
	\caption[Operator comparison]{PIKANO with a Chebyshev-KAN backbone vs.\ PIKANO with a B-spline-KAN backbone vs.\ a PINO-style (physics-informed) branch/trunk operator baseline vs.\ a data-only (physics-off) branch/trunk operator baseline: relative $L_2$ error (mean $\pm$ one standard deviation over three seeds, log-scale horizontal axis) at a held-out Knudsen number. Both KAN-based PIKANO variants outperform both branch/trunk baselines by a wide, low-variance margin regardless of the physics-residual term; between the two KAN edge bases, B-spline attains lower error than Chebyshev on every field at this training budget.}
	\label{fig:deeponet_multiseed}
\end{figure}

The first branch/trunk baseline is trained with the same hybrid physics-residual-plus-data objective used for PIKANO itself (Eq.~\eqref{eq:loss}), matching the defining feature of Physics-Informed Neural Operators (PINOs), augmenting a neural-operator backbone with a PDE-residual loss, and is accordingly referred to as the PINO-style baseline. The second is trained with the physics-residual term switched off ($\lambda_{\mathrm{PDE}}=0$), leaving only the data, initial-condition, and boundary-condition terms, matching the purely data-driven training of the original DeepONet formulation. Comparing all four configurations under matched training budget isolates three questions simultaneously: whether the specific choice of KAN edge basis (Chebyshev vs.\ B-spline) affects accuracy within the PIKANO architecture; whether the KAN-based direct-field formulation offers an advantage over a branch/trunk operator backbone; and whether physics-informed training offers an advantage over purely data-driven training for that same branch/trunk backbone. Fig.~\ref{fig:deeponet_multiseed} and Table~\ref{tab:deeponet} report the resulting relative $L_2$ errors.

\begin{table}[H]
\centering
\caption[Comparison of operator architectures]{PIKANO backbone choice (Chebyshev-KAN vs.\ B-spline-KAN) and PINO-style/data-only branch/trunk operator baselines: relative $L_2$ error against a fresh DVM-BGK reference at a held-out Knudsen number (mean $\pm$ one standard deviation over three random seeds).}
\label{tab:deeponet}
\small
\begin{tabular}{@{}lcccc@{}}
\toprule
Model & $\rho$ & $u$ & $p$ & $T$ \\
\midrule
Chebyshev PIKANO & $0.0199\pm0.0094$ & $0.0648\pm0.0378$ & $0.0259\pm0.0078$ & $0.0217\pm0.0029$ \\
B-spline PIKANO  & $0.0142\pm0.0071$ & $0.0392\pm0.0114$ & $0.0204\pm0.0117$ & $0.0194\pm0.0031$ \\
PINO-style baseline & $0.0640\pm0.0051$ & $0.4925\pm0.0054$ & $0.1047\pm0.0167$ & $0.2418\pm0.0222$ \\
DeepONet baseline & $0.0846\pm0.0045$ & $0.4585\pm0.0033$ & $0.1127\pm0.0124$ & $0.4293\pm0.0145$ \\
\bottomrule
\end{tabular}
\end{table}

\noindent Three findings follow from Table~\ref{tab:deeponet}. First, both KAN-based PIKANO variants outperform both branch/trunk baselines on every field by a wide margin, indicating that the direct-field, KAN-based formulation itself, rather than the specific edge-basis choice or merely the presence of a physics-residual term, accounts for the largest share of the accuracy gap under this architecture and training budget. Second, the B-spline-KAN variant attains lower error than the Chebyshev-KAN variant on every field at this training budget, despite using approximately $67\%$ more trainable parameters ($47{,}040$ vs.\ $28{,}224$). Separate timing measurements under identical hardware and matched network width (Section~\ref{sec:computational_cost}) show that this accuracy advantage comes at substantial computational cost: the Chebyshev-KAN variant trains approximately $14\times$ faster per iteration and infers approximately $7\times$ faster per query than the B-spline-KAN variant, consistent with the additional cost of the Cox--de~Boor recursion under both forward and reverse-mode automatic differentiation.\\ 

The two edge-basis variants therefore occupy complementary points of an accuracy versus computational cost trade-off, consistent with the motivation for implementing and comparing both in Section~\ref{sec:kan}, rather than either uniformly dominating the other. Third, the effect of the physics-residual term on the branch/trunk backbone itself is not uniform across fields: switching it off increases error for density ($0.0640\rightarrow0.0846$) and, most markedly, temperature ($0.2418\rightarrow0.4293$), leaves pressure essentially unchanged, and slightly decreases the velocity error ($0.4925\rightarrow0.4585$), indicating that physics-informed training is not uniformly beneficial for every macroscopic quantity under this branch/trunk architecture and training budget.

\subsection{Computational Cost and Offline-Online Efficiency}
\label{sec:computational_cost}

A central motivation for a Knudsen-number-conditioned representation is not only accuracy,
but the possibility of amortizing the cost of repeated kinetic simulations: PIKANO incurs a
one-time training cost and can subsequently be evaluated at new $\mathrm{Kn}$ values without
retraining, for either of the two edge-basis variants introduced in
Section~\ref{sec:kan}. Because both variants share this same offline-training/online-inference
structure, the computational comparison relevant to choosing between them is not a
break-even query count, as would apply when comparing against a method that must be re-solved
for every new condition, but a direct accuracy versus cost trade-off: the B-spline-KAN variant
attains lower error on every field reported in Table~\ref{tab:deeponet}, while the
Chebyshev-KAN variant is substantially cheaper to both train and query.\\

Table~\ref{tab:computational_cost} reports this trade-off using wall-clock measurements taken
under matched hardware and matched network width. The offline cost is the full production
training run (7000 iterations, seven training Knudsen numbers spanning
$\mathrm{Kn}=10^{-5}$ to $10$, Section~\ref{sec:training}); the online cost is the wall-clock
time for a single forward-pass query returning the full 300-point spatial profile at one
$(t,\mathrm{Kn})$ pair. The Chebyshev-KAN training time was measured directly. Because a full
production-scale training run of the B-spline-KAN variant would require several hours of
wall-clock time at the measured per-iteration cost, its offline cost is reported here as an
extrapolation from the directly-measured, matched-configuration per-iteration ratio, rather
than as an independently timed full run, and is labeled accordingly; the online (inference)
cost for both variants was measured directly, since a single forward pass is inexpensive
enough to time exactly.

\begin{table}[H]
\centering
\caption{Offline (training) and online (inference) computational cost for the two PIKANO edge-basis variants, together with the corresponding accuracy from Table~\ref{tab:deeponet}. Offline costs are wall-clock time for the full production training run (7000 iterations, seven training Knudsen numbers); online cost is wall-clock time per single-query, 300-point spatial-profile evaluation. Measured under matched hardware and network width.}
\label{tab:computational_cost}
\small
\begin{tabular}{@{}lcc@{}}
\toprule
Variant & Offline cost (training) & Online cost per query \\
\midrule
Chebyshev-PIKANO & $565\,\mathrm{s}$ ($9.4\,\mathrm{min}$) & $0.81\,\mathrm{ms}$ \\
B-spline-PIKANO & $\approx\!7910\,\mathrm{s}$ ($\approx\!2.2\,\mathrm{hr}$) & $5.70\,\mathrm{ms}$ \\
\bottomrule
\end{tabular}
\end{table}

\noindent For repeated-query applications, the total cost of using either variant for $N_{\mathrm{q}}$
queries scales as mentioned in Eq.~\eqref{eq:offline_online_cost}.
\begin{equation}
C_{\mathrm{variant}}(N_{\mathrm{q}})
=
C_{\mathrm{train}}
+
N_{\mathrm{q}}\,C_{\mathrm{infer}},
\label{eq:offline_online_cost}
\end{equation}
evaluated separately for the Chebyshev-KAN and B-spline-KAN coefficients in
Table~\ref{tab:computational_cost}. Because the B-spline-KAN variant is more expensive on
\emph{both} the offline and the online terms, there is no query count at which it becomes the
cheaper option computationally; the choice between the two variants is therefore governed by
whether the accuracy improvement in Table~\ref{tab:deeponet} justifies the added training and
inference cost for the application at hand. For workloads emphasizing turnaround time or a
very large number of repeated queries, the Chebyshev-KAN variant is the more practical
default; for applications where maximum accuracy per query is the priority and the
approximately $7$-fold higher per-query and $14$-fold higher training cost are acceptable, the
B-spline-KAN variant is preferable. Both variants share the same qualitative advantage over a
per-condition numerical solve or a per-condition retrained network: a single trained model
answers queries at any Knudsen number within the training range without further training.\\

\subsection{Comparison with the DVM-BGK Solver}
\label{sec:dvm_comparison}
To quantify the performance of PIKANO relative to the conventional kinetic solver it is meant to complement, the production Chebyshev-KAN operator is compared with the DVM-BGK solver of Section~\ref{sec:dvm_solver} on the Sod problem at $t=0.15$, in terms of both accuracy and wall-clock cost. All timings in this subsection were measured on the same machine (a two-core x86-64 CPU), in the same Python environment (NumPy for the DVM solver, JAX on the CPU for PIKANO, double precision throughout); for this purpose the production operator was retrained in this environment, which took $286$~s ($1.0$~s for the seven teacher DVM runs and $285$~s for the 7000 optimization iterations), compared with the $565$~s of Table~\ref{tab:computational_cost} measured on different hardware. The accuracy is measured at six held-out Knudsen numbers, $\mathrm{Kn}=3\times10^{-5},3\times10^{-4},\ldots,3$, one per decade and none of them a training value, against a fine-grid DVM-BGK reference ($N=1600$, $N_v=140$, $V_{\max}=14$). The DVM solver is run at $N=50$, $100$, $200$, and $400$ cells with the same velocity grid, so that its accuracy-cost curve can be compared with the single operating point of PIKANO. The PIKANO cost is the time of one query returning the 300-point profile of $(\rho,u,p,T)$ at a new $\mathrm{Kn}$, after just-in-time compilation; the DVM cost is the wall-clock time of one complete solve from $t=0$ to $t=0.15$.

\begin{table}[H]
	\centering
	\caption[Sod problem accuracy and computational cost]{Accuracy and wall-clock cost of PIKANO-BGK and of the DVM-BGK solver for the Sod problem at $t=0.15$, on identical hardware. Errors are relative $L_2$ errors against the fine DVM-BGK reference ($N=1600$), averaged over six held-out Knudsen numbers between $3\times10^{-5}$ and $3$; times are per solution (DVM) or per query (PIKANO).}
	\label{tab:dvm_comparison}
	\small
    \setlength{\tabcolsep}{3.6pt}
	\begin{tabular}{@{}lcccccc@{}}
		\toprule
		Method & Time per solution & $\rho$ & $u$ & $p$ & $T$ & Speed-up of PIKANO \\
		\midrule
		DVM-BGK, $N=50$  & $43.9$~ms & 0.0300 & 0.1219 & 0.0388 & 0.0465 & $52\times$ \\
		DVM-BGK, $N=100$ & $134$~ms  & 0.0197 & 0.0771 & 0.0242 & 0.0298 & $160\times$ \\
		DVM-BGK, $N=200$ & $557$~ms  & 0.0122 & 0.0459 & 0.0144 & 0.0181 & $663\times$ \\
		DVM-BGK, $N=400$ & $2.31$~s  & 0.0068 & 0.0245 & 0.0077 & 0.0098 & $2750\times$ \\
		\addlinespace
		PIKANO-BGK (query) & $0.84$~ms & 0.0202 & 0.0702 & 0.0229 & 0.0348 & -- \\
		\bottomrule
	\end{tabular}
\end{table}

\begin{figure}[H]
	\centering
	\subfloat [Accuracy versus cost per solution]{\includegraphics[width=0.45\textwidth]{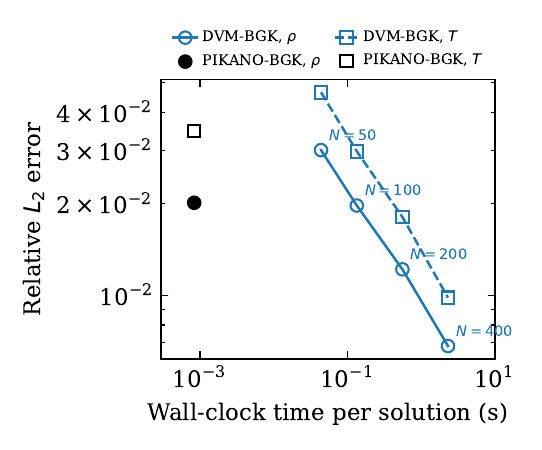}}
	\subfloat [Cumulative cost versus number of queries]{\includegraphics[width=0.45\textwidth]{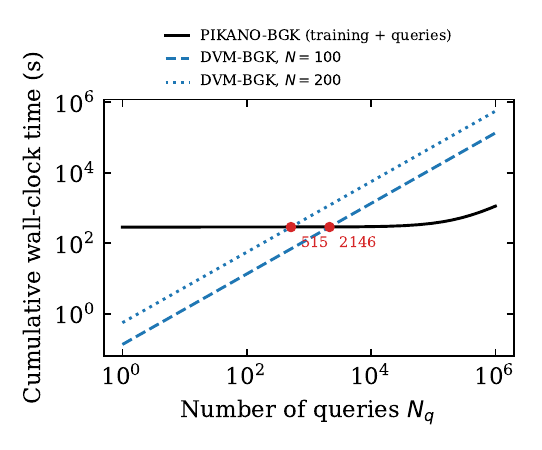}}
	\caption[Accuracy and cumulative cost]{Performance of PIKANO-BGK relative to the DVM-BGK solver on identical hardware (Sod problem, $t=0.15$): (a) mean relative $L_2$ error in $\rho$ and $T$ over six held-out Knudsen numbers versus wall-clock time per solution, for DVM grids of $N=50$--$400$ cells and for one PIKANO query; (b) cumulative wall-clock time for $N_q$ solutions at different Knudsen numbers, including the one-time training cost of PIKANO, with the break-even query counts marked.}
	\label{fig:dvm_comparison}
\end{figure}

\noindent Table~\ref{tab:dvm_comparison} and Fig.~\ref{fig:dvm_comparison}(a) show three things. First, the DVM-BGK error decreases by a factor of $1.5$--$1.8$ per grid doubling, approaching the first-order convergence expected of the upwind scheme, so that the reference solution is well converged. Second, the accuracy of PIKANO corresponds to that of the DVM solver at about $N=100$ cells: its mean errors ($2.0\%$ in $\rho$, $7.0\%$ in $u$, $2.3\%$ in $p$, $3.5\%$ in $T$) are within about $20\%$ of those of the $N=100$ solution, slightly better in the near-continuum range and slightly worse for $\mathrm{Kn}\ge0.3$. This is consistent with the operator having been supervised by teacher data at $N=120$; the operator cannot be more accurate than its teacher, and the DVM solver on finer grids is more accurate than PIKANO. Third, at this matched accuracy, one PIKANO query is about $160$ times cheaper than one DVM solve ($0.84$~ms against $134$~ms), and returns the solution at any Knudsen number in the training range without retraining.

The one-time training cost must be amortized, however. With $C_{\mathrm{train}}=286$~s, Eq.~\eqref{eq:offline_online_cost} gives a break-even point of $N_q^{*}=C_{\mathrm{train}}/(C_{\mathrm{DVM}}-C_{\mathrm{infer}})\approx2150$ queries against the DVM solver at matched accuracy ($N=100$), and about $520$ queries against the more accurate $N=200$ solution (Fig.~\ref{fig:dvm_comparison}b). For a single solution, or a few tens of solutions, of this one-dimensional problem the DVM solver is therefore the cheaper and more accurate choice. In addition, the advantage is smaller when complete space-time histories are required: the evaluation of 51 time levels with PIKANO takes $28$~ms, against a single DVM run of $134$~ms that produces all time levels, a speed-up of only about $5$. PIKANO is advantageous in many-query settings, such as parametric sweeps over the Knudsen number, uncertainty quantification, optimization, or real-time evaluation, where thousands of solutions at different rarefaction levels are needed and a smooth, differentiable dependence on $\mathrm{Kn}$ is useful. Because the cost of the DVM solver grows with the number of spatial cells, velocity points, and time steps, whereas the cost of a query is independent of the time horizon, this advantage is expected to increase for multi-dimensional problems; demonstrating this is left for future work.

\section{Conclusion}
\label{Conclusion}
\begingroup\tolerance=1200 This work has developed a Physics-Informed Kolmogorov-Arnold solution operator (PIKANO) for the one-dimensional Boltzmann-BGK equation, conditioned on the Knudsen number and implemented in two directly compared edge-basis variants, Chebyshev-polynomial and B-spline KAN. The model returns the reduced kinetic populations $(g,h)$ from $(x,t,\mathrm{Kn})$, with macroscopic fields recovered by velocity moments so the training residual matches the actual network output; training combines automatic-differentiation BGK residuals with sparse DVM-BGK supervision and prescribed initial/boundary states, and Knudsen numbers are sampled in log space so the model can be queried at withheld values. The benchmark suite, Sod shock tube, steady normal shock, and shock-density-wave interaction, spans discontinuous structures, smooth waves, and non-equilibrium behavior across the continuum to rarefied range. PIKANO recovers the correct continuum limits (the exact Riemann solution for Sod, the Rankine-Hugoniot jump for the normal shock) and reproduces the expected shock and contact broadening with increasing Knudsen number. Comparisons with the independent discrete-velocity solutions of Yang et al.~\cite{Yang2016DVM} for the Sod shock tube and for normal shocks at $M_1=1.2$ and $3$ give relative $L_2$ errors of $1$--$3.3\%$ in density and temperature, comparable to the difference between the BGK and Shakhov models themselves, confirming that the agreement is not limited to the solver that generated the teacher data. The predicted argon density profiles agree with the shock-tube measurements of Alsmeyer~\cite{Alsmeyer1976} to within about $2.5\%$, while the reciprocal shock thickness is overestimated by $15$--$20\%$, a limitation inherited from the unit Prandtl number of the BGK model. Kinetic diagnostics ($\sigma_{xx}$, $q_x$, $\mathcal{N}$) show this broadening is driven mainly by the non-equilibrium region spreading spatially rather than by rising peak intensity. Held-out Knudsen tests across two independent test sets stay below 5\% relative error over the full six-decade training range. Both the physics-residual and data loss terms are necessary: removing physics costs a factor of roughly 1.3-3 in accuracy, removing data costs closer to an order of magnitude, so neither substitutes for the other. Both KAN variants beat PINO-style and DeepONet-style branch/trunk baselines by a wide margin, showing the KAN backbone itself contributes beyond the physics residual alone. On identical hardware, a PIKANO query matches the accuracy of the DVM-BGK solver at about 100 cells while being about $160$ times faster, so that the one-time training cost is recovered after about $2000$ queries; for a single solution of this one-dimensional problem the DVM solver remains cheaper and, on finer grids, more accurate. Comparing the two bases directly, B-spline-KAN is more accurate on every field, while Chebyshev-KAN trains about $14\times$ and infers about $7\times$ faster, a genuine accuracy versus cost trade-off, with neither variant needing retraining for new Knudsen numbers. These results support PIKANO as a unified kinetic solution representation available in two variants suited to different priorities, not evidence that one basis is universally better. Future steps may include higher-dimensional and wall-bounded problems, and stronger operator baselines.\par\endgroup

\end{document}